\PassOptionsToPackage{hyphens}{url}
\documentclass[aps,pre,reprint,floatfix]{revtex4-2}
\usepackage{amsmath}
\usepackage{enumitem,amssymb}
\usepackage{xcolor}
\usepackage{graphicx}
\usepackage{txfonts}
\usepackage{booktabs}
\usepackage[T1]{fontenc}
\usepackage{CJK}
\newcommand{\kofont}{\CJKfamily{mj}}
\usepackage{hyperref}
\hypersetup{colorlinks=true,linkcolor=blue!55!black,citecolor=blue!55!black,urlcolor=blue!55!black}
\usepackage{rotating} 
\usepackage{multirow} 

\usepackage{tikz}
\usetikzlibrary{shapes.geometric}

\definecolor{cSocial}{HTML}{D45087}
\definecolor{cBrain}{HTML}{1F4E79}
\definecolor{cPower}{HTML}{6A5ACD}
\definecolor{cRetweet}{HTML}{E76F51}
\definecolor{cInteraction}{HTML}{B07AA1}
\definecolor{cBiological}{HTML}{4C9F70}
\definecolor{cCollaboration}{HTML}{E9C46A}
\definecolor{cWeb}{HTML}{8C6D31}
\definecolor{cChemistry}{HTML}{C94F7C}
\definecolor{cEcology}{HTML}{3D9970}
\definecolor{cTransportation}{HTML}{2A9D8F}
\definecolor{cEconomic}{HTML}{7F7F7F}
\definecolor{cInfrastructure}{HTML}{7FBF7B}
\definecolor{cTechnological}{HTML}{17557A}
\definecolor{cAsia}{HTML}{D55E00}
\definecolor{cAfrica}{HTML}{E69F00}
\definecolor{cEurope}{HTML}{0072B2}
\definecolor{cLatinAmerica}{HTML}{009E73}
\definecolor{cUS}{HTML}{CC79A7}
\definecolor{cRoadOther}{HTML}{666666}

\makeatletter
\newcommand{\@mkcache}[2]{%
  \@ifundefined{mkbox@#1}{%
    \expandafter\newsavebox\csname mkbox@#1\endcsname
    \global\expandafter\sbox\csname mkbox@#1\endcsname{#2}%
  }{}%
  \expandafter\usebox\csname mkbox@#1\endcsname
}
\newcommand{\mkcircle}[1]{\@mkcache{cir@#1}{\tikz[baseline=-0.6ex]\fill[#1] (0,0) circle (0.85ex);}}
\newcommand{\mksquare}[1]{\@mkcache{sq@#1}{\tikz[baseline=-0.6ex]\fill[#1] (-0.75ex,-0.75ex) rectangle (0.75ex,0.75ex);}}
\newcommand{\mkdiamond}[1]{\@mkcache{dia@#1}{\tikz[baseline=-0.6ex]\fill[#1] (0,1ex)--(0.8ex,0)--(0,-1ex)--(-0.8ex,0)--cycle;}}
\newcommand{\mkthindiamond}[1]{\@mkcache{tdia@#1}{\tikz[baseline=-0.6ex]\fill[#1] (0,1ex)--(0.45ex,0)--(0,-1ex)--(-0.45ex,0)--cycle;}}
\newcommand{\mkplus}[1]{\@mkcache{plus@#1}{\tikz[baseline=-0.6ex]\fill[#1] (-0.3ex,-1ex) rectangle (0.3ex,1ex) (-1ex,-0.3ex) rectangle (1ex,0.3ex);}}
\newcommand{\mkcross}[1]{\@mkcache{crs@#1}{\tikz[baseline=-0.6ex,rotate=45]\fill[#1] (-0.3ex,-1ex) rectangle (0.3ex,1ex) (-1ex,-0.3ex) rectangle (1ex,0.3ex);}}
\newcommand{\mkstar}[1]{\@mkcache{star@#1}{\tikz[baseline=-0.6ex]\node[star,star points=5,star point ratio=2.4,fill=#1,inner sep=0pt,minimum size=2.2ex]{};}}
\newcommand{\mkpoly}[3]{\@mkcache{poly@#1@#2@#3}{\tikz[baseline=-0.6ex]\node[regular polygon,regular polygon sides=#2,fill=#1,inner sep=0pt,minimum size=2.1ex,rotate=#3]{};}}
\makeatother
\newcommand{\cat}[3]{#1~\mbox{(#2, $n=#3$)}}

\begin{document}
\begin{CJK*}{UTF8}{}   

\title{Network embedding inconsistency distills structural information\\ beyond density, degrees, and modules}

\author{Gahyoun Gim ({\kofont 김가현})}
\author{Sang Hoon Lee ({\kofont 이상훈})}
\email[Contact author: ]{lshlj82@gnu.ac.kr}
\affiliation{Department of Physics, Gyeongsang National University, Jinju, 52828, Korea}

\begin{abstract}
Embedding a network translates its topology into geometry by a relaxation that can end in many configurations, and the spread among them is usually discarded as error. We treat each embedding as an athermal quench of a frustrated spring network whose rest lengths are the shortest-path distances, and we quantify the spread by the network embedding inconsistency (NEI), the mean relative variance of the pair distances across repeated relaxations. For a large and diverse set of empirical networks, we quantify how much more reproducibly real networks embed than randomizations that preserve their size and density, degrees, fitted modules, or clustering: each preserved feature reduces the contrast, and none removes it. The contrast persists at equal shortest-path distance, at matched residual stress, under a different objective or initialization, and in higher embedding dimensions. Distances inside modules fluctuate more than distances between modules, and a larger spread accompanies a greater disagreement about which greedy-routing journeys succeed. The topology of a real network thus carries structural information that makes the resulting geometry less uncertain, and what was treated as error becomes a physical probe of network organization and of processes guided by geometry.
\end{abstract}

\maketitle
\end{CJK*}

\section{Introduction}\label{sec:intro}
Network embeddings assign coordinates to the nodes of a network~\cite{Newman2018, Barabasi2016} for tasks such as node classification and link prediction~\cite{Cui2019, Goyal2018, Perozzi2014, Grover2016}. In these tasks, the coordinates serve as input features for a further algorithm, but they can also guide a process on the network directly. In greedy navigation, each step moves toward the target in the embedding, so the coordinates decide whether a journey reaches its target~\cite{Kleinberg2000,Boguna2009} or, for navigators that backtrack instead of failing, how long the route is~\cite{PhysRevLett.108.128701, Lee2012PRE}. In either case, the outcome depends on pair distances in the embedding. If the same network admits several layouts, how reproducible are those distances?

Repeated runs of learned embeddings can vary in their pairwise similarities and individual predictions even when aggregate performance changes little~\cite{Grover2016, Hamilton2017GraphSAGE, Schumacher2022, Schumacher2026, Gu2021}. In metric multidimensional scaling (MDS), different initial coordinates can yield solutions of comparable stress, and earlier work compared the fit and configurational similarity of those solutions~\cite{deleeuw1977applications, BorgMair2017, Groenen1996}. Physically, each run is an algorithmic analog of an athermal quench of a frustrated spring network whose rest lengths are fixed by the network. The configurations at which the runs end, hereafter terminal configurations, probe an energy landscape shaped by quenched constraints, as quenches probe inherent structures in glasses and jammed packings~\cite{Stillinger1982, Xu2011}. In contrast to learned embeddings, which add sampling noise from random walks or stochastic gradients, this relaxation is deterministic once the start is drawn; the variation across runs thus reflects only the initial condition and the landscape imposed by the network.

Physical networks come with a layout that constrains their structure~\cite{Posfai2024, Both2026}. We ask the converse: whether the topology of a real network constrains this landscape more tightly than randomizations that preserve its size and density and, in turn, its degrees, fitted blocks, or clustering; that is, whether the geometry obtained from an empirical network is less uncertain. We measure this variation by the network embedding inconsistency (NEI), the mean relative variance of pair distances, and compare empirical networks with randomizations that preserve progressively more of their structure. Our census spans social, biological, technological, and infrastructure networks, together with a large set of urban road networks. For the non-road networks, the randomizations range from size-and-density controls to controls that also preserve the edge counts between fitted blocks or the clustering. We discuss road networks, the substrate of the navigation study~\cite{PhysRevLett.108.128701}, separately because the randomizations break their spatial organization. We also examine greedy routing on the terminal configurations, as a process whose outcome depends directly on the embedded distances.

That a real network embeds more reproducibly than a randomized one may be expected; our contribution is to quantify this difference and to trace its origin. The NEI turns the reproducibility of an embedding into a number that can be compared across networks and against null models, and the comparison shows how much of the difference each structural feature accounts for. Preserving the degrees, the fitted modules, or the clustering brings the randomized networks closer to the real one, and none of these features accounts for the whole difference. The difference also survives when node pairs are compared at equal shortest-path distance, when networks are compared at matched residual stress, when the objective or the initialization is changed, and when the embedding dimension is increased. Within a network, the distances between nodes of the same module are less reproducible than those between nodes of different modules, and networks with a larger spread show a greater disagreement between runs about which routing journeys succeed. The run-to-run variation of an embedding, usually discarded as error, is therefore a measurable property of the network that reports how tightly its topology constrains the resulting geometry.

The remainder of this paper is organized as follows. Section~\ref{sec:methods} introduces the embedding protocol, the NEI, the networks, and the null models. Section~\ref{sec:results} presents the results for model networks, the contrasts with the null models, the tests of alternative explanations, the road networks, greedy routing, and the dependence on the embedding dimension. Section~\ref{sec:summary} summarizes the conclusions and their limits. Appendix~\ref{sm:phys} gives the population values and the replica form of the NEI together with its information-theoretic and physical interpretations. Appendices~\ref{sm:numerical-validation} and \ref{sec:app-estimation} contain the numerical verification of the relaxation and the behavior of the estimators. Appendices~\ref{sm:tables} and \ref{sec:app-nulls} contain the tables for the individual networks and the sampling of the null models, and Appendices~\ref{sec:app-modules} and \ref{sec:app-robust} detail the results on modules and clustering and the tests of alternative explanations.

\section{Methods}\label{sec:methods}
We use the following terms throughout. A run is one relaxation from one random initial configuration (a start), and the terminal configuration is the configuration at which a run ends; we write ``configuration'' for short where no other is meant. Replicas are terminal configurations of the same network obtained from independent starts. A block is a set of 50 terminal configurations from consecutive seeds, and a realization is one sampled network of a null model. The terminal distribution is the distribution of terminal configurations that the protocol induces, and a labeled state is a set of terminal configurations whose pair distances all agree within the stated tolerance.

\subsection{Embedding protocol}\label{sm:protocol}
We embed a network of $N$ nodes in $p$-dimensional Euclidean space by metric MDS, that is, by minimizing the raw stress
\begin{equation}
F(X)=\sum_{i<j}\bigl(\lVert\mathbf x_i-\mathbf x_j\rVert-d^{\rm G}_{ij}\bigr)^2 ,
\label{eq:stress}
\end{equation}
where $X=(\mathbf x_1,\dots,\mathbf x_N)$ is the configuration and $d^{\rm G}_{ij}$ is the shortest-path distance between nodes $i$ and $j$ computed from the edge lengths of the network (Sec.~\ref{sec:data} and Table~\ref{tab:ell}). Because all networks are undirected, sums over $i<j$ run over unordered node pairs. Mechanically, Eq.~\eqref{eq:stress} is the elastic energy of a framework in which every pair of nodes is joined by a spring of uniform stiffness and rest length $d^{\rm G}_{ij}$. With $N(N-1)/2$ springs acting on only $\lesssim pN$ independent coordinates, the framework is heavily overconstrained. When the prescribed rest lengths cannot be realized simultaneously in $\mathbb R^p$, it retains residual stress. Appendix~\ref{sm:phys} develops this mechanical picture and relates the spread of the terminal configurations to the energy landscape of the framework.

\begin{table}[!t]
\caption{Edge lengths $\ell_{uv}$ used to compute the shortest-path distances $d^{\rm G}_{ij}$, by Dijkstra's algorithm for weighted networks and breadth-first search otherwise. When the edge count is unchanged, each null realization receives a random permutation of the empirical edge-length multiset. If a sparse giant component derived from an Erd\H{o}s--R\'enyi (ER) network~\cite{ErdosRenyi1959}, called ER-derived below, has fewer edges, we sample lengths without replacement; if it has more, we supplement the full multiset by sampling with replacement (Sec.~\ref{sm:null-models}).}
\label{tab:ell}
\begin{ruledtabular}
\begin{tabular}{@{}lcp{0.31\columnwidth}p{0.41\columnwidth}@{}}
Code & Count & $\ell_{uv}$ & Networks \\
\hline
1 & 54 & $1$ (unweighted) & 53 non-road networks and road-minnesota \\
$d_{\rm gc}$ & 101 & great-circle distance between intersection coordinates (km) & 101 city road networks~\cite{PhysRevLett.108.128701} \\
$d_{\rm line}$ & 2 & line length (the Distance column of the data) & Chilean grid (no tap), Chilean grid (with tap)~\cite{kim2018chile} \\
$1/w$ & 7 & inverse of the edge weight $w$ & US airports (2010), Openflights airports (2010), Global air network (2023), econ-mbeacxc, econ-psmigr1, bio-DM-CX, bio-SC-LC \\
$w$ & 1 & the edge weight itself & inf-USAir97 \\
\end{tabular}
\end{ruledtabular}
\end{table}

Each run starts from coordinates drawn independently and uniformly from $[0,1]^p$ and relaxes them by stress majorization, the scaling by majorizing a complicated function (SMACOF) algorithm~\cite{deleeuw1977applications,deLeeuwMair2009,borg2005modern}, followed by a quasi-Newton refinement with the limited-memory Broyden--Fletcher--Goldfarb--Shanno (L-BFGS-B) method~\cite{byrd1995limited,zhu1997algorithm,liu1989limited,MoralesNocedal2011}; Appendix~\ref{sm:numerical-validation} gives the algorithms and their stopping rules. Together, the objective, embedding dimension, initialization law, and relaxation rules define the protocol, and the reported spread is conditional on it. Unless stated otherwise, we use $M=500$ independent starts at $p=2$. In the networks we tested, further relaxation of the terminal configurations and a rescaling of the gradient supplied to the optimizer leave the results essentially unchanged (Appendix~\ref{sm:numerical-validation}). Holding the protocol fixed allows us to compare the distribution of terminal geometries under the empirical shortest-path metric with the distribution under each randomized metric.

\subsection{Network embedding inconsistency}\label{sm:nei}
Let $d_{ij}^{(a)}$ be the distance between nodes $i$ and $j$ in terminal configuration $a=1,\dots,M$, with sample mean $\bar d_{ij}$ and variance $\sigma_{ij}^2$ (divisor $M$). Setting $r_{ij}=\sigma_{ij}^2/\bar d_{ij}^{\,2}$, we define
\begin{equation}
\mathcal I=\frac{2}{N(N-1)}\sum_{i<j}r_{ij},\qquad
\mathcal S=\frac{2}{N(N-1)}\sum_{i<j}\bigl(r_{ij}-\mathcal I\bigr)^2 ,
\label{eq:I}
\end{equation}
and call $\mathcal I$ the NEI; $\mathcal S$ measures how unevenly the scatter is shared among node pairs. Since we compare each distance with its own average, $\mathcal I$ is invariant under rigid motions, including reflections, and under a common rescaling of all distances, so that we need not align the configurations. If a pair takes two lengths $d_1$ and $d_2$ with probabilities $f$ and $1-f$, respectively, then $r_{ij}=f(1-f)(d_1-d_2)^2/\bar d_{ij}^{\,2}$: the NEI combines how often the configurations differ with how much they differ.

Equation~\eqref{eq:I} is a sample estimate from $M$ terminal configurations. We write $\hat{\mathcal I}_M$ and $\hat{\mathcal S}_M$ when the ensemble size matters and $\mathcal I_\infty$ for the population value, that is, the limit $M\to\infty$ under the distribution of terminal configurations that the protocol induces; Appendix~\ref{sm:population} defines the population values and states the conditions under which the estimators converge, and Appendix~\ref{sec:app-estimation} examines their dependence on the ensemble size. The NEI also has a replica form. With the normalized pair distances $z_{ij}^{(a)}=d_{ij}^{(a)}/\bar d_{ij}$, collected for each terminal configuration in a vector $\mathbf z^{(a)}$, and the normalized replica distance $D_{ab}=\lVert\mathbf z^{(a)}-\mathbf z^{(b)}\rVert^2/[N(N-1)]$, one obtains
\begin{equation}
\hat{\mathcal I}_M=\frac{1}{M^2}\sum_{a,b}D_{ab}
\label{eq:replica}
\end{equation}
exactly, where the sum runs over all $M^2$ ordered pairs of terminal configurations (replicas, in the language of disordered systems), including identical pairs. The NEI is therefore the first moment of a normalized replica-distance distribution, and we need no overlap observable to define it (Appendix~\ref{sm:distance_of_replica}).

The NEI can be read in two ways, which Appendix~\ref{sm:phys} develops. In terms of information, it bounds the uncertainty that the spread across runs leaves in the pair distances: in a Gaussian approximation, the entropy of the logarithm of a pair distance, averaged over node pairs, is at most $\ln(2\pi e\,\mathcal I_\infty)/2$, and an average entropy lower by one bit means relative fluctuations of the pair distances that are smaller by a factor of two in the geometric mean over pairs. In terms of mechanics, it is the spread of the configurations at which the frustrated spring network of Sec.~\ref{sm:protocol} comes to rest. If the runs end in distinct classes of configurations, the NEI equals the probability that two replicas fall into different classes times the mean separation of the classes, so that the spread alone determines neither the number of classes nor their separation; resolving the two requires the curvature of the stress at the terminal configurations, which we examine in a separate paper~\cite{GimLeeB}.

\subsection{Networks and edge lengths}\label{sec:data}\label{sm:census}\label{sm:markers}
The census, that is, the set of 165 empirical networks that we embed, comprises 63 non-road networks in 14 categories~\cite{kim2018chile,batagelj2000some,nr,newman2006finding,rozemberczki2019gemsec,soc-hamsterster,massa2009bowling,opsahl2011anchorage,cho2014wormnet,bock2011network,kasthuri2015saturated,takemura2013visual,borgwardt2005protein,davis2011university,traud2012social,isella2011what,michalski2011matching,stehle2011high,eagle2006reality,watts1998collective,leskovec2010signed,adamic2005political} and 102 road networks~\cite{PhysRevLett.108.128701,nr}. We treat all networks as undirected, without self-loops or repeated edges: we connect two nodes if the data list an edge in either direction, remove self-loops, and merge repeated edges between the same pair, so that $d^{\rm G}_{ij}=d^{\rm G}_{ji}$. Edges can nevertheless differ in length. Each edge $(u,v)$ has a length $\ell_{uv}>0$, and $d^{\rm G}_{ij}$ is the smallest total length of a path between $i$ and $j$; Table~\ref{tab:ell} lists the convention for each data source. In 54 networks, every edge has unit length (unweighted networks). In the others, $\ell_{uv}$ is a geographic distance or a line length, or we obtain it from the weight $w$ that the data attach to the edge. Because $d^{\rm G}_{ij}$ is a distance, $\ell_{uv}$ must increase as the relation between $u$ and $v$ weakens, so the conversion depends on what the weight measures.

Where the weight measures the strength of a connection (passengers, routes, input--output coefficients, migrants, or log-likelihood scores of functional association~\cite{cho2014wormnet}), so that a larger weight means a closer relation, we use its inverse, $\ell_{uv}=1/w$ (seven networks), the standard choice in weighted shortest-path analyses~\cite{opsahl2010node}. Where the weight already measures a separation, we use it as the length, $\ell_{uv}=w$. This is the case for inf-USAir97, whose weights behave as distances: 99.8\% of its 12\,181 triangles satisfy the triangle inequality, and the 29 exceptions miss it by one unit of the last printed digit, against 31\% after we shuffle the weights among the edges. We do not use counts attached to edges (retweets, e-mails, food-web flows), and these edges have unit length. In five of the seven networks with $\ell_{uv}=1/w$, the data are directed (the three air-transport networks, econ-mbeacxc, and econ-psmigr1); there, a pair listed in both directions with different weights takes the larger of the two weights, and hence the shorter edge length; we do not combine the two weights.

For every source network, we removed self-loops and duplicate edges before extracting the giant connected component, and we recompute the shortest paths after each randomization. Appendix~\ref{sm:tables} lists all networks with their sizes, edge-length conventions, and scores. In the figures, marker shape and color indicate the category of a network. The 14 categories of non-road networks, with the number $n$ of networks in each, are
\cat{social}{\mkdiamond{cSocial}}{14},
\cat{brain}{\mkstar{cBrain}}{6},
\cat{power}{\mkplus{cPower}}{6},
\cat{retweet}{\mkcircle{cRetweet}}{6},
\cat{interaction}{\mkcross{cInteraction}}{5},
\cat{biological}{\mkpoly{cBiological}{5}{0}}{4},
\cat{collaboration}{\mksquare{cCollaboration}}{4},
\cat{web}{\mkpoly{cWeb}{6}{0}}{4},
\cat{chemistry}{\mkpoly{cChemistry}{3}{90}}{3},
\cat{ecology}{\mkpoly{cEcology}{3}{-90}}{2},
\cat{transportation}{\mkpoly{cTransportation}{3}{180}}{3},
\cat{economic}{\mkthindiamond{cEconomic}}{2},
\cat{infrastructure}{\mkpoly{cInfrastructure}{3}{0}}{2},
and \cat{technological}{\mkpoly{cTechnological}{8}{0}}{2}.
Road networks are circles colored by continent:
\cat{Asia}{\mkcircle{cAsia}}{20},
\cat{Africa}{\mkcircle{cAfrica}}{21},
\cat{Europe}{\mkcircle{cEurope}}{20},
\cat{Latin America}{\mkcircle{cLatinAmerica}}{20},
\cat{United States}{\mkcircle{cUS}}{20},
and \cat{road-minnesota}{\mkcircle{cRoadOther}}{1}.

\subsection{Null models}\label{sm:null-models}
A null model keeps some features of an empirical network and randomizes everything else, so that the comparison shows whether those features suffice to account for its NEI. The models of this section form a ladder: the first keeps only the size and density, the second adds the degrees (Sec.~\ref{sm:size-density}), and two further ones add the clustering (Sec.~\ref{sm:clustering-null}) or the fitted blocks (Sec.~\ref{sm:block-null}), the features of real networks that degree-preserving rewiring is known to destroy. We apply the last two to the 63 non-road networks only, because for the road networks already the first two place physical edge lengths without regard to node positions (Sec.~\ref{sec:road_network}).

\subsubsection{Size-and-density null models}\label{sm:size-density}
For each empirical network, we generate $R=50$ realizations of two null models; throughout, $R$ denotes the number of realizations of a null model, as $M$ denotes the number of runs on one network. The degree-preserving null starts from the empirical network and applies a symmetric, connectivity-preserving double-edge-switch chain~\cite{MaslovSneppen2002}; it preserves the labeled degree sequence, $N$, and $E$ exactly. The other null model, which keeps only the size and density, is derived from Erd\H{o}s--R\'enyi (ER) networks~\cite{ErdosRenyi1959}, and we call it ER-derived. It uses connected $G(N,E)$ networks, that is, networks drawn uniformly at random among those with $N$ nodes and $E$ edges and conditioned on connectedness. For sparse networks, in which a connected sample is unlikely, we instead take the giant connected component of a larger random network and accept it when its numbers of nodes and edges match $N$ and $E$ within $1\%$. This giant-component construction defines a different sampling law from uniform connected $G(N,E)$; the subscript $\mathrm{gnm}$, named after the NetworkX generator \texttt{gnm\_random\_graph}~\cite{Hagberg2008}, denotes the implemented ER-derived null throughout.

For weighted networks, each realization receives a random permutation of the empirical edge lengths, or a sample of them when its edge count differs from $E$; unweighted networks retain unit edge lengths. For spatially embedded networks, this permutation places physical lengths on rewired edges without regard to node positions; among the weighted non-road networks, only the two Chilean grids, weighted by line length, show the reversed ordering of the two null models, with a larger NEI under the degree-preserving null than under the ER-derived one, that occurs in most road networks (Sec.~\ref{sec:road_network}). We recompute shortest-path distances on each randomized network and then embed it with the same initialization law and relaxation protocol as the empirical network, using $M=50$ runs per realization. Appendix~\ref{sec:app-nulls} gives the lengths and acceptance rates of the chains, the acceptance window of the giant components, and the sampling rules for the edge lengths.

\subsubsection{Clustering-matched null model}\label{sm:clustering-null}
Real networks typically contain far more triangles than their degree-preserving randomizations, and a triangle fixes three mutual distances at once, so that clustering is an obvious candidate for what makes their embeddings reproducible. To test whether it accounts for the contrast, we use a null model that restores it. For the 63 non-road networks, we keep, in addition to $N$, $E$, and the degree sequence, the mean local clustering coefficient~\cite{watts1998collective} $\bar C=N^{-1}\sum_i 2t_i/[k_i(k_i-1)]$ (with $t_i$ the number of triangles at node $i$ and nodes of degree below two contributing zero) and the number of triangles $T$. Starting from the empirical network, a Metropolis annealing~\cite{Kirkpatrick1983} of the connected double-edge-switch chain drives both quantities to within $2\%$ of their empirical values (Appendix~\ref{sec:app-nulls-clu}). Matching $\bar C$ alone would let the triangles concentrate on low-degree nodes and lower $T$, which is why we fix both.

The chain reached the target in all ten realizations for 61 networks. For the other two, power-eris1176 and bio-WormNet-v3, marked $^{\S}$ in Table~\ref{tab:sbm-null}, it did not reach the target in any realization; we list their values in the table but do not include them in the counts below. We assign edge lengths as for the other nulls and relax each of the $R=10$ realizations $M=50$ times with the census protocol.

\subsubsection{Block-model null models}\label{sm:block-null}
Modules are the other feature that degree-preserving rewiring removes: it scatters the edges of a densely connected group over the whole network. To test whether such mesoscale structure accounts for the contrast, we add, for all 63 non-road networks (Table~\ref{tab:sbm-null}), two microcanonical block-model nulls that keep the number of edges between every pair of fitted blocks. The partition is the lowest level of a nested stochastic block model (SBM) fitted by minimizing the description length~\cite{Peixoto2014} (\texttt{graph-tool}, best of ten restarts); we infer it without degree correction, with $B$ blocks, for the SBM null and with degree correction~\cite{Karrer2011}, with $B_{\rm dc}$ blocks, for the degree-corrected SBM (DC-SBM) null. The DC-SBM null applies the connectivity-preserving double-edge-switch chain of the degree-preserving null and accepts a switch only if it keeps the number of edges between every pair of blocks, so that it preserves $N$, $E$, the degree sequence, and the block edge counts $e_{rs}$ exactly. The SBM null moves one edge at a time to a uniformly chosen node pair with its endpoints in the same pair of blocks, rejecting self-loops, multiple edges, and disconnection; it preserves $N$, $E$, the block sizes, and $e_{rs}$, but not the degrees. Both chains start from the empirical network, and we assign edge lengths as for the other nulls. In part of the networks, the DC-SBM chain reached its limit of proposals before the targeted number of accepted moves, so that its realizations may remain closer to the empirical network than a longer chain would leave them; Appendix~\ref{sec:app-nulls-block} reports this check and the contrast without these networks.

\subsubsection{Contrasts at equal ensemble size}\label{sec:contrast}
Each null realization has $M=50$ starts, whereas the empirical ensemble has $M=500$. Because the plug-in estimator depends on the ensemble size (Appendix~\ref{sm:finite-M}), we compare the two at equal $M$: the empirical reference is $\bar{\mathcal I}_{\rm real}$, the mean NEI of the real network over ten disjoint blocks of 50 starts (Table~\ref{tab:block-audit}). The block mean and the 500-run estimate $\mathcal I_{\rm real}$ agree within $10\%$ for 55 of the 63 non-road networks, with a median ratio of $0.97$. We use $R=50$ realizations of each size-and-density null model, $R=10$ of the clustering-matched one, and $R=5$--10 of each available block-model null (Table~\ref{tab:sbm-null}).

We express each contrast as a relative inconsistency, the ratio of the empirical block mean to the mean over the realizations of a null model. Angle brackets with a null-model subscript denote this mean over realizations, and the subscripts gnm, deg, clu, sbm, and dcsbm stand for the ER-derived, degree-preserving, clustering-matched, SBM, and DC-SBM null models, respectively. The ratios $\mathcal C_{\rm deg}=\bar{\mathcal I}_{\rm real}/\langle\mathcal I\rangle_{\rm deg}$ and $\mathcal C_{\rm gnm}=\bar{\mathcal I}_{\rm real}/\langle\mathcal I\rangle_{\rm gnm}$, where $\langle\mathcal I\rangle_{\rm deg}$ and $\langle\mathcal I\rangle_{\rm gnm}$ are the NEI averaged over the realizations of the degree-preserving and ER-derived controls, respectively, satisfy
\begin{equation}
\ln\mathcal C_{\rm gnm}=\ln\frac{\langle\mathcal I\rangle_{\rm deg}}{\langle\mathcal I\rangle_{\rm gnm}}+\ln\mathcal C_{\rm deg} ,
\label{eq:Cdecomp}
\end{equation}
which decomposes the logarithmic contrast between the real network and the ER-derived null into two null comparisons; it does not assign causal contributions to structural features.

\section{Results}\label{sec:results}
\subsection{Model networks and embedding dimension}\label{sec:models}
\begin{figure}[!t]
\centering

\includegraphics[width=0.455\textwidth]{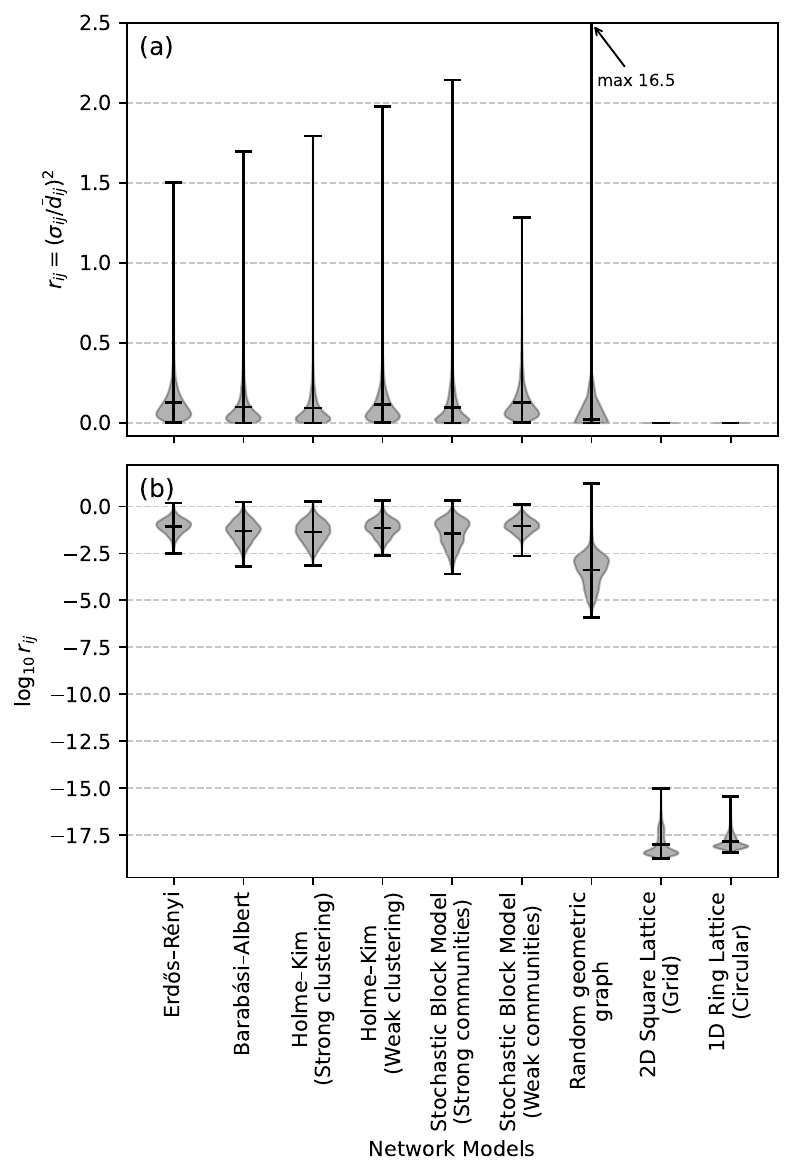}

\caption{Relative pairwise variability $r_{ij}=(\sigma_{ij}/\bar{d}_{ij})^{2}$ across node pairs of the model networks of Table~\ref{tab:models}, which lists their parameters ($N=100$; $381$--$411$ edges, $180$ for the 2D square lattice), on (a) linear and (b) logarithmic axes; $M=500$ terminal configurations, $p=2$. Horizontal bars mark the minimum, the maximum, and the mean over node pairs; the mean is $\mathcal{I}$ in (a) and the mean of $\log_{10}r_{ij}$ in (b); the maximum of the random geometric graph ($16.5$) lies off the linear scale, and an arrow marks it. The two lattices reach the numerical floor of the relaxation ($r_{ij}\sim10^{-17}$).}
\label{fig:violin_plot}

\end{figure}

Table~\ref{tab:models} and Fig.~\ref{fig:violin_plot} calibrate the observable on model networks under the census protocol. At $N=100$ and $p=2$, the square and ring lattices reach the numerical floor of the relaxation ($\mathcal I=6.6\times10^{-18}$ and $4.5\times10^{-18}$, respectively). An ER network with the same $N$ and $E$ as the ring gives $\mathcal I=0.126$. At nearly equal mean degree, the NEI of the model networks thus ranges from the numerical floor to above $0.1$, and the two lattices show that a frustrated metric, which leaves residual stress, need not produce any spread (Appendix~\ref{sm:phys-map}).

\begin{table}[!t]
\caption{Model networks at $N=100$ under the protocol of the empirical census
(uniform initial positions; SMACOF followed by L-BFGS-B; $M=500$; $p=2$).
ER denotes Erd\H{o}s--R\'enyi~\cite{ErdosRenyi1959}, BA Barab\'asi--Albert~\cite{BarabasiAlbert1999}, HK Holme--Kim~\cite{HolmeKim2002},
SBM stochastic block model~\cite{Holland1983}, RGG random geometric graph~\cite{DallChristensen2002},
SL square lattice, and RL ring lattice.
Each model is a single realization generated with NetworkX~\cite{Hagberg2008}. The parameters are the number $m$ of edges that each new node attaches (BA and HK), the probability $p_t$ that an attachment is followed by the closing of a triangle (HK), the edge probabilities $p_{\rm in}$ within and $p_{\rm out}$ between two blocks of 50 nodes (SBM), the connection radius $r$ for points placed uniformly at random in the unit square (RGG), the side lengths of the open lattice (SL), and the degree $k$ of the ring, in which each node is joined to its $k$ nearest neighbors (RL).
$E$, $\langle k\rangle$, and the mean clustering coefficient $C$ are those
of the realized networks.
At nearly equal $\langle k\rangle$ ($7.6$--$8.2$; $3.6$ for the square lattice),
$\mathcal I$ ranges from the numerical floor (lattices) to $0.13$.
Both moments of the two lattices lie at the numerical floor, and we do not
interpret their ratio. $\sqrt{\mathcal S}/\mathcal I$ is large when the spread
is concentrated on a few node pairs. The floor here ($\sim10^{-18}$
in $\mathcal I$) is set by the stopping tolerances of the double-precision
relaxation (further relaxation by Newton's method lowers it to $10^{-27}$--$10^{-30}$ in the
lattices of Sec.~\ref{sm:lattice-orbits}), whereas the census coordinates are
stored in single precision (floor $10^{-15}$--$10^{-14}$).}
\label{tab:models}
\footnotesize
\begin{ruledtabular}
\begin{tabular}{@{}llrrrccc@{}}
Model & Parameters & $E$ & $\langle k\rangle$ & $C$ &
$\mathcal I$ & $\mathcal S$ & $\sqrt{\mathcal S}/\mathcal I$ \\
\hline
ER & $E=400$ & 400 & 8.00 & 0.07 & 0.126 & 0.0143 & 0.95 \\
BA & $m=4$ & 384 & 7.68 & 0.19 & 0.100 & 0.0198 & 1.41 \\
HK (strong) &
{\scriptsize\shortstack[l]{$m=4$\\$p_t=0.4$}} &
381 & 7.62 & 0.28 & 0.0931 & 0.0197 & 1.51 \\
HK (weak) &
{\scriptsize\shortstack[l]{$m=4$\\$p_t=0.1$}} &
383 & 7.66 & 0.20 & 0.117 & 0.0200 & 1.21 \\
SBM (strong) &
{\scriptsize\shortstack[l]{$p_{\rm in}=0.140$\\$p_{\rm out}=0.023$}} &
390 & 7.80 & 0.09 & 0.0976 & 0.0192 & 1.42 \\
SBM (weak) &
{\scriptsize\shortstack[l]{$p_{\rm in}=0.097$\\$p_{\rm out}=0.065$}} &
398 & 7.96 & 0.07 & 0.129 & 0.0146 & 0.94 \\
RGG & $r=0.18$ & 411 & 8.22 & 0.65 & 0.0236 & 0.290 & 22.9 \\
\hline
SL (2D) & $10\times10$ & 180 & 3.60 & 0.00 &
$6.6\times10^{-18}$ & $1.6\times10^{-33}$ & --- \\
RL (1D) & $k=8$ & 400 & 8.00 & 0.64 &
$4.5\times10^{-18}$ & $3.5\times10^{-34}$ & --- \\
\end{tabular}
\end{ruledtabular}
\end{table}

\begin{figure}[!t]
\includegraphics[width=\columnwidth]{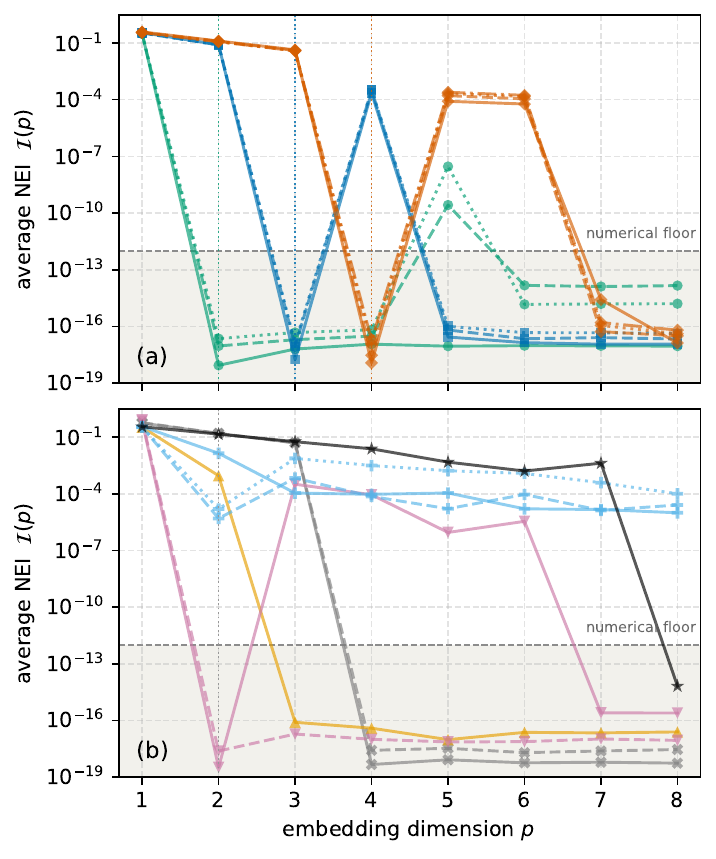}
\caption{Average NEI against embedding dimension $p$. (a) Open hypercubic lattices of dimension $d=2$ (circles; $N=100,400,900$), $d=3$ (squares; $N=125,512,1000$), and $d=4$ (diamonds; $N=81,256,625,1296$); dotted lines mark $p=d$, and the shaded band marks the numerical floor. (b) Controls: flat 2D torus (crosses; $N=100,400$), ring with $k=8$ (down triangles; $N=100,400$), triangular lattice (up triangles; $N=100$), 2D random geometric graphs~\cite{DallChristensen2002} with $r=0.10,0.15,0.25$ (pluses; $N=400$), and ER (stars; $N=400$). Line style orders the sizes (or radii) within each family. $M=500$ for $N\le256$ and 200 otherwise.}
\label{fig:model_dim}
\end{figure}

Figure~\ref{fig:model_dim} shows how the NEI of lattices and of control networks depends on the embedding dimension. Open hypercubic lattices of dimension $d$ first reach the numerical floor at $p=d$ for every size examined. For $d=3$ and $4$, the NEI rises again to $6\times10^{-5}$--$3\times10^{-4}$ at $p=d+1$, and for $d=4$ also at $p=d+2$, before it returns to the floor. Among the controls, the flat torus first reaches the floor at $p=4$, the ring at $p=2$, the triangular lattice at $p=3$, and the ER network only at $p=8$; the random geometric graphs do not reach it for $p\le8$.

\subsubsection{Symmetry-related states of the lattices}\label{sm:lattice-orbits}
The dimensional sweep shows why we must measure stress and spread separately. Two of the open hypercubic lattices of Fig.~\ref{fig:model_dim} give an example in which the whole spread above $p=d$ comes from automorphisms. For $d=3$, $N=125$ and $d=4$, $N=81$, the median stress at $p=d+1$ is $1.81\%$ and $0.27\%$ lower than at $p=d$, so configurations of higher stress do not cause the rebound; Table~\ref{tab:dimension-stress} shows the same at every size of the sweep. We reran both lattices from the first 100 census starts with the two gradient conventions of Appendix~\ref{sm:numerical-validation} (map A, which produced the census, and map B, with the exact gradient), and with map B and extended limits ($\texttt{maxfun}=10^6$, $\texttt{maxls}=50$); the three give the same $\mathcal I$ above the floor to a relative $10^{-7}$ and the same occupancies, so the rebound persists under gradient correction. Increased solver limits, and projected-Hessian checks confirm that the terminal configurations of these 100 starts (as well as those for $d=2$, $N=100$) are strict local minima, whereas we did not test the larger lattice sizes in Table~\ref{tab:dimension-stress}.

We count two terminal configurations as one labeled state when all pair distances agree to $10^{-6}$ of the largest, and as one orbit when they agree after a lattice automorphism, an element of the hyperoctahedral group $B_d$ of order $2^dd!$. At $p=d$ and at the largest $p$ tested ($p=5$ for $d=3$, $p=7$ for $d=4$), all terminal configurations form one state invariant under the whole group. At $p=4$ for $d=3$, they form three states with 35, 33, and 32 starts; at $p=5$ for $d=4$, four states with 31, 27, 26, and 16; and at $p=6$ for $d=4$, six.

In each case the states form a single orbit with the same stress to a relative $10^{-14}$. The stabilizer of each state has order 16, 96, and 64, respectively: the subgroup that maps one lattice axis to itself up to sign, $B_1\times B_{d-1}$ of order $2\cdot2^{d-1}(d-1)!$, in the first two cases and that preserves each pair of a split of the four axes into two pairs, $B_2\times B_2$ of order $(2^2\cdot2!)^2$, in the third; no element exchanging the two pairs fixes a state. In the variance decomposition of Appendix~\ref{sm:symmetry}, the NEI of these lattices is thus entirely the term between symmetry-related states. Above $p=d$, node labels alone carry the NEI in these two lattices: each terminal configuration has the same geometry up to a lattice automorphism, and the nonzero value records which of the symmetry-related states a run selects.

\begin{table}[!t]
\caption{Dimension sweep of the open hypercubic lattices of Fig.~\ref{fig:model_dim}, obtained with map A of Appendix~\ref{sm:numerical-validation} ($M$ terminal configurations per $p$). $F_d$ and $F_{d+1}$ are the median stresses at $p=d$ and $p=d+1$, respectively, and $\Delta F=100(F_{d+1}/F_d-1)$; for $N=100$, $125$, and $81$ the terminal configurations of the first 100 census starts are strict local minima (Sec.~\ref{sm:lattice-orbits}), whereas we did not test the larger sizes. We claim no value to be a global minimum. At $p=d$ the NEI is below $3\times10^{-17}$ for every size; for $d=2$ it remains below $10^{-16}$ at $p=3$ and 4.}
\label{tab:dimension-stress}
\centering
\scriptsize
\setlength{\tabcolsep}{2pt}
\begin{ruledtabular}
\begin{tabular}{rrrrrrrrr}
$d$ & $L$ & $N$ & $M$ & $F_d$ & $F_{d+1}$ & $\Delta F$ (\%) & $\mathcal I_{d+1}$ & $\mathcal I_{d+2}$ \\
\hline
2 & 10 & 100 & 500 & 2762.26 & 2616.01 & $-5.29$ & $6.45\!\times\!10^{-18}$ & $1.17\!\times\!10^{-17}$ \\
2 & 20 & 400 & 200 & 162098 & 151479 & $-6.55$ & $2.03\!\times\!10^{-17}$ & $3.13\!\times\!10^{-17}$ \\
2 & 30 & 900 & 200 & 1813990 & 1690220 & $-6.82$ & $4.84\!\times\!10^{-17}$ & $6.71\!\times\!10^{-17}$ \\
3 & 5 & 125 & 500 & 2921.35 & 2868.51 & $-1.81$ & $2.30\!\times\!10^{-4}$ & $2.79\!\times\!10^{-17}$ \\
3 & 8 & 512 & 200 & 102518 & 99113.1 & $-3.32$ & $3.18\!\times\!10^{-4}$ & $6.57\!\times\!10^{-17}$ \\
3 & 10 & 1000 & 200 & 576629 & 554467 & $-3.84$ & $3.40\!\times\!10^{-4}$ & $1.03\!\times\!10^{-16}$ \\
4 & 3 & 81 & 500 & 957.835 & 955.274 & $-0.27$ & $8.18\!\times\!10^{-5}$ & $5.88\!\times\!10^{-5}$ \\
4 & 4 & 256 & 500 & 13747.6 & 13636.4 & $-0.81$ & $1.62\!\times\!10^{-4}$ & $1.10\!\times\!10^{-4}$ \\
4 & 5 & 625 & 200 & 110860 & 109305 & $-1.40$ & $2.09\!\times\!10^{-4}$ & $1.46\!\times\!10^{-4}$ \\
4 & 6 & 1296 & 200 & 623421 & 611642 & $-1.89$ & $2.47\!\times\!10^{-4}$ & $1.70\!\times\!10^{-4}$ \\
\end{tabular}
\end{ruledtabular}
\end{table}

\subsection{Density and degrees}\label{sec:degrees}
\begin{figure}[!t]
\centering
\includegraphics[width=0.455\textwidth]{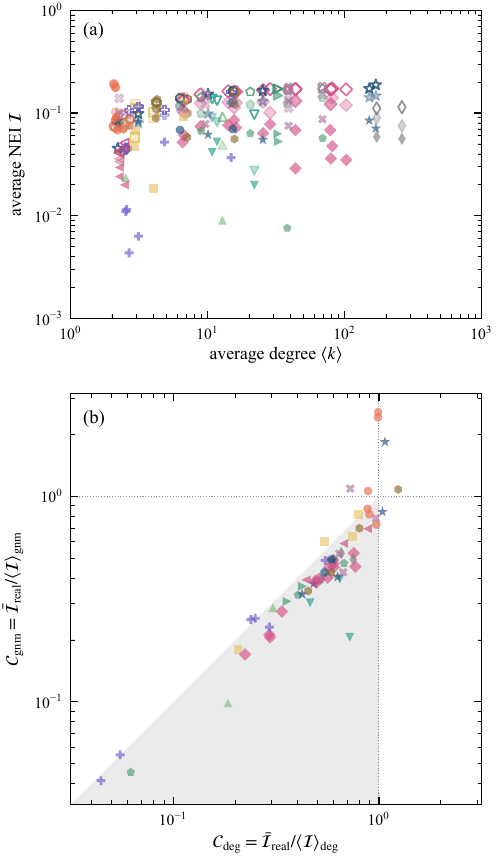}
\caption{Null contrasts of the 63 non-road networks.
(a) NEI against mean degree $\langle k\rangle$. Filled markers show the real-network block mean $\bar{\mathcal I}_{\rm real}$ (ten disjoint blocks of $M=50$); translucent markers with edges show degree-preserving null means and open markers ER-derived null means, each over $R=50$ realizations evaluated at $M=50$. The degree null preserves $N$, $E$, and the degree sequence; sparse ER-derived giant components match $N$ and $E$ approximately, with the edge-length assignment specified in Sec.~\ref{sm:null-models}.
(b) Relative inconsistencies $\mathcal C_{\rm deg}$ and $\mathcal C_{\rm gnm}$ [Eq.~\eqref{eq:Cdecomp}]. The shaded triangle, $\mathcal C_{\rm gnm}<\mathcal C_{\rm deg}<1$, is the ordering $\bar{\mathcal I}_{\rm real}<\langle\mathcal I\rangle_{\rm deg}<\langle\mathcal I\rangle_{\rm gnm}$; dotted lines mark $\mathcal C=1$.
Marker shape and color indicate category (Sec.~\ref{sm:markers}).}
\label{Fig-NEI real network}
\end{figure}

Across the 63 non-road networks, the median empirical-to-null ratios are $\mathcal C_{\rm deg}=0.588$ (interquartile range 0.42--0.75) and $\mathcal C_{\rm gnm}=0.449$ (0.32--0.60). The empirical NEI is below the respective null means in 60 and 57 networks, and below both in 56 (Fig.~\ref{Fig-NEI real network}). The ordering $\bar{\mathcal I}_{\rm real}<\langle\mathcal I\rangle_{\rm deg}<\langle\mathcal I\rangle_{\rm gnm}$, the shaded triangle of Fig.~\ref{Fig-NEI real network}(b), holds in 51 networks. In the 56 networks with both ratios below unity, $\ln\mathcal C_{\rm deg}$ accounts for a median $73\%$ of $\ln\mathcal C_{\rm gnm}$ [Eq.~\eqref{eq:Cdecomp}]: keeping the degree sequence closes about a quarter of the logarithmic distance between the real network and the ER-derived null, and most of it remains. Equation~\eqref{eq:Cdecomp} is an algebraic decomposition of null contrasts.
In 47 of the 56 non-road networks whose real-network estimate lies below both null means, $-\ln\mathcal C_{\rm deg}>(-\ln\mathcal C_{\rm gnm})/2$.
This compares the magnitudes of the two log contrasts, rather than identifying the fraction attributable to a particular structural feature. Three networks (two mouse brain networks and web-edu) have $\mathcal C_{\rm deg}=1.04$--$1.24$ ($\mathcal C_{\rm gnm}=0.841$, $1.84$, and $1.08$), and four others (ia-reality and three retweet networks) have $\mathcal C_{\rm gnm}=1.06$--$2.57$ with $\mathcal C_{\rm deg}<1$, so seven exceed at least one null mean [Fig.~\ref{Fig-NEI real network}(b)].

To express the contrast in information terms (Appendix~\ref{sm:info}), we evaluated the average entropy on the stored terminal configurations of 57 non-road networks, with ten real blocks of 50 and five degree-preserving realizations of 50, so that the real and the randomized ensembles both use $M=50$. It is lower in the real network in 55 of the 57, by a median of $0.77$~nats ($1.11$~bits) per labeled pair distance; the relative fluctuations of the pair distances are thus about $2.2$ times smaller in the real network than in its degree-preserving randomizations. The ratio of the geometric means has a median of $0.22$, against $0.57$ for the arithmetic ratio $\mathcal C_{\rm deg}$ in the same networks, and the entropy is $1.46$~bits lower than in the ER-derived null (lower in 53 of 58 networks). The difference shows no dependence on size (Spearman rank correlation $\rho_S=0.08$ with $N$). The two exceptions, bn-mouse-kasthuri-v4 and web-edu, are also the two networks with $\mathcal C_{\rm deg}>1$ in this set.

\begin{figure}[!t]
\centering
\includegraphics[width=0.455\textwidth]{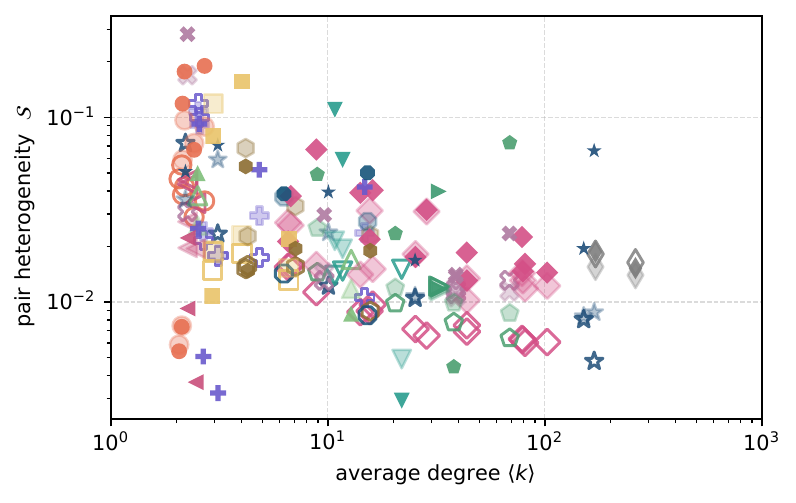}
\caption{Pair heterogeneity $\mathcal{S}$ against mean degree $\langle k\rangle$ for the 63 non-road networks. Filled markers show the real-network score ($M=500$ in this figure); translucent markers with edges and open markers show degree-preserving and ER-derived null means, respectively ($R=50$ realizations evaluated at $M=50$). Marker shapes and colors indicate category (Sec.~\ref{sm:markers}).}
\label{fig:sm_S_vs_deg}
\end{figure}

The pair heterogeneity $\mathcal S$, in contrast to $\mathcal I$, does not separate the empirical networks from their randomizations (Fig.~\ref{fig:sm_S_vs_deg}). At $M=500$, the real-network score exceeds both null means in 46 of the 63 non-road networks; for the first block of 50 terminal configurations, at the ensemble size of the null realizations, it does so in 37. Real networks thus have a lower mean scatter than their randomizations without sharing it more evenly among their node pairs.

\subsection{Modules and clustering}\label{sec:modules-clustering}
Table~\ref{tab:sbm-null} lists the null means and the relative inconsistencies for the block-model and clustering-matched null models of Secs.~\ref{sm:clustering-null} and \ref{sm:block-null}. Fitted blocks move the null model toward the real network: the plain SBM mean lies below the ER-derived mean in 52 of the 59 networks whose partition has more than one block, and the DC-SBM mean lies below the degree-preserving mean in 50 of 58. They do not reach it, since the real-network estimate lies below the SBM mean in 48 of 59 networks and below the DC-SBM mean in 47 of 58 (median ratios $0.92$ and $0.93$). The clustering-matched null behaves in the same way: over the 61 networks in which it reached its target, its mean lies below the degree-preserving mean in 45, and the real network lies below it in 57 (median ratio $0.73$). Each retained feature (degrees, fitted blocks, or clustering) thus moves the null mean toward the empirical value in most networks, and none closes the gap; the residual contrast reflects structure beyond these features.

The fitted partitions also connect the NEI to community detection, where the variation of partitions across repeated runs has served as a network observable~\cite{Kim2015, Kim2019, Lee2021}. Splitting the node pairs into intra- and inter-module pairs gives $\mathcal I=f_{\rm intra}\mathcal I_{\rm intra}+(1-f_{\rm intra})\mathcal I_{\rm inter}$ exactly, where $f_{\rm intra}$ is the fraction of intra-module pairs and $\mathcal I_{\rm intra}$ and $\mathcal I_{\rm inter}$ are the means of $r_{ij}$ over the two kinds. In all 58 real networks with more than one block of the degree-corrected partition, intra-module pairs scatter more than inter-module pairs (median ratio $2.74$), and in 49 of the 54 networks in which the two kinds can be compared at equal shortest-path distance, they do so there as well. This separation is, by itself, not a property of the real networks. With the same module labels, the ER-derived null has a median ratio of $1.00$, and imposing the block structure lowers the inter-module scatter, in 56 of 59 networks from the ER-derived to the SBM null (median factor $0.40$), while it raises the intra-module scatter (median factor $1.39$).

Relative to the block-model null models, the real networks are more reproducible in both kinds of pairs: they lower the intra-module scatter in 45 of 59 networks for the SBM null and in 47 of 58 for the DC-SBM null, and the inter-module scatter in 41 of 59 and 43 of 58, respectively (Table~\ref{tab:intra-inter}). Intra-module pairs make up a median of 6\%--7\% of all pairs, and yet their median share of the gap to the null mean is 40\% for the SBM and 37\% for the DC-SBM. The small fraction of intra-module pairs thus carries a disproportionate share of the difference. Appendix~\ref{sec:app-modules} gives the definitions, the counts for both partitions, and a check of whether modules move as rigid units between terminal configurations.

\subsection{Tests of alternative explanations}\label{sec:robust}
The contrast with the degree-preserving null model could have a simpler origin than the organization of the real network. Appendix~\ref{sec:app-robust} examines five possibilities, and none of them accounts for the contrast. First, a randomization changes the distribution of shortest-path distances, so that a real network could have a lower NEI merely through a different mix of near and distant pairs. Comparing node pairs at equal shortest-path distance, with the null reweighted to the empirical distance distribution, leaves the ratio below unity in 24 of the 25 non-road networks with $N\le1000$ (median $0.62$), and in all 25 once we keep one node per class of twins, nodes with identical neighborhoods whose exchange leaves the stress unchanged. Second, a real network might scatter less only because its shortest-path distances are easier to realize in $\mathbb R^p$. Against degree-preserving randomizations of other networks matched in normalized stress, that is, in the stress of a terminal configuration divided by the sum of the squared shortest-path distances, the real network lies below the matched reference in 51 of the 63 non-road networks, and about half of the logarithm of the contrast remains.

Third, the contrast survives a change of protocol. In the same 25 networks, relaxing the Kamada--Kawai weighted stress~\cite{KamadaKawai1989} leaves the real network below its degree-preserving randomizations in all 25 (median ratio $0.45$; $\rho_S=0.81$ with the census values), and starting from classical MDS plus noise leaves it below in 21. Fourth, the contrast does not rest on a part of the sample: it holds in both halves of the sample split at the median $N$, in all 14 category medians, and in the unweighted networks, and the ratio has no rank correlation with $N$. Fifth, ranking the first block of each network among its own null realizations selects 53 of the 63 non-road networks for the degree-preserving randomization and 50 for the ER-derived null at a nominal false-discovery-rate level of $0.05$; we report these labels as the output of the randomization procedure, without a guarantee on the false-discovery rate.

\subsection{Road networks}\label{sec:road_network}
\begin{figure}[!t]
\centering
\includegraphics[width=0.35\textwidth]{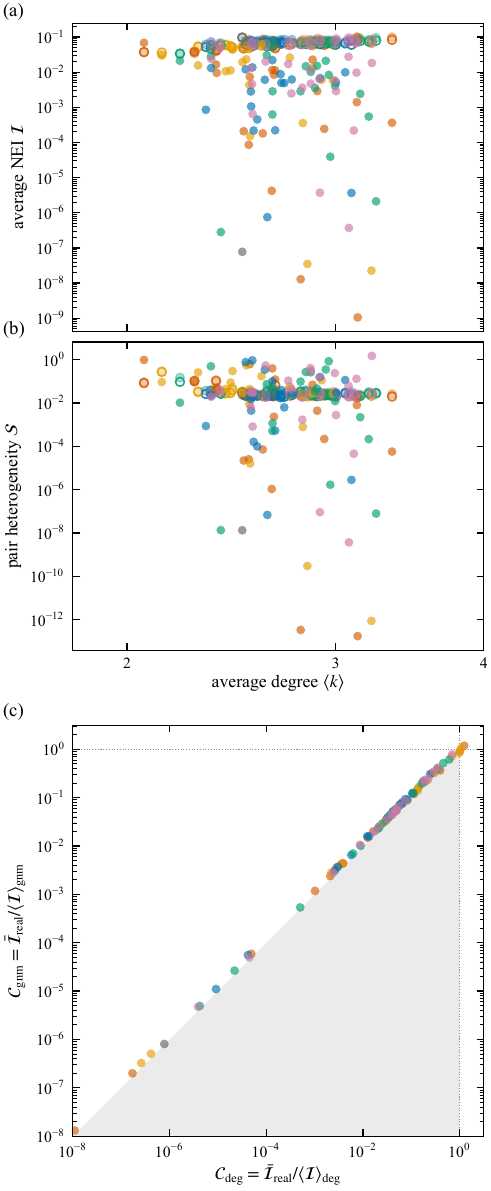}

\caption{Null contrasts for the 102 road networks of Table~\ref{tab:road} (street networks within 2~km of 101 city centers and road-minnesota; circles colored by continent, gray for road-minnesota). (a) Average NEI $\mathcal{I}$ and (b) pair heterogeneity $\mathcal{S}$ against mean degree $\langle k\rangle$. Filled circles show empirical scores at $M=500$; translucent and open circles show degree-preserving and ER-derived null means, respectively, each over $R=50$ realizations evaluated at $M=50$. (c) Relative inconsistencies $\mathcal{C}_{\mathrm{gnm}}$ against $\mathcal{C}_{\mathrm{deg}}$ evaluated at the common block size $M=50$ for the 95 road networks above the numerical floor (13 networks with $\mathcal{C}_{\mathrm{deg}}<10^{-3}$ lie below the plotted range). Dotted lines mark $\mathcal{C}=1$ and the shaded triangle indicates $\mathcal{C}_{\mathrm{gnm}}<\mathcal{C}_{\mathrm{deg}}<1$. Because the nulls place empirical edge lengths on rewired edges without regard to node positions, these contrasts do not separate topology from spatial layout.}
\label{fig:nei_degree_road}
\end{figure}

Road networks differ from the other networks in that their nodes have positions in physical space and their edge lengths are geographic distances, so that the embedding has a natural reference, the map itself. We therefore report them separately. For the road networks---comprising the 101 city street networks ($\ell_{uv}=d_{\rm gc}$) and the state-level highway network \texttt{road-minnesota} ($\ell_{uv}=1$), as distinct from the coarse-grained continental route backbone \texttt{inf-euroroad} grouped with non-road infrastructure---the median of the 500-run estimates $\mathcal I_{\rm real}$ over all 102, $4.9\times10^{-3}$, lies an order of magnitude below that of the non-road networks, $0.064$, and seven of the 102, such as Osaka and Mexico City, lie at the numerical floor. Above the floor, 92 of the 95 lie below both randomizations, with a median $\mathcal C_{\rm deg}=0.043$ (Fig.~\ref{fig:nei_degree_road}).

We cannot, however, read this contrast as that of the non-road networks: both randomizations assign the great-circle lengths of the edges at random, so that the length of an edge no longer reflects the distance between its end nodes, and the degree-preserving randomization is even broader than the ER-derived null in 90 of the 95 networks, reversing the order found above. Their estimates are also more sensitive to sampling, with the two halves of 250 terminal configurations differing by more than $10\%$ in 35 of the 87 road networks with $\mathcal I>10^{-6}$. For Bangkok, the ratio of the block mean to the 500-run estimate falls to $0.15$ (Table~\ref{tab:block-audit}), consistent with a few distant terminal configurations that dominate the variance of the 500 runs and enter few blocks of 50. We therefore report the road networks as a descriptive result and leave the randomization that respects their spatial embedding to future work.

\subsection{Greedy routing and pair-level disagreement}\label{sm:navigation-definition}
If the NEI describes how reproducible the geometry is, it should matter for a process that uses the geometry. Greedy routing is the simplest such process, because each of its steps depends only on the distances from the neighbors of the current node to the target. We ask two questions: whether the overall success rate is reproducible across runs, and whether the same journeys succeed in each run. On each terminal configuration $a=1,\dots,M$ ($M=500$), strict greedy routing~\cite{Kleinberg2000,Boguna2009}, a simpler relative of the backtracking navigators of Refs.~\cite{PhysRevLett.108.128701, Lee2012PRE}, steps from the current node $u$ to the neighbor $v$ minimizing the Euclidean distance $d_{vt}^{(a)}$ to the target $t$, failing if no neighbor satisfies $d_{vt}^{(a)}<d_{ut}^{(a)}$. For each of the 84 routed networks (the 63 non-road networks, the 20 Asian city road networks, and road-minnesota), we sample $n_t$ target nodes ($n_t=64$, 32, and 16 for $N<2000$, $2000\le N<5000$, and $N\ge5000$, respectively) once without replacement and reuse them across all $M$ configurations; every node other than the target, including the other targets, serves as a source, so that $N_{\rm pair}=n_t(N-1)$. Among neighbors at the same distance from the target, we choose the first in the adjacency list. The configuration-level success rate $p_s^{(a)}$ is the fraction of the $N_{\rm pair}$ journeys that succeed in configuration $a$, and ${\rm CV}[p_s]$ is the standard deviation of $p_s^{(a)}$ over the $M$ configurations (divisor $M$) divided by its mean.

Let $y_e^{(a)}\in\{0,1\}$ denote whether source--target journey $e$ succeeds in configuration $a$, with configuration-level success rate $p_s^{(a)}$, journey-level success probability $f_e=M^{-1}\sum_{a=1}^M y_e^{(a)}$, and overall mean success rate $\bar f$ averaged over evaluated journeys. Two independent draws from the $M$ terminal configurations disagree on a randomly chosen journey with probability $D_{\rm route}=2\bigl[\sum_e f_e(1-f_e)\bigr]/N_{\rm pair}$, where $N_{\rm pair}$ is the number of evaluated source--target pairs. Since $D_{\rm route}\le 2\bar f(1-\bar f)$ at fixed $\bar f$ by concavity (with equality when $f_e=\bar f$ for all journeys), normalizing via $\nu_{\rm pair}=D_{\rm route}/[2\bar f(1-\bar f)]$ (defined as $0$ if $\bar f\in\{0,1\}$) isolates the route turnover between replicas from differences in mean navigability.

\begin{figure}[!t]
\centering
\includegraphics[width=0.455\textwidth]{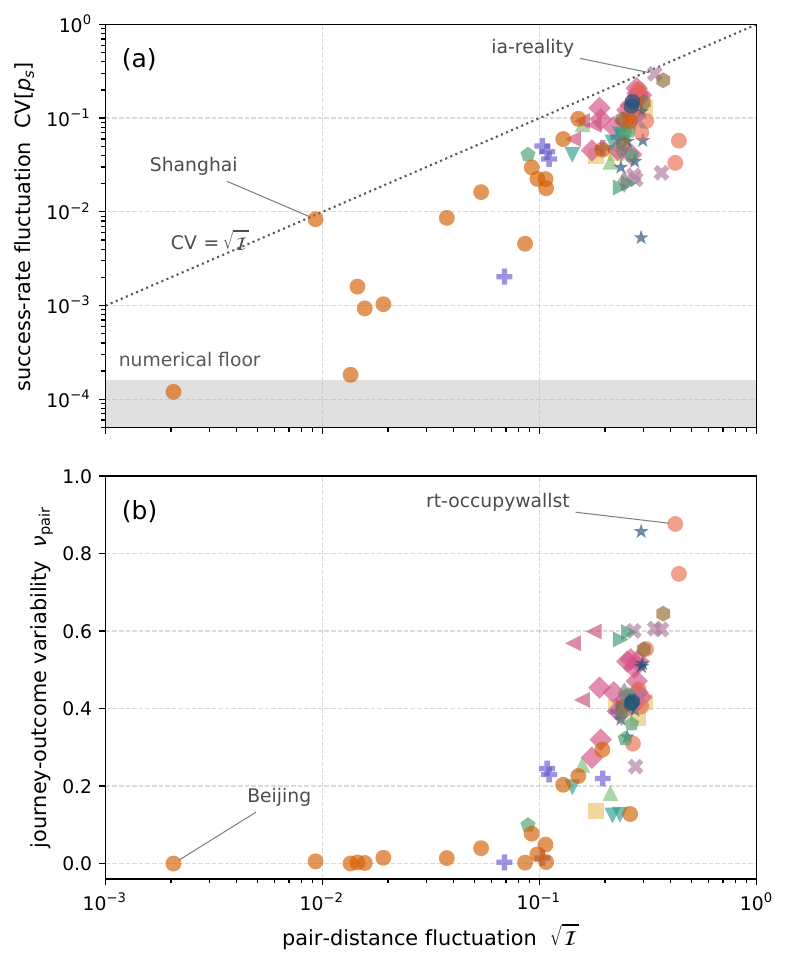}
\caption{Greedy routing on the terminal configurations of the 84-network routing sample (the 63 non-road networks, the 20 Asian city road networks, and road-minnesota) against $\sqrt{\mathcal I}$, the root-mean-square relative deviation of a pair distance from its mean, which has the scale of a coefficient of variation. (a) Coefficient of variation (standard deviation over mean) ${\rm CV}[p_s]$ of the success rate $p_s$ over the $M=500$ configurations; the dotted line marks ${\rm CV}[p_s]=\sqrt{\mathcal I}$, and we draw Beijing, zero to machine precision, in the shaded band. (b) Journey-outcome variability $\nu_{\rm pair}$, the probability that two configurations disagree on a journey, normalized by its maximum at the observed mean success rate: 0 when every journey always or never succeeds and 1 when all journeys succeed with the same probability. For each network, we draw 16--64 targets (Sec.~\ref{sm:navigation-definition}) once and reuse them across all configurations; for each target, all other $N-1$ nodes serve as sources, including the other sampled targets. Markers as in Fig.~\ref{Fig-NEI real network}, with the Asian road networks shown as orange circles; Osaka, Taipei, Manila, and road-minnesota ($\sqrt{\mathcal I}<10^{-3}$) lie outside the plotted range but contribute to the correlations.}
\label{fig:navigation}
\end{figure}

For the fixed target sets, the coefficient of variation of aggregate greedy-routing success across terminal configurations is generally smaller than $\sqrt{\mathcal I}$, the root-mean-square coefficient of variation of pair distances [Fig.~\ref{fig:navigation}(a)]. The dotted line in Fig.~\ref{fig:navigation}(a), ${\rm CV}[p_s]=\sqrt{\mathcal I}$, compares two dimensionless fluctuations and is not a bound. Since $\mathcal I$ is the mean over node pairs of the squared coefficient of variation of a pair distance, $\sqrt{\mathcal I}$ is the root-mean-square relative fluctuation of the distances that enter the routing rule, whereas ${\rm CV}[p_s]$ is the relative fluctuation of its aggregate outcome. A network below the line therefore has a success rate that is more reproducible than its pair distances. We expect this when the outcomes of different journeys fluctuate largely independently, because $p_s$ averages $N_{\rm pair}$ of them, but we do not derive it: a change of the configuration that flips many journeys together would place a network above the line.

Which specific journeys succeed, however, changes substantially across replicas. In non-road networks, $\nu_{\rm pair}$ has a median of $0.42$ and grows with $\sqrt{\mathcal I}$ [Fig.~\ref{fig:navigation}(b)], with $\rho_S=0.67$ ($\rho_S=0.83$ across all 84 networks), and the correlation persists within terciles of the mean success rate ($\rho_S=0.66$--$0.70$), whereas for the unnormalized disagreement it does not ($\rho_S=0.05$). A larger spread of the pair distances thus accompanies a greater disagreement about which journeys succeed, even where the aggregate success rate is reproducible.

\subsection{Empirical networks across embedding dimensions}\label{sm:emp-dim}
To verify that the contrast $\mathcal C_{\rm deg}<1$ in empirical
non-road networks is not an artifact of two-dimensional projection
and to check whether empirical networks exhibit a sharp dimensional
drop akin to the lattices of Fig.~\ref{fig:model_dim}(a), we evaluate
the 63 non-road networks across embedding dimensions $1\le p\le5$ under
the same initialization and relaxation protocol. Each empirical network with $N<1000$ has $M=500$ runs (ten blocks of 50), and each network with $N\ge1000$ has $M=200$ (four blocks); the degree-preserving null has $R=10$ and $R=5$ realizations of $M=50$ runs, respectively, at $p\in\{1,3,4,5\}$. The estimator is the same in both size ranges---the mean over disjoint blocks of 50 runs and over realizations of 50 runs---so the ranges differ only in the number of blocks and realizations averaged, which sets the precision of $\bar{\mathcal I}_{\rm real}(p)$ and $\langle\mathcal I(p)\rangle_{\rm deg}$ but not their expectation.

\begin{figure}[!t]
\centering
\includegraphics[width=0.43\textwidth]{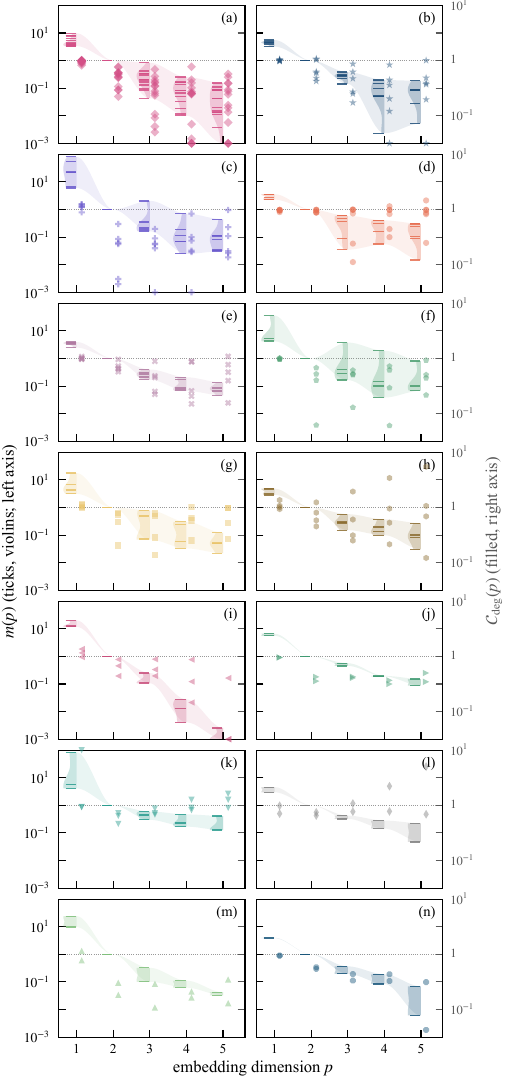}
\caption{Embedding-dimension dependence of the 63 non-road networks; panels (a)--(n) are the categories in the order of Sec.~\ref{sm:markers}. Short horizontal ticks and half violins (left axis) show $m(p)=\bar{\mathcal I}_{\rm real}(p)/\bar{\mathcal I}_{\rm real}(2)$ for each network and its distribution within the category; ribbons join the category ranges at adjacent $p$. Filled markers (right axis) show $\mathcal C_{\rm deg}(p)=\bar{\mathcal I}_{\rm real}(p)/\langle\mathcal I(p)\rangle_{\rm deg}$; Sec.~\ref{sm:emp-dim} gives the block sizes and numbers of realizations. One dotted line marks both $m=1$ and $\mathcal C_{\rm deg}=1$; values outside the axes are drawn at the edge (ENZYMES-g295 and -g297 reach the numerical floor at $p=5$).}
\label{fig:emp_dim}
\end{figure}

Figure~\ref{fig:emp_dim} (ticks and half violins) shows the normalized trajectory
$m(p)=\bar{\mathcal I}_{\rm real}(p)/\bar{\mathcal I}_{\rm real}(2)$. In contrast to the open lattices of Fig.~\ref{fig:model_dim}, whose NEI reaches the numerical floor of the relaxation at $p=d$ and, in the two lattices examined state by state, rises above it through symmetry-related states of equal stress (Sec.~\ref{sm:lattice-orbits}), no empirical non-road network reaches the floor for $p\le4$; at $p=5$, the chemical-compound networks ENZYMES-g295 and ENZYMES-g297 ($N=123$ and 121) do. The median of $m(p)$ decreases with $p$ [$m(3)=$\,0.29 and $m(4)=$\,0.11], but not every trajectory is monotone: bio-DM-CX and power-US-Grid have $m(3)=3.79$ and $2.06$, respectively.
Comparing each network at equal $M=50$ against its degree-preserving
randomizations at $p>2$ (Fig.~\ref{fig:emp_dim}, filled markers),
$\bar{\mathcal I}_{\rm real}(p)$ lies below $\langle\mathcal I(p)\rangle_{\rm deg}$ in 60 of the 63 networks
at $p=3$ (median $\mathcal C_{\rm deg}=$\,0.41) and 58 of
63 at $p=4$ (median $\mathcal C_{\rm deg}=$\,0.33), so that
the contrast persists beyond $p=2$.

\section{Summary and outlook}\label{sec:summary}
We have shown that the run-to-run variation of a network embedding, usually discarded as error, is a reproducible property of the network. Under a fixed relaxation protocol, the NEI measures how tightly the topology of a network constrains the geometry that the relaxation produces, and it quantifies how much more tightly real networks are constrained than their randomizations. The difference is not accounted for by density, degrees, fitted modules, or clustering. The topology of a real network thus carries structural information beyond these features: translated into geometry, it leaves the pair distances less uncertain.

The protocol is metric MDS from random initial coordinates, in which each run is an athermal relaxation of a frustrated spring network whose rest lengths are the shortest-path distances. The NEI is the mean relative variance of the pair distances across independent runs. It requires no alignment of the configurations, equals the mean normalized distance between replicas, and bounds the average entropy of the pair distances.

We applied this protocol to a census of empirical networks that comprises non-road networks from social, biological, technological, and infrastructure categories and a large set of urban road networks. Each network was compared with randomizations that preserve progressively more of its structure, from size and density to degrees, fitted blocks, or clustering, embedded by the same protocol and evaluated at equal ensemble size. The road networks, whose NEI lies an order of magnitude below that of the other networks, were treated descriptively, because the randomizations used in this work ignore the positions of their nodes.

Among the model networks, lattices reach the numerical floor when the embedding dimension equals their own, although their stress does not vanish, and above that dimension symmetry-related states of equal stress can carry the whole spread; stress and spread are therefore separate properties of an embedding. Nearly all the non-road networks have a lower NEI than their degree-preserving randomizations, and the average entropy of a pair distance is lower by about one bit. Preserving the degrees closes about a quarter of the logarithmic distance to the ER-derived null model, and preserving the fitted blocks or the clustering reduces the remainder without removing it. The contrast persists when node pairs are compared at equal shortest-path distance, when twin nodes are merged, under a different objective or initialization, and at higher embedding dimensions; lower residual stress explains about half of its logarithm. Within a network, distances inside modules fluctuate more than distances between modules, and in greedy routing the disagreement between runs about which journeys succeed grows with the NEI. These statements are conditional on the protocol, and they compare ensembles without assigning causal contributions to individual structural features.

Which terminal configurations produce the spread is a separate question. The same spread can arise from a few well-separated states or from many nearby ones, and the lattices and the twin nodes show that states related by symmetry contribute when the nodes retain their labels; we resolve the terminal configurations by the Hessian spectra of the stress in Ref.~\cite{GimLeeB}. The test itself requires only repeated relaxations of a constrained energy. It therefore extends to other embedding objectives once the initialization, the relaxation rules, and a matched null ensemble are specified, to directed networks through symmetrized distances or separate source and target coordinates, and to road networks once a randomization respects their spatial embedding. In practice, the NEI and its pair-level terms $r_{ij}$ indicate how far the distances of a single embedding can be trusted before it guides navigation or prediction.

\begin{CJK*}{UTF8}{}
\begin{acknowledgments}
We thank Juha Sim ({\kofont 심주하}) and Jihyeon Jang ({\kofont 장지현}), whose undergraduate course projects motivated this research. We also sincerely thank Daekyung Lee ({\kofont 이대경}), Mi Jin Lee ({\kofont 이미진}), and Hye Jin Park ({\kofont 박혜진}) for their insightful comments on embedding dimensionality and more sophisticated null models, including communities for comparison. We are also grateful to Mason A. Porter for his interest in our work and for pointing us to disordered metamaterial networks as test cases for future studies. This research was supported by the National Research Foundation of Korea (NRF) under the grant RS-2026-25468383 (S.H.L.).
\end{acknowledgments}
\end{CJK*}

\section*{Data availability}
The data that support the findings of this article are openly available. The empirical networks are available from the public sources cited in Sec.~\ref{sec:data}, and the per-network results that underlie the figures and tables are available in a public repository~\cite{GimLeeCode}.

\appendix

\section{Properties and interpretations of the network embedding inconsistency}\label{sm:phys}
This appendix first defines the population values of the NEI and its replica form, on which the other appendices rely, and then develops its two readings. In terms of information, the NEI bounds the uncertainty that the spread across runs leaves in the pair distances (Appendix~\ref{sm:info}). In terms of mechanics, it is the spread of the configurations at which an elastic network comes to rest, which we relate to the energy landscape of that network (Appendices~\ref{sm:phys-map} and \ref{sm:landscape}).

\subsection{Population values and sample estimators}\label{sm:population}
The NEI is a property of a network $G$ together with a protocol $\Pi$, which fixes the embedding dimension $p$, the initial distribution $\nu$, and the relaxation, SMACOF followed by L-BFGS-B with their stopping rules; the network enters only through the shortest-path distances $d^{\rm G}_{ij}$. The relaxation is a deterministic map $\Phi_{G,\Pi}$ from initial to terminal configurations. The terminal distribution $\mu_{G,\Pi}$ is therefore the distribution of $\Phi_{G,\Pi}(X_0)$ when the initial configuration $X_0$ is drawn from $\nu$, here uniform on $[0,1]$ in each coordinate. In the notation of measure theory, it is the push-forward of the initial distribution, $\mu_{G,\Pi}=(\Phi_{G,\Pi})_\#\nu$, where the subscript $\#$ denotes the image of a measure under a map. Runs with independent seeds give independent and identically distributed configurations $X^{(1)},\dots, X^{(M)}$ from it. A terminal configuration is the end point of $\Pi$, not a certified local minimum.

With the mean $m_{ij}=\langle d_{ij}\rangle$ and $\rho_{ij}=\mathrm{Var}\,d_{ij}/m_{ij}^2$ under $\mu_{G,\Pi}$, where angle brackets denote averages over the terminal distribution, the population values, that is, the limits $M\to\infty$ of the sample estimators, are
\begin{equation}
\mathcal I_\infty(G,\Pi)=\frac{2}{N(N-1)}\sum_{i<j}\rho_{ij} ,
\end{equation}
\begin{equation}
\mathcal S_\infty(G,\Pi)=\frac{2}{N(N-1)}\sum_{i<j}\bigl(\rho_{ij}-\mathcal I_\infty\bigr)^2 ,
\end{equation}
and Eq.~\eqref{eq:I} is their plug-in estimator, which we write as $\hat{\mathcal I}_M$ and $\hat{\mathcal S}_M$ when the ensemble size matters. For a fixed finite network, a bounded initialization law, and relaxation that does not increase $F$, each pair obeys $|d_{ij}-d^{\rm G}_{ij}|\le\sqrt{F(X)}\le\sqrt{F(X_0)}$ at the terminal configuration $X$, so that all moments of the pair distances are finite. When all $m_{ij}>0$, the plug-in estimator $\hat{\mathcal I}_M$ is then consistent and has a delta-method limit. A normal confidence interval further requires a nondegenerate limiting variance and enough sampling of the classes of terminal configurations that dominate $\mathcal I$; for a finite mixture with the smallest occupancy $v_{\min}$, the condition $Mv_{\min}\gg1$ is a heuristic for coverage, not a general condition of the central limit theorem. The block standard errors of Appendix~\ref{sm:finite-M} refer to $\bar{\mathcal I}_{\rm real}$; they neither certify that the runs have sampled all basins nor estimate the error of $\hat{\mathcal I}_{500}$.

\subsection{Distance between replicas}\label{sm:distance_of_replica}
We collect the normalized pair distances $\zeta_{ij}=d_{ij}/m_{ij}$ of a terminal configuration, one for each of the $N(N-1)/2$ node pairs, in a vector $\zeta$, and write $\lVert\cdot\rVert$ for the Euclidean norm of such a vector. For two independent terminal configurations $a$ and $b$, with vectors $\zeta^{(a)}$ and $\zeta^{(b)}$,
\begin{equation}
\mathcal I_\infty=\frac{1}{N(N-1)}\,\Bigl\langle\bigl\lVert\zeta^{(a)}-\zeta^{(b)}\bigr\rVert^2\Bigr\rangle=\frac{2}{N(N-1)}\,\Bigl\langle\bigl\lVert\zeta-\mathbf 1\bigr\rVert^2\Bigr\rangle,
\label{eq:trcov}
\end{equation}
where $\mathbf 1$ is the vector whose components are all one. It is the mean of $\zeta$, because $\langle\zeta_{ij}\rangle=\langle d_{ij}\rangle/m_{ij}=1$ for every pair, whereas the variance of a component is not fixed: $\mathrm{Var}\,\zeta_{ij}=\rho_{ij}$. The second expression is therefore $2\sum_{i<j}\rho_{ij}/[N(N-1)]$, the definition of $\mathcal I_\infty$, and it equals the first because the squared difference of two independent copies of a variable averages to twice its variance. Thus, $\mathcal I_\infty$ is the variance of $\zeta$ summed over its components and divided by the number of pairs.

Defining $D_{ab}^{(\infty)}=\lVert\zeta^{(a)}-\zeta^{(b)}\rVert^2/[N(N-1)]$ gives $\mathcal I_\infty=\langle D_{ab}^{(\infty)}\rangle$. For the sample estimator, the normalization is instead $z_{ij}^{(a)}=d_{ij}^{(a)}/\bar d_{ij}$, and Eq.~\eqref{eq:replica} holds exactly. The sum in Eq.~\eqref{eq:replica} includes identical pairs, whose contribution vanishes; hence, $\hat{\mathcal I}_M$ is $(M-1)/M$ times the average of $D_{ab}$ over distinct ordered pairs for the same sample normalization.

\subsection{Information-theoretic interpretation}\label{sm:info}
Information theory measures the uncertainty of a random variable by its entropy~\cite{CoverThomas2006}. For a reader who knows the entropy from statistical mechanics, the correspondence is direct: as the Boltzmann entropy is the logarithm of the number of accessible states, the entropy of a continuous variable, called its differential entropy, is the average of the negative logarithm of its probability density and thus, in effect, the logarithm of the width of its distribution. Its value depends on the unit in which the variable is measured, but the difference between the entropies of two distributions does not: it is the logarithm of the ratio of their widths. With the natural logarithm, the unit is the nat; dividing by $\ln2$ gives bits, and one bit less means a distribution half as wide.

We apply this to the logarithm of a pair distance, $\ln d_{ij}$, and show in three steps that the NEI bounds the entropy. First, we write $d_{ij}=m_{ij}(1+\varepsilon_{ij})$, so that the relative deviation $\varepsilon_{ij}$ has zero mean and variance $\rho_{ij}$. When the relative spread is small, $\rho_{ij}\ll1$, the expansion $\ln d_{ij}\simeq\ln m_{ij}+\varepsilon_{ij}$ gives $\mathrm{Var}\,\ln d_{ij}\simeq\rho_{ij}$. Second, a Gaussian variable of variance $s^2$ has the differential entropy $\ln(2\pi e\,s^2)/2=\ln(\sqrt{2\pi e}\,s)$~\cite{CoverThomas2006}, the logarithm of a width proportional to its standard deviation $s$. In a Gaussian approximation, the entropy of the logarithmic pair distance is therefore $\ln(2\pi e\,\rho_{ij})/2$, and the width is set by $\sqrt{\rho_{ij}}$, the coefficient of variation of the pair distance. This entropy does not depend on the overall scale, because a common rescaling of the distances only shifts $\ln d_{ij}$.

Third, the logarithm is concave, so Jensen's inequality bounds the average of $\ln\rho_{ij}$ over pairs by the logarithm of the average of $\rho_{ij}$,
\begin{equation}
\frac{2}{N(N-1)}\sum_{i<j}\ln\rho_{ij}\le\ln\Biggl[\frac{2}{N(N-1)}\sum_{i<j}\rho_{ij}\Biggr]=\ln\mathcal I_\infty ,
\label{eq:jensen}
\end{equation}
with equality only if all $\rho_{ij}$ are equal. The entropy of one pair is $[\ln(2\pi e)+\ln\rho_{ij}]/2$, so its average over pairs is the constant $\ln(2\pi e)/2$ plus half of the left-hand side of Eq.~\eqref{eq:jensen}. By the inequality, this average is at most $[\ln(2\pi e)+\ln\mathcal I_\infty]/2=\ln(2\pi e\,\mathcal I_\infty)/2$. A smaller NEI thus lowers the upper bound on the mean uncertainty of the pair distances in the embedding.

The left-hand side of Eq.~\eqref{eq:jensen} is the logarithm of the geometric mean of $\rho_{ij}$ over pairs, $\rho_{\rm geo}=\exp\{2[\sum_{i<j}\ln\rho_{ij}]/[N(N-1)]\}$, so that the average entropy itself equals $\ln(2\pi e\,\rho_{\rm geo})/2$ and Eq.~\eqref{eq:jensen} states that the geometric mean does not exceed the arithmetic mean, $\rho_{\rm geo}\le\mathcal I_\infty$. In a comparison of two ensembles, the constant $\ln(2\pi e)/2$ cancels, and their average entropies differ by half the logarithm of the ratio of their geometric means. Equivalently, an average entropy lower by one bit means that the relative fluctuation $\sqrt{\rho_{ij}}$ of a pair distance is smaller by a factor of two in the geometric mean over pairs. This entropy refers to one pair distance at a time, not to the configuration as a whole.

\subsection{Elastic-network mechanics}\label{sm:phys-map}
The protocol defines an athermal relaxation of an elastic framework whose natural lengths are the shortest-path metric. The metric acts as quenched disorder, and independent initial conditions generate replicas of the same protocol. The induced terminal distribution is a quench measure, rather than a Gibbs measure; the optimizer does not specify a physical time evolution. We place $N$ points in $\mathbb R^p$ and join every pair by a spring of rest length $d^{\rm G}_{ij}$. A Hookean spring stores an energy equal to half its stiffness times its squared extension, so that the stress $F$ of Eq.~\eqref{eq:stress}, which sums the squared extensions $(d_{ij}-d^{\rm G}_{ij})^2$ without a factor $1/2$, is the energy of springs of common stiffness $2$. The force on node $i$ is then $-\nabla_iF=-2\sum_{j\ne i}(d_{ij}-d^{\rm G}_{ij})(\mathbf x_i-\mathbf x_j)/d_{ij}$. The same factor $2$ distinguishes the two maps of Appendix~\ref{sm:numerical-validation}: the vector $g=\nabla F/2$ of map A is the gradient of the energy $F/2$ of springs of unit stiffness. The value of the stiffness sets only the unit of energy and does not move the stationary configurations.

Translations leave $F$ unchanged for every configuration and are therefore zero directions of the Hessian $H(X)$ of $F$ everywhere. For a rotation generator, an antisymmetric $p\times p$ matrix $A=-A^{\mathsf T}$, the invariance $F(Xe^{tA})=F(X)$ implies $\nabla F(Xe^{tA})=\nabla F(X)\,e^{tA}$, whose derivative at $t=0$ gives $H(X)[XA]=\nabla F(X)\,A$, so that rotations are zero directions only at stationary configurations. A stationary configuration with all $d_{ij}>0$, where $F$ is differentiable, and with an affine span of full dimension, thus has $p(p+1)/2$ symmetry-generated zero directions ($3$ for $p=2$); for a configuration of lower rank, the dimension of the actual group orbit applies, and reflections, being discrete isometries, add no continuous zero mode. The network is frustrated: the metric $d^{\rm G}$ is, in general, not realizable isometrically in $\mathbb R^p$, so that residual stress $F>0$ remains at the terminal configurations. Frustration does not imply many terminal configurations: the hop metrics of the square and ring lattice of Fig.~\ref{fig:violin_plot} are not Euclidean, so that $F>0$, and yet their labeled pair-distance variance reaches the numerical floor of the relaxation.

\subsection{Energy landscape}\label{sm:landscape}
The raw stress of metric MDS is the same function as the elastic energy of Appendix~\ref{sm:phys-map}, so that the result that the stress has several local minima~\cite{deleeuw1977applications} is a statement about the energy landscape of this system. Previous MDS studies compared solutions across starts by their fit and configurational similarity~\cite{BorgMair2017}. We instead compare the induced distribution of labeled pair distances across networks.

Suppose that the protocol converges almost surely to one of countably many isolated classes of minima, reached with probabilities $v_\alpha$ set by the initialization and relaxation, so that $\mu_{G,\Pi}=\sum_\alpha v_\alpha\,\delta_{[X_\alpha]}$, where $\delta$ denotes a point mass and $[X_\alpha]$ is the class of $X_\alpha$ under Euclidean isometries with the node labels kept. With $\zeta^{(\alpha)}$ the vector of the normalized pair distances $\zeta_{ij}^{(\alpha)}=d_{ij}(X_\alpha)/m_{ij}$ and $\lVert\cdot\rVert$ the Euclidean norm, the replica identity of Appendix~\ref{sm:distance_of_replica} gives
\begin{equation}
\mathcal I_\infty=\frac{1}{N(N-1)}\sum_{\alpha,\beta}v_\alpha v_\beta\,\bigl\lVert\zeta^{(\alpha)}-\zeta^{(\beta)}\bigr\rVert^2 .
\label{eq:landscape}
\end{equation}
Writing $\chi=1-\sum_\alpha v_\alpha^2$ for the probability that two replicas fall into different classes and
\begin{equation}
\Delta_{\rm sep}=\left\langle\frac{\lVert\zeta^{(\alpha)}-\zeta^{(\beta)}\rVert^2}{N(N-1)}\right\rangle_{\alpha\ne\beta}
\end{equation}
for the mean separation of distinct classes, an average over the pairs $\alpha\ne\beta$ with weights $v_\alpha v_\beta/\chi$, one obtains exactly $\mathcal I_\infty=\chi\,\Delta_{\rm sep}$ for $\chi>0$, without assuming that the classes are equidistant. Only when all distinct classes lie at the same normalized distance $D=\lVert\zeta^{(\alpha)}-\zeta^{(\beta)}\rVert^2/[N(N-1)]$ does this reduce to $\mathcal I_\infty=\chi D=D(1-1/\Omega_2)$, where $\Omega_2=1/\sum_\alpha v_\alpha^2$ is the participation number.

Since the normalization $m_{ij}$ itself depends on the occupancies, we cannot read occupancy and separation as independent control parameters. With finite stopping, the terminal configurations scatter around each minimum, and we take the exact decomposition of Appendix~\ref{sm:symmetry} about the conditional centroids of the cluster; when a centroid does not coincide with its minimum, we cannot simply add the within-cluster spread to the separation of the minima. The spread alone therefore determines neither the number of minima nor their curvatures or barriers, which Ref.~\cite{GimLeeB} addresses through the Hessian spectra of the stress.

\subsection{Symmetry and variance decomposition}\label{sm:symmetry}
A metric-preserving automorphism of the network can permute node labels between distinct distance geometries. An orbit realized by isometries of a single geometry does not contribute to the labeled-distance dispersion within that class, but it does not exclude other classes.  The floor observed for the lattices (Sec.~\ref{sm:lattice-orbits}) is therefore an empirical result on the concentration of the tested protocol, not a consequence of symmetry alone. When we divide the terminal configurations into clusters $\lambda$, for example, basins, with occupancies $v_\lambda$, the law of total variance gives
\begin{align}
\mathcal I_\infty&=\mathcal I_{\rm w}+\mathcal I_{\rm b},\label{eq:total-variance}\\
\mathcal I_{\rm w}&=\frac{2}{N(N-1)}\sum_\lambda v_\lambda\,\Bigl\langle\bigl\lVert\zeta-\langle\zeta\rangle_\lambda\bigr\rVert^2\Bigr\rangle_\lambda,\nonumber\\
\mathcal I_{\rm b}&=\frac{2}{N(N-1)}\sum_\lambda v_\lambda\,\bigl\lVert\langle\zeta\rangle_\lambda-\mathbf 1\bigr\rVert^2,\nonumber
\end{align}
with the within-cluster term $\mathcal I_{\rm w}$ and the between-cluster term $\mathcal I_{\rm b}$. In these expressions, $\zeta$ and $\mathbf 1=\langle\zeta\rangle$ are the vectors of Appendix~\ref{sm:distance_of_replica}, and $\langle\cdot\rangle_\lambda$ is the average over the terminal configurations of cluster $\lambda$, so that $\mathcal I_{\rm w}$ collects the scatter of $\zeta$ about the cluster means $\langle\zeta\rangle_\lambda$ and $\mathcal I_{\rm b}$ the scatter of these means about the overall mean. When $\mathcal I_{\rm w}=0$, $\mathcal I_{\rm b}$ equals Eq.~\eqref{eq:landscape}.

\section{Relaxation algorithms and their verification}\label{sm:numerical-validation}
We characterize where the relaxation stops and test how the ensemble estimates respond to changes in the supplied gradient. Suppose that, after removing rigid motions, the Hessian of $F$, the matrix of its second derivatives with respect to the coordinates, is bounded below by $\kappa>0$ times the identity on a convex neighborhood containing both $X$ and a stationary minimum $X_*$. In these coordinates, strong convexity gives $\lVert X-X_*\rVert\le\lVert\nabla F(X)\rVert/\kappa$. For aligned Cartesian coordinates, this implies $|d_{ij}(X)-d_{ij}(X_*)|\le\sqrt2\,\lVert\nabla F(X)\rVert/\kappa$ for every pair. When the curvature margin is unresolved, a small gradient or energy residual yields no corresponding certificate on distances; we then have to examine together the change of the distance observables under further relaxation (polishing), the attained gradient, a threshold for negative modes, and the fraction of rejected runs. Such a certificate would also need the stopping reason of each solver, which the stored iteration count of SMACOF does not provide for L-BFGS-B, the same validation or acceptance rule for the real and randomized ensembles, and the acceptance probability of any observable conditioned on accepted runs; without these records across the full census, a small terminal gradient or energy change alone does not certify convergence to a local minimum. We therefore interpret $\mathcal I$ as an observable of the terminal configurations produced by the specified relaxation map.

We specify the relaxation of Sec.~\ref{sm:protocol}, SMACOF followed by L-BFGS-B, as follows. We draw the initial coordinates independently and uniformly from $[0,1]^p$; the size of this box is immaterial, because the first Guttman update, the iteration step of SMACOF, cancels a common scale of the initial coordinates (Appendix~\ref{sm:invariance}). In its Guttman update, SMACOF replaces computed distances that are exactly zero by $10^{-5}$, and it stops after 500 iterations or when $(F_{\tau-1}-F_\tau)/\sum_{i<j}d_{ij,\tau}^2<10^{-10}$, where $F_\tau$ and $d_{ij,\tau}$ are the stress and the pair distances after iteration $\tau$. L-BFGS-B then runs with an iteration limit \texttt{maxiter}$=10^5$, the tolerances \texttt{gtol}$=10^{-12}$ on the infinity norm of the supplied gradient, \texttt{ftol}$=10^{-18}$ on the relative decrease $(F_\tau-F_{\tau+1})/\max\{|F_\tau|,|F_{\tau+1}|,1\}$, and the library limits of \texttt{maxfun}$=15000$ function evaluations and \texttt{maxls}$=20$ steps per line search. The chosen \texttt{ftol} is below double-precision machine epsilon, so the relative-reduction test can be sensitive to rounding in the computed objective. An abnormal line-search termination records that the search failed to find an acceptable step. If the objective gap satisfies $F(X)-F(X_*)\le\delta F$ in a strongly convex neighborhood with curvature bound $\kappa$, then $\lVert X-X_*\rVert\le\sqrt{2\,\delta F/\kappa}$; this bound may be weak along soft directions.

Two versions of this relaxation appear below; they differ only in the gradient that L-BFGS-B receives. The census code passes to L-BFGS-B the stress $F$ of Eq.~\eqref{eq:stress} together with the vector $g$ whose block for node $i$ is $\sum_{j\ne i}(d_{ij}-d^{\rm G}_{ij})(\mathbf x_i-\mathbf x_j)/d_{ij}$. This vector lacks the factor $2$ that arises from differentiating the square in $F$, so that the optimizer receives the exact value of $F$ but half of its gradient, $g=\nabla F/2$. We call the resulting relaxation map A. Map A produced every result of this paper, for the empirical networks and for all randomizations, unless we state otherwise; we kept it in all later runs so that every ensemble follows one protocol and the stored terminal configurations remain reproducible. Map B is the same relaxation with the exact gradient $\nabla F$. We use it only as a control, in the comparisons of this appendix and of Sec.~\ref{sm:lattice-orbits}, to test whether the factor affects the results; the Kamada--Kawai protocol of Appendix~\ref{sm:protocol-dep}, which has a different objective, also uses the exact gradient.

The two maps have the same stationary configurations, because $g$ vanishes exactly where $\nabla F$ does. They differ in the line searches, which combine the value of $F$ with the supplied gradient, and in the stopping test, in which \texttt{gtol} applies to $g$ and thus corresponds to $2\times10^{-12}$ on $\nabla F$. From the same start, the two maps can therefore stop at slightly different configurations or reach different minima. The comparisons below show that the choice changes individual runs but not the ensemble estimates: in the 13 networks tested, $\bar{\mathcal I}_{\rm real}$, $\langle\mathcal I\rangle_{\rm deg}$, and $\mathcal C_{\rm deg}$ change by at most $0.40\%$. We did not repeat the whole census with map B.

To assess stopping empirically, we ran a second L-BFGS-B pass from the endpoints obtained with the census seeds, using SciPy 1.11.4~\cite{Virtanen2020} and scikit-learn 1.5.0~\cite{Pedregosa2011} on a CPU. The scikit-learn SMACOF stopping rule changes the starting point supplied to L-BFGS-B. Across 104 runs on ca-sandi auths, ca-netscience, and rt-twitter-copen ($N=81$--761), no run met \texttt{gtol} and six ended with an abnormal line search. The attained $\lVert g\rVert_\infty$ ranged from $10^{-9}$ to $2\times10^{-4}$, at least $8\times10^{4}$ times the change in the computed gradient under random node relabeling. A second L-BFGS-B pass reduced $F$ by at most a relative $1.4\times10^{-14}$, with zero reduction in the six abnormal stops. Relative to the largest pair distance, the pair-distance change had a median of $8\times10^{-10}$, was at most $8\times10^{-8}$ in 95\% of runs, and reached $2.5\times10^{-6}$ in one run on rt-twitter-copen. On power-US-Grid ($N=4941$), three of eight runs ended with an abnormal line search and five met the relative-reduction criterion; no run met \texttt{gtol}. The attained $\lVert g\rVert_\infty$ ranged from $2\times10^{-3}$ to $7\times10^{-3}$, about $10^{8}$ times the change under node relabeling. A second pass changed $F$ by at most a relative $1.6\times10^{-14}$ in absolute value and pair distances by at most $1.1\times10^{-6}$ of the largest distance. Across the four tested networks, the changes under further polishing were small relative to the between-run distance spread ($\sqrt{\mathcal I}\approx0.07$--0.29), while the largest changes exceeded the $10^{-6}$ tolerance used below to match terminal configurations.

We tested the effect of supplying $g=\nabla F/2$ on networks with $N\le318$: six unweighted non-road networks (ca-sandi auths, ia-infect-hyper, ENZYMES-g295, -g296, -g297, and bn-mouse-vis-cortex-2), the Chilean grid without tap, and the road networks of Kano, Recife, and Shenzhen. Re-running map A with the census seeds reproduces $\mathcal I_{\rm real}$, $\bar{\mathcal I}_{\rm real}$, and $\langle\mathcal I\rangle_{\rm deg}$ to a relative $3\times10^{-4}$. Map B, with the same starts and stopping parameters, changes $\bar{\mathcal I}_{\rm real}$ by at most $0.10\%$ and $\langle\mathcal I\rangle_{\rm deg}$ and $\mathcal C_{\rm deg}$ by at most $0.40\%$, and no $\mathcal C_{\rm deg}$ crosses unity: every network that lies below its degree-preserving null under map A does so under map B, and the reverse. Depending on the network, the two maps agreed on $33$--$100\%$ of starts under a matching criterion requiring that every pair-distance difference be at most $10^{-6}$ times the largest pair distance. Individual null-realization estimates changed by up to $31\%$. No run reached the iteration or function-evaluation limit, and $0.2$--$5.4\%$ ended with an abnormal line-search termination.

The same comparison in three larger networks, soc-hamsterster ($N=2000$), power-US-Grid ($N=4941$), and socfb-Duke14 ($N=9885$), with the first 100 census seeds of the empirical network (two blocks of 50), changes $\bar{\mathcal I}_{\rm real}$ by at most $0.12\%$; with five degree-preserving realizations of 50 runs in the first two networks, it changes $\langle\mathcal I\rangle_{\rm deg}$ by at most $0.04\%$, single realizations by at most $0.17\%$, and $\mathcal C_{\rm deg}$ by at most $0.05\%$. For scale, $\mathcal I$ of disjoint sets of 100 census starts in these networks has a relative standard deviation of $1.7$--$3.1\%$. In contrast to the smaller networks, the two maps rarely reach the same terminal configuration: at most 2 of 100 empirical starts and none of the 250 null starts. No run reached the iteration or function-evaluation limit.

We make each comparison within a single SMACOF implementation: the GPU port used for the larger census networks (all three networks; for map A, we use the stored census ensemble) and the scikit-learn implementation on a CPU (the first two networks, including the null realizations). Abnormal line-search terminations occurred in $0$--$3\%$ of GPU runs and $39$--$50\%$ of CPU runs. As in the stopping check above, L-BFGS-B reaches both stopping messages only after the attainable decrease of $F$ has fallen to its rounding level, so which of the two it reports is consistent with a dependence on the arithmetic rather than on how far a run has converged. In 99 census-protocol runs of power-US-Grid on a CPU, 33 ended abnormally; their terminal $F$ and $\lVert g\rVert$ do not differ from those of the other 66 (Mann--Whitney $p=0.96$ and 0.81), and discarding them changes $\mathcal I$ by 2.0\%, within the 5--95\% range obtained by discarding 33 runs at random.

The two implementations give the same ensemble estimates under map A to within $0.13\%$ ($\bar{\mathcal I}_{\rm real}$ and $\langle\mathcal I\rangle_{\rm deg}$), although at most 1 of 100 empirical terminal configurations coincide. The GPU port is not reproducible run by run across hardware either: re-running map A with the census seeds on another GPU reproduces all ten tested terminal configurations of power-US-Grid but none of soc-hamsterster or socfb-Duke14, consistent with a dependence on the order of floating-point reductions; the comparisons with the stored census ensemble above include this effect. These checks do not cover the other 152 networks or the ER-derived null.

\section{Estimators, convergence, and invariance}\label{sec:app-estimation}
\subsection{Estimation conventions}\label{sm:estimation convention}
We normalize variances by $1/M$. A pair with zero mean distance cannot occur at a local minimum of the stress~\cite{deLeeuw1984}, and none occurred in the census, so that we excluded no pair. We store coordinates in single precision and evaluate the moments in double precision by the two-pass algorithm~\cite{Chan1983}. A small value of $\hat{\mathcal I}$ can contain three contributions: the quantization of the stored coordinates, the optimization error, and rare outcomes that the runs did not sample; we report values indistinguishable from the empirical floor as unresolved, since storage precision alone does not bound the population's dispersion. Separating them requires precision control that compares the same terminal configurations before and after storage, and again after further polishing. For two networks, ca-netscience and Bangkok, the CPU and GPU evaluators give values of $\hat{\mathcal I}_{50}$ for the same seeds that differ by $3$--$7\times10^{-9}$ in relative terms, which is negligible against the sampling errors of Appendix~\ref{sm:finite-M}.

\subsection{Convergence with ensemble size}\label{sec:convergence}
\begin{figure}[!t]
\centering
\includegraphics[width=0.455\textwidth]{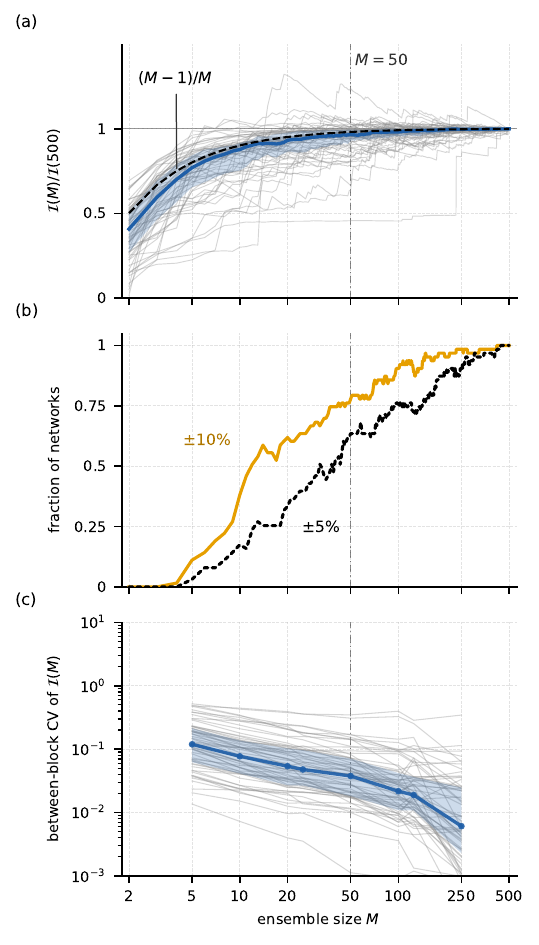}
\caption{Convergence of the average NEI with the ensemble size $M$ for the 63 non-road networks, all with $\mathcal{I}(500)>10^{-6}$; $M=500$, $p=2$. (a) Cumulative estimate $\mathcal{I}(M)/\mathcal{I}(500)$ from the first $M$ configurations in seed order, for each network (gray) and as the median and interquartile range over networks (blue). The dashed curve is $(M-1)/M$ rescaled to unity at $M=500$, the factor due to the divisor-$M$ variance alone. (b) Fraction of networks within $10\%$ (solid) and $5\%$ (dotted) of $\mathcal{I}(500)$. (c) Coefficient of variation of $\mathcal{I}$ across the $500/M$ disjoint blocks of $M$ configurations. The dash-dotted line marks $M=50$, the ensemble size of a null realization; there the median of $\mathcal{I}(M)/\mathcal{I}(500)$ is $0.967$ and 48 of the 63 networks lie within $10\%$. The median reaches $0.996$ at $M=200$; in 4 networks (ca-netscience, bn-mouse-retina-1, ENZYMES-g296, and eco-foodweb-baywet) the two halves of the ensemble differ by more than $10\%$. Figure~\ref{fig:saturation_road} shows the road networks.}

\label{fig:saturation}
\end{figure}

\begin{figure}[!t]
\centering
\includegraphics[width=0.445\textwidth]{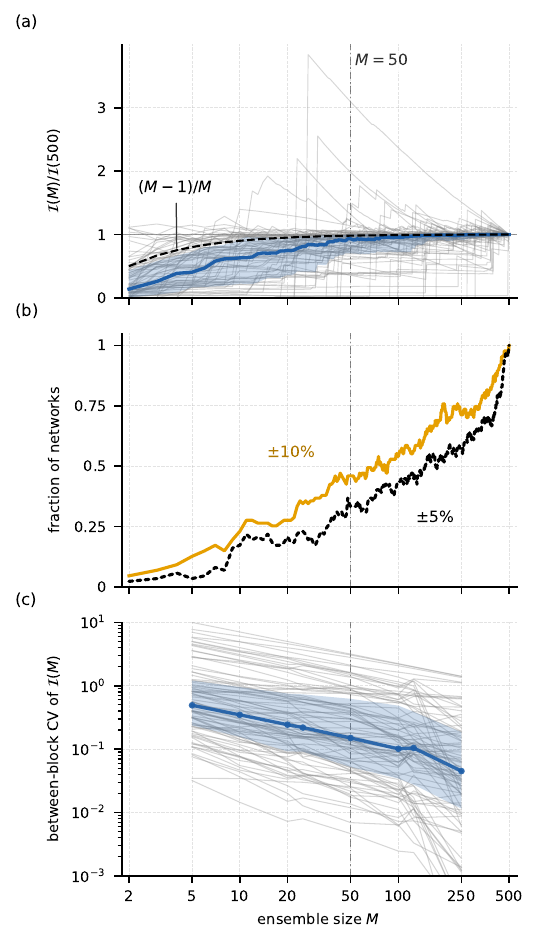}
\caption{Convergence of the average NEI with the ensemble size $M$ for the 87 road networks of Table~\ref{tab:road} with $\mathcal{I}(500)>10^{-6}$. We exclude the other 15: the seven at the numerical floor [$\mathcal{I}(500)<10^{-12}$, marked $^{\dagger}$ in Table~\ref{tab:road}] and eight with $10^{-12}\le\mathcal{I}(500)\le10^{-6}$ (Brussels, Cairo, Kinshasa, Manila, Philadelphia, Salvador, Taipei, and road-minnesota). $M=500$, $p=2$. Panels and lines as in Fig.~\ref{fig:saturation}. Road networks converge more slowly than the other networks: at $M=50$ the median of $\mathcal{I}(M)/\mathcal{I}(500)$ is $0.932$, 40 of the 87 networks lie within $10\%$, and the median between-block coefficient of variation is $0.15$, against $0.038$ for the non-road networks. Each upward jump in (a) is the entry of a single configuration; in five networks $\mathcal{I}(M)$ exceeds $\mathcal{I}(500)$ by more than a factor of $1.5$ (up to $3.8$ for Caracas). The median reaches $0.992$ at $M=200$; in 35 networks spanning all five continents, the two halves of the ensemble differ by more than $10\%$.}

\label{fig:saturation_road}
\end{figure}

To assess how the plug-in estimator $\mathcal I(M)$ depends on the ensemble size $M$, we track both the cumulative estimate from the first $M$ configurations in seed order and the coefficient of variation across the $500/M$ disjoint blocks of $M$ configurations. For the 63 non-road networks (Fig.~\ref{fig:saturation}), the median ratio $\mathcal I(50)/\mathcal I(500)$ at the null-realization ensemble size $M=50$ is $0.967$ [compared with the variance-divisor factor $(1-1/50)/(1-1/500)=0.982$], with 48 of the 63 networks within $10\%$ of $\mathcal I(500)$ and a median between-block coefficient of variation of $0.038$.
At $M=250$, the two disjoint halves of the ensemble agree within $10\%$ in 59 of the 63 non-road networks.
For the 87 road networks with $\mathcal I(500)>10^{-6}$ (Fig.~\ref{fig:saturation_road}), convergence with $M$ is slower due to rarer, more separated terminal configurations, which motivates evaluating the null-model ratios $\mathcal C_{\rm deg}$ and $\mathcal C_{\rm gnm}$ at the common block size $M=50$ as detailed in Appendix~\ref{sm:finite-M}. 

\subsection{Finite ensemble size: Bias, sampling error, and comparisons at equal size}\label{sm:finite-M}
With angle brackets denoting averages over the terminal distribution (Appendix~\ref{sm:population}), to leading order the delta method gives, for the sample value $\hat r_{ij}=\sigma_{ij}^2/\bar d_{ij}^{\,2}$ [denoted by $r_{ij}$ in Eq.~\eqref{eq:I}], $\langle\hat r_{ij}\rangle=\rho_{ij}(1-1/M)+(3\rho_{ij}^2-2\gamma_{ij}\rho_{ij}^{3/2})/M+O(M^{-2})$, where $\gamma_{ij}=\langle(d_{ij}-m_{ij})^3\rangle/[\mathrm{Var}\,d_{ij}]^{3/2}$ is the standardized skewness of the pair distance. The factor $1-1/M$ comes from the divisor $M$ of $\sigma_{ij}^2$, $\langle\sigma_{ij}^2\rangle=(1-1/M)\mathrm{Var}\,d_{ij}$, and the second term from expanding $\bar d_{ij}^{-2}$ to second order and from $\mathrm{Cov}(\bar d_{ij},\sigma_{ij}^2)$. The sign of the finite-$M$ bias of $\hat{\mathcal S}_M$ is not fixed in general; the observed median $\hat{\mathcal S}_{50}/\hat{\mathcal S}_{500}=0.86$ compares two sample estimates and does not establish the bias relative to the population value $\mathcal S_\infty$ (the limit $M\to\infty$; Appendix~\ref{sm:population}).

An equal $M$ does not cancel a bias of the ratio that depends on the network. The factor $(M-1)/M$ only changes the variance divisor for a fixed sample, so that $0.982=(1-1/50)/(1-1/500)$ cannot serve as a general prediction of $\hat{\mathcal I}_{50}/\hat{\mathcal I}_{500}$. The uncertainty of $\mathcal C$ contains two levels of sampling, over network realizations and over initializations on each network, and we have to keep both. Table~\ref{tab:block-audit} lists, for all 165 networks, the block mean $\bar{\mathcal I}_{\rm real}$ with its standard error, the first block $\hat{\mathcal I}_{50}$ used in the rank tests of Appendix~\ref{sm:rank-calibration}, the heterogeneity $\hat{\mathcal S}_{50}$ of the same block, and the ratio of the block mean to $\mathcal I_{\rm real}$.

\subsection{Invariance}\label{sm:invariance}
Euclidean isometries preserve every labeled distance, and a common rescaling $d_{ij}^{(a)}\mapsto c\,d_{ij}^{(a)}$ leaves $r_{ij}$ and $\mathcal I$ unchanged. To call the population value $\mathcal I_\infty$ a graph invariant, the initialization and the relaxation must, in addition, be equivariant under a relabeling of the nodes. Equivariance under a rescaling of the input, $d^{\rm G}\mapsto c\,d^{\rm G}$, is a property of the whole terminal map. An ideal Guttman update without collisions is homogeneous of degree one in the rest lengths and cancels a common scale of the initial coordinates. Still, the protocol's exact equivariance also requires that the absolute gradient tolerance, the replacement of coincident points, and the subsequent stopping rules transform consistently.

Roundoff does not bound this deviation, so we measured it in the test networks of Appendix~\ref{sm:numerical-validation}: ten representative networks with $N\le318$ and soc-hamsterster ($N=2000$), power-US-Grid ($N=4941$), and socfb-Duke14 ($N=9885$). Multiplying the input metric by $c=10$ and $c=0.1$ (first 100 census starts; distances divided by $c$ afterward) changes $\mathcal I$ by at most $1.35\%$ in the ten smaller networks (Chilean grid without tap, $c=10$), with median change $0.04\%$, and by at most $0.17\%$ in the three larger ones. In the smaller networks, $30$--$100\%$ of the starts reach the same terminal configuration as at $c=1$; in the larger ones, at most $4\%$ do.

\section{Tables for the individual networks}\label{sm:tables}
Tables~\ref{tab:real-orig}--\ref{tab:road} give the scores from $M=500$ empirical starts. For the global contrasts of the NEI, given in Table~\ref{tab:block-audit} and Sec.~\ref{sm:null-models}, we use the mean over ten disjoint blocks of 50 empirical starts. For the pair decomposition (Appendix~\ref{sm:modules}), we use the first empirical block and five realizations of each available null, each with 50 starts. Section~\ref{sm:null-models} and Appendix~\ref{sec:app-nulls} specify the network samplers, their stopping rules, and the edge-length assignment. The plain and degree-corrected block constraints use separately fitted partitions. Among the 63 non-road networks, 59 have multiple plain blocks, 58 have multiple degree-corrected blocks, and 57 have both. We recompute shortest paths after each randomization and apply the same embedding protocol to both the empirical and randomized networks.

Tables~\ref{tab:real-orig}--\ref{tab:block-audit} list all networks, and Tables~\ref{tab:sbm-null} and \ref{tab:intra-inter} list the block-model, clustering-matched, and module-resolved results for the non-road networks. These tables follow the references. Their markers have the following meanings.
\begin{itemize}[leftmargin=1.6em,itemsep=1pt,parsep=0pt,topsep=3pt,partopsep=0pt]
\item[$^{*}$] Nominal Benjamini--Hochberg classification~\cite{BenjaminiHochberg1995} at a false-discovery-rate level $q<0.05$, applied separately to each null model across the 63 non-road networks. The observed score is the first $M=50$ block estimate $\hat{\mathcal I}_{50}$, with lower-tail Monte Carlo rank $(b+1)/(R+1)$, where $b$ is the number of null scores satisfying $\mathcal I\le\hat{\mathcal I}_{50}$. Statistical calibration depends on assumptions regarding null-model sampling and exchangeability (Appendix~\ref{sm:rank-calibration}).
\item[$^{\dagger}$] Dispersion is unresolved at the reported precision and sample size; ratios are omitted (---), without implying a certified upper bound on population NEI.
\item[$^{a}$] The input reader skipped the first data line of the source file, so that the analyzed network, whose $N$ and $E$ are tabulated, lacks one edge of the source (two for rt-lolgop) and, for ca-GrQc, rt-tcot, rt-libya, and rt-lolgop, also one or two degree-one nodes; the degree-preserving null preserves the degree sequence of the analyzed network. Restoring the inputs for ca-sandi auths ($N=81$) and fb-pages-food ($N=620$) changed $\mathcal I$ by $-8.1\%$ and $-0.08\%$, respectively, and their rows use the restored inputs. The eleven remaining networks marked $^{a}$ in Table~\ref{tab:block-audit} were analyzed with the affected inputs. Excluding these networks leaves 49 of 52 non-road networks with $\mathcal C_{\rm deg}<1$ and a median $\mathcal C_{\rm deg}$ of $0.545$.
\item[$^{b}$] Corrected inputs: the omitted data were restored for ca-sandi auths and fb-pages-food, while self-loops and duplicate pairs were removed from ia-radoslaw-email and the two food webs.
\end{itemize}

\section{Sampling of the null models}\label{sec:app-nulls}
\subsection{Size-and-density null models}\label{sec:app-nulls-size}
The double-edge-switch chain of the degree-preserving null runs for $6E$ attempted steps, including rejections and holds; we do not certify finite-run mixing. Regenerating the chains of the ten networks of Appendix~\ref{sm:numerical-validation} with the stored network seeds gives median acceptance $0.12$--$0.47$ per attempted step, or $0.71$--$2.84$ accepted switches per edge. The median fraction of empirical edges kept by a realization lies within a factor $1.2$ of the configuration-model~\cite{MolloyReed1995} estimate $\langle k_ik_j/2E\rangle$ in nine of them, including the densest, ia-infect-hyper ($0.54$ against $0.49$); the exception is bn-mouse-vis-cortex-2 ($0.15$ against $0.085$).

The ER-derived null uses rejection sampling of $G(N,E)$ conditioned on connectedness when the asymptotic Erd\H{o}s--R\'enyi estimate of the connectivity probability, $\exp[-\exp\{-(2E/N-\ln N)\}]$, is at least $0.05$. Otherwise, we take the giant connected component of a larger $G(N_0,E_0)$ network, whose parameters we calibrate to the empirical size and edge count, and accept it, with $N'$ nodes and $E'$ edges, only if
\begin{equation}
\begin{aligned}
|N'-N|&\le\max\{1,\operatorname{round}(0.01N)\},\\
|E'-E|&\le\max\{1,\operatorname{round}(0.01E)\}.
\end{aligned}
\end{equation}
For weighted networks, we randomly permute the empirical edge-length multiset when $E'=E$. If $E'<E$, we sample lengths without replacement; if $E'>E$, we use every empirical length once and sample the additional $E'-E$ lengths with replacement.

\subsection{Clustering-matched null model}\label{sec:app-nulls-clu}
Starting from the empirical network, the connected double-edge-switch chain of the degree-preserving null first runs five proposals per edge, and the same chain then runs as a Metropolis annealing~\cite{Kirkpatrick1983} on the cost $\lvert\bar C-\bar C^*\rvert/\bar C^*+\lvert T-T^*\rvert/T^*$, where the stars mark the empirical values, with an increasing inverse temperature until both relative deviations are below $0.02$ (for $T^*<50$, $T=T^*$ exactly and a deviation of $\bar C$ below $0.05$); it then continues for two proposals per edge at fixed temperature, rejecting any switch that leaves this window, before we take the network. We compute the triangle change of a switch exactly from the common neighbors of its endpoints. In a pilot on 25 networks, matching $\bar C$ alone lowered $T$ by up to a factor of two. Of the two networks in which the chain did not reach the target in any realization, power-eris1176 matches $\bar C$ but keeps $T/T^*=0.77$--$0.79$, and bio-WormNet-v3 keeps $\bar C/\bar C^*=0.70$--$0.73$ and $T/T^*=0.78$--$0.81$.

\subsection{Block-model null models}\label{sec:app-nulls-block}
Both block-model chains start from the empirical network, target five accepted moves per edge, and stop after at most $400E$ proposals. For the plain SBM, the empirical edge retention in 24 checked networks agreed to within $0.04$ with the overlap expected under uniform draws with the same $e_{rs}$. For the DC-SBM, we matched the stored realization counts and mean NEI to 32 of the 58 eligible rows of Table~\ref{tab:sbm-null} (310 realizations). In 24 of these 32 networks, every realization reached the proposal cap before accepting $5E$ moves (235 realizations). Excluding these 24 networks, 29 of the remaining 34 eligible networks lie below the DC-SBM mean (median ratio 0.87). For bio-WormNet-v3, the ten DC-SBM realizations retained 99.27\%--99.41\% of the empirical edges and had mean NEI $0.05746$. Edge retention may reflect both the block constraints and the finite chain length. Among the eight audited networks that met the move target in every realization, seven had empirical NEI values below the DC-SBM mean. This check does not cover the remaining 26 eligible networks.

\section{Modules and clustering: Detailed results}\label{sec:app-modules}
\subsection{Block-model and clustering-matched contrasts}\label{sec:block-results}
Table~\ref{tab:sbm-null} lists the null means and the relative inconsistencies for the block-model and clustering-matched null models of Secs.~\ref{sm:clustering-null} and \ref{sm:block-null}. We omit networks whose partition has a single block from the counts, which leaves 59 networks for the SBM null, 58 for the DC-SBM null, and 57 for comparisons that involve both. Fitted blocks move the null model toward the real network: the plain SBM mean lies below the ER-derived mean in 52 of the 59 eligible networks, and the DC-SBM mean lies below the degree-preserving mean in 50 of 58. They do not reach it. The real-network estimate lies below the SBM mean in 48 of 59 networks and below the DC-SBM mean in 47 of 58 (median $\mathcal C_{\rm sbm}=0.92$ and $\mathcal C_{\rm dcsbm}=0.93$); among the exceptions, marked by $\mathcal C\ge1$ in Table~\ref{tab:sbm-null}, five (SBM) and four (DC-SBM) have $\mathcal C<1.05$. The DC-SBM mean lies below the SBM mean in 31 of 57 networks, and the ordering $\langle\mathcal I\rangle_{\rm gnm}>\langle\mathcal I\rangle_{\rm deg}>\langle\mathcal I\rangle_{\rm dcsbm}>\bar{\mathcal I}_{\rm real}$ holds in 36 of 57.

For the clustering-matched null, over the 61 networks in which it reached its target, $\langle\mathcal I\rangle_{\rm clu}<\langle\mathcal I\rangle_{\rm deg}$ in 45 and $\bar{\mathcal I}_{\rm real}<\langle\mathcal I\rangle_{\rm clu}$ in 57 (median $\mathcal C_{\rm clu}=0.73$), and the ordering $\langle\mathcal I\rangle_{\rm gnm}>\langle\mathcal I\rangle_{\rm deg}>\langle\mathcal I\rangle_{\rm clu}>\bar{\mathcal I}_{\rm real}$ holds in 37. Including the two networks that missed the target changes these counts to 47, 59, and 39 of 63 (median 0.73). As in Appendix~\ref{sm:rank-calibration}, these counts are descriptive. Each retained feature (degrees, fitted blocks, or clustering) thus moves the null mean toward the empirical value in most networks, and none closes the gap; the residual contrast reflects structure beyond these features.

\subsection{Module-resolved scatter}\label{sm:modules}
The block-model contrasts of Appendix~\ref{sec:block-results} show that fitted modules account for part of the contrast but not for all of it. We therefore ask where the scatter resides: whether the distances between nodes of the same module are more or less reproducible than those between nodes of different modules, and which of the two a null model changes. We split the node pairs into intra- and inter-module pairs and write $\mathcal I=f_{\rm intra}\mathcal I_{\rm intra}+(1-f_{\rm intra})\mathcal I_{\rm inter}$, where $f_{\rm intra}$ is the fraction of intra-module pairs and $\mathcal I_{\rm intra}$ and $\mathcal I_{\rm inter}$ are the means of $r_{ij}$ over the two kinds; the identity holds exactly. The modules are the partitions of Table~\ref{tab:sbm-null}, and we evaluate the scatter of the real network on the first $M=50$ terminal configurations of the census ensemble. Of the 63 networks, 59 have more than one block under the plain partition and 58 under the degree-corrected one; a dash in Table~\ref{tab:intra-inter} marks a single-block partition.
To compare pairs at equal distance, we group them by the shortest-path distance $d^{\rm G}_{ij}$ and keep the shells with at least five pairs of each kind; 54 of the 58 networks with a degree-corrected partition have such shells.

For each network, we draw $R=5$ realizations of each of the four nulls, with $M=50$ runs per null, and label each pair by the partition on which we sampled the block-model nulls.
The ER-derived and degree-preserving realizations are the first $R$ census null networks; we compare the ER-derived null with the SBM null under the plain partition and the degree-preserving null with the DC-SBM null under the degree-corrected one. In all 58 real networks with more than one block of the degree-corrected partition, intra-module pairs scatter more than inter-module pairs (median ratio $2.74$). The difference does not arise because intra-module pairs are closer in the network. Measured by the pair-weighted mean over shells of $\ln(\mathcal I_{\rm intra}/\mathcal I_{\rm inter})$, 49 of the 54 real networks with eligible distance shells under the degree-corrected partition have positive shell log ratios (median 0.90). For the 57 networks with multiple blocks in both fitted partitions, we also compare each control with the empirical network. Averaging over the first five realizations per control and taking the median over finite network-level values gives $0.00$ for the ER-derived control (53 defined), $1.21$ for the SBM (54), and $0.99$ for the DC-SBM (53); the empirical median with the degree-corrected partition and the first 50 terminal configurations is $0.90$ (53 defined).

We also asked whether a module moves as a rigid unit between terminal configurations. A module's rigidity is the residual of the optimal orthogonal Procrustes alignment~\cite{Schonemann1966}, including reflections, of its centered coordinates in two terminal configurations, divided by their root-mean-square size, averaged over pairs of terminal configurations; we skip modules with fewer than ten nodes. The median over networks of the median module residual is 0.64, compared with 0.67 for the whole network, and the module residual is smaller in 32 of the 58 networks. As a whole, a module is thus not reproduced more rigidly than the network that contains it.

The separation between the two kinds of pairs is, by itself, not a property of the real networks. With the same module labels, the ER-derived null has a median intra-to-inter-module NEI ratio of $1.00$. From the ER-derived to the SBM null, the inter-module scatter falls in 56 of 59 networks (median factor $0.40$), while the intra-module scatter rises by a median factor of $1.39$; from the degree-preserving to the DC-SBM null, the inter-module scatter falls in 51 of 58 networks (median factor $0.56$). Imposing the block structure therefore makes the distances between modules more reproducible and those inside modules less so.

For each SBM or DC-SBM comparison, we define $\Delta_q=\langle\mathcal I_q\rangle_{\rm null,5}-\hat{\mathcal I}^{(1)}_{q,50}$ for $q\in\{\mathrm{intra},\mathrm{inter}\}$. The null mean uses five realizations, each with 50 runs, and the empirical estimate uses the first block of 50 runs. Using the same partition for the empirical network and its null models gives the total gap
\begin{equation}
\Delta=f_{\rm intra}\Delta_{\rm intra}+(1-f_{\rm intra})\Delta_{\rm inter} ,
\end{equation}
and for networks with $\Delta>0$ we report the signed intra-module contribution to it, $f_{\rm intra}\Delta_{\rm intra}/\Delta$. The real networks lower the intra-module scatter in 45 of 59 networks relative to the SBM null and 47 of 58 relative to the DC-SBM null, and the inter-module scatter in 41 of 59 and 43 of 58, respectively (Table~\ref{tab:intra-inter}). Intra-module pairs make up a median of 6\%--7\% of all pairs; among the networks with a positive total gap, their median share of that gap is 40\% for the SBM (44 of 59 networks) and 37\% for the DC-SBM (47 of 58; Table~\ref{tab:intra-inter}). The real networks are thus more reproducible than the block-model null models both inside and between modules, and the small fraction of intra-module pairs carries a disproportionate share of the difference.

\section{Tests of alternative explanations}\label{sec:app-robust}
This appendix details the five tests summarized in Sec.~\ref{sec:robust}. The first two concern what the comparison measures: a changed distribution of shortest-path distances together with the presence of twin nodes (Appendix~\ref{sm:shell}), and a lower residual stress (Appendix~\ref{sm:stress-match}). The other three concern how it is made: the choice of objective and initialization (Appendix~\ref{sm:protocol-dep}), the composition of the sample (Appendix~\ref{sec:subsamples}), and the sampling of the null realizations (Appendix~\ref{sm:rank-calibration}).

\subsection{Shell-standardized contrast and twin nodes}\label{sm:shell}
The NEI averages $r_{ij}$ over all node pairs, and $r_{ij}$ can depend on how far apart the two nodes are in the network. A randomization changes the distribution of the shortest-path distances $d^{\rm G}_{ij}$: rewiring removes clustering and modules, which generally shortens the paths, and in weighted networks the permutation of the edge lengths changes the distances further. A real network could therefore have a lower NEI than its randomizations merely because it has a different mix of near and distant pairs, with no difference between pairs at the same distance. Shell standardization removes this possibility: it compares the two ensembles pair by pair at equal $d^{\rm G}_{ij}$ and weights both by the same distance distribution.

Twin nodes raise a second concern, in the opposite direction. Two nodes with the same neighbors can be exchanged without changing the stress, so that they produce symmetry-related terminal configurations which add to the NEI without any difference in geometry, as in the lattices of Sec.~\ref{sm:lattice-orbits}. Real networks tend to contain more twins than their randomizations, and this contribution could mask the contrast. We therefore also recompute the contrasts after keeping one node of each class of twins.

We analyze all 25 non-road networks with $N\le1000$ in Table~\ref{tab:protocol} using scikit-learn 1.9.1. For each network, we use the first 100 empirical starts in two disjoint blocks of 50, and 10 degree-preserving realizations of 50 starts each. We use the edge-length convention of Table~\ref{tab:ell}, including unit lengths for ia-primary-school. For weighted networks, we permute the empirical edge lengths over the randomized edges before recomputing shortest paths. The size cutoff reflects computational cost. The census median $\mathcal C_{\rm deg}$ is 0.584 in these 25 networks and 0.593 in the 38 larger networks. Within the shell-analysis sample, the rank correlation of $\mathcal C_{\rm shell}$ with $N$ is $-0.21$ ($p=0.31$).

We form hop-count shells in the 21 unweighted networks and use 20 empirical distance-quantile bins in the four weighted networks. We apply the same boundaries to the null realizations and pool tail shells with fewer than five pairs. With $\mathcal I_h$ the mean of $r_{ij}$ in shell $h$ and $\phi_h$ its empirical pair fraction, the ratio over shells with finite means in both ensembles is
\begin{equation}
\mathcal C_{\rm shell}=\frac{\sum_h \phi_h\,\bar{\mathcal I}^{\rm real}_h}{\sum_h \phi_h\,\langle\mathcal I_h\rangle_{\rm deg}} ,
\label{eq:Cshell}
\end{equation}
which compares the real network with a null reweighted to the empirical distance distribution (direct standardization). Weighting by the null pair fractions instead gives $\mathcal C^{\rm nw}_{\rm shell}$. Without standardization, the same runs give $\mathcal C=\bar{\mathcal I}_{\rm real}/\langle\mathcal I\rangle_{\rm deg}$, in which the real and null means each weight the shells by their own pair fractions; Table~\ref{tab:shell} lists $\mathcal C$, $\mathcal C_{\rm shell}$, and $\mathcal C^{\rm nw}_{\rm shell}$ for every network. The standardized ratio satisfies $\mathcal C_{\rm shell}<1$ in 24 of the 25 networks (median 0.62; interquartile range 0.46--0.72); the exception is bn-mouse-vis-cortex-2 (1.12). With the null weights, $\mathcal C^{\rm nw}_{\rm shell}<1$ in 23 (median 0.67); bn-mouse-kasthuri-v4 (1.03) joins the exception. The shell ratio $\bar{\mathcal I}^{\rm real}_h/\langle\mathcal I_h\rangle_{\rm deg}$ is below unity in shells that hold more than half of the empirical pairs in 23 networks (median fraction 0.99); the two others are bn-mouse-vis-cortex-2 (0.25) and ENZYMES-g296 (0.50).

In the four weighted networks, the shell overlap $\sum_h\min(\phi_h,\phi^{\rm null}_h)$ is 0.35--0.83, against 0.49--1.00 in the unweighted ones, because permuting the edge lengths shortens the null distances (mean $d^{\rm G}_{ij}$ 534 against 133 in the Chilean grid without tap); there $\mathcal C_{\rm shell}$ and $\mathcal C^{\rm nw}_{\rm shell}$ can differ widely (Chilean grid without tap: 0.26 and 0.79), and both remain below unity. To assess finite sampling, each of 300 bootstrap replicates~\cite{EfronTibshirani1993} resamples the 50 terminal configurations within each empirical block and each null realization, as well as the 10 null realizations, with shell boundaries and weights held fixed. The upper endpoint of the network-specific 95\% percentile interval is below unity in 21 of the 25 networks, and the other four intervals include unity; the basic bootstrap interval gives the same set of 21 networks.

\begin{table}[!t]
\caption{Distance-shell standardized and twin-merged contrasts for the 25 non-road networks with $N\le1000$ of Table~\ref{tab:protocol}. Twin: fraction of nodes removed when one node per twin class is kept, in the real network and averaged over the ten null realizations (-- if zero in both). $\mathcal C=\bar{\mathcal I}_{\rm real}/\langle\mathcal I\rangle_{\rm deg}$: unstandardized degree-null ratio of the same runs (two blocks of 50 terminal configurations of the real network; ten null realizations). It coincides with $\mathcal C_{\rm shell}$ when the real and null shell occupancies agree, and it estimates the same contrast as $\mathcal C_{\rm deg}$ (ten blocks, $R=50$) and the census column of Table~\ref{tab:protocol} (first block, $R=10$), from which it differs by sampling error. $\mathcal C_{\rm shell}$ and $\mathcal C^{\rm nw}_{\rm shell}$: Eq.~\eqref{eq:Cshell} with empirical and null shell weights. $\mathcal C_{q,{\rm shell}}$: $\mathcal C_{\rm shell}$ on one node per twin class. $^{\P}$Weighted network (Table~\ref{tab:ell}).}
\label{tab:shell}
\scriptsize
\begin{ruledtabular}
\begin{tabular}{lrccccc}
Network & $N$ & Twin & $\mathcal C$ & $\mathcal C_{\rm shell}$ & $\mathcal C^{\rm nw}_{\rm shell}$ & $\mathcal C_{q,{\rm shell}}$ \\
\colrule
\quad ca-sandi auths & 81 & 0.10/0.03 & 0.70 & 0.72 & 0.73 & 0.74 \\
\quad ia-infect-hyper & 113 & -- & 0.98 & 0.98 & 0.98 & 0.98 \\
\quad ENZYMES-g297 & 121 & 0/0.007 & 0.42 & 0.62 & 0.66 & 0.61 \\
\quad ENZYMES-g295 & 123 & 0/0.007 & 0.76 & 0.92 & 0.81 & 0.92 \\
\quad ENZYMES-g296 & 125 & 0/0.003 & 0.74 & 0.95 & 0.90 & 0.94 \\
\quad eco-foodweb-baywet & 128 & 0.04/0 & 0.45 & 0.46 & 0.46 & 0.44 \\
\quad eco-foodweb-baydry & 128 & 0.04/0 & 0.36 & 0.37 & 0.37 & 0.36 \\
\quad ia-radoslaw-email & 167 & 0.04/0.04 & 0.65 & 0.66 & 0.66 & 0.68 \\
\quad bn-mouse-vis-cortex-2 & 193 & 0.82/0.71 & 0.96 & 1.12 & 1.21 & 0.81 \\
\quad bn-mouse-brain-1 & 213 & -- & 0.61 & 0.61 & 0.61 & 0.61 \\
\quad Chilean grid (reduced) & 218 & 0.24/0.08 & 0.54 & 0.68 & 0.87 & 0.78 \\
\quad ia-primary-school & 242 & -- & 0.57 & 0.57 & 0.57 & 0.57 \\
\quad bn-macaque-rhesus-1 & 242 & 0.03/0.001 & 0.44 & 0.45 & 0.45 & 0.44 \\
\quad Chilean grid (no tap)$^{\P}$ & 280 & 0.004/0 & 0.26 & 0.26 & 0.79 & 0.26 \\
\quad Chilean grid (with tap)$^{\P}$ & 304 & 0.003/0 & 0.22 & 0.22 & 0.69 & 0.21 \\
\quad inf-USAir97$^{\P}$ & 332 & -- & 0.14 & 0.14 & 0.31 & 0.14 \\
\quad ca-netscience & 352 & 0.25/0.03 & 0.22 & 0.26 & 0.24 & 0.18 \\
\quad bio-celegans & 453 & 0.07/0.002 & 0.64 & 0.65 & 0.67 & 0.64 \\
\quad econ-mbeacxc$^{\P}$ & 487 & -- & 0.67 & 0.64 & 0.67 & 0.64 \\
\quad fb-pages-food & 620 & 0.10/0.05 & 0.59 & 0.66 & 0.79 & 0.65 \\
\quad web-polblogs & 643 & 0.16/0.08 & 0.58 & 0.59 & 0.71 & 0.58 \\
\quad rt-twitter-copen & 761 & 0.31/0.27 & 0.83 & 0.86 & 0.85 & 0.86 \\
\quad socfb-Caltech36 & 762 & 0.003/0.001 & 0.50 & 0.51 & 0.51 & 0.51 \\
\quad soc-wiki-Vote & 889 & 0.04/0.05 & 0.48 & 0.49 & 0.53 & 0.48 \\
\quad bn-mouse-kasthuri-v4 & 987 & 0.35/0.23 & 1.00 & 0.99 & 1.03 & 0.96 \\
\colrule
$<1$ & & & 24/25 & 24/25 & 23/25 & 25/25 \\
Median & & & 0.58 & 0.62 & 0.67 & 0.61 \\
\end{tabular}
\end{ruledtabular}
\end{table}

Two nodes are open twins if they have the same neighbors and closed twins if they have the same neighbors apart from each other; in weighted networks, the lengths to the shared neighbors must also agree. Exchanging the labels of two twins is an automorphism of the shortest-path metric, so it leaves $F$ unchanged and maps every terminal configuration to another of equal stress; twins are at most two hops apart. We retain one representative per twin class in each network and recompute both contrasts from its existing terminal configurations using pairs of retained nodes ($\mathcal C_{q}$ and $\mathcal C_{q,{\rm shell}}$). The twin fraction, the fraction of nodes removed, has a median of 0.039 in the real networks and 0.003 in their randomizations; it is larger in the real networks in 16 of 25, smaller in 4 (the three ENZYMES networks and soc-wiki-Vote), and zero in both in 5. The twin-merged ratio $\mathcal C_{q,{\rm shell}}$ differs from $\mathcal C_{\rm shell}$ by more than 0.05 in 3 networks, all with twin fraction $\ge0.24$: bn-mouse-vis-cortex-2 (1.12 to 0.81), Chilean grid (reduced) (0.68 to 0.78), and ca-netscience (0.26 to 0.18). Merging twins thus lowers the contrast in some networks and raises it in others; $\mathcal C_{q,{\rm shell}}<1$ in all 25 (median 0.61). Appendix~\ref{sm:stress-match} asks the complementary question, whether the contrast survives at matched stress.

\subsection{Stress-matched contrast}\label{sm:stress-match}
A real network might scatter less only because its shortest-path distances are easier to realize in $\mathbb R^p$. We measure this embeddability by the normalized stress $\eta=F_\star/S_\Delta$, where $F_\star$ is the stress of a terminal configuration and $S_\Delta=\sum_{i<j}(d^{\rm G}_{ij})^2$. We take $\eta$ as the median over the first 50 census terminal configurations of the real network and as one value per null realization ($R=50$ per null model, $M=50$). At a stationary point of $F$, invariance under rescaling gives $\sum_{i<j}d_{ij}^2=S_\Delta-F$, so Kruskal's stress-1~\cite{Kruskal1964} equals $\sqrt{\eta/(1-\eta)}$, a monotone function of $\eta$; matching on either gives the same comparisons. Because $\eta$ and $\mathcal I$ range over orders of magnitude across networks, we use base-10 logarithms in this appendix and state differences in decades, the unit of the logarithmic axes of the figures; the natural logarithm of Appendix~\ref{sm:info} belongs to the entropy, which is measured in nats.

The real network has a lower $\eta$ than all 50 degree-preserving realizations in 57 of the 63 non-road networks (median ratio to the null median $0.78$) and than all 50 ER-derived realizations in 56 (median $0.63$). Within one null ensemble, $\eta$ varies little: the median standard deviation of $\log_{10}\eta$ is $0.003$, against a median real-to-null gap of $0.11$ decades. The real network therefore lies far outside its own null ensemble (median standardized difference $-35$), and we cannot condition the contrast on $\eta$ within a network without extrapolation. Across the realizations of one ensemble, $\log_{10}\mathcal I$ increases with $\log_{10}\eta$ (median Spearman $\rho_S=0.53$, median slope $2.2$). Extrapolating this local slope to $\eta_{\rm real}$ would account for the whole contrast: the real network then lies below the extrapolated line in only 25 of 63 networks (median residual $+0.08$ decades). The slope, however, describes fluctuations between realizations over $0.003$ decades; across networks, the null means follow a slope of $1.0$ ($\rho_S=0.93$), and the real networks follow one of $0.50$ ($\rho_S=0.65$). We therefore match across networks instead.

For each real network, we take the 50 degree-preserving realizations of the other 62 non-road networks whose $\eta$ is closest to $\eta_{\rm real}$ and compare $\log_{10}\bar{\mathcal I}_{\rm real}$ with the median of their $\log_{10}\mathcal I$. The real network lies below this matched reference in 51 of 63 networks (two-sided sign test $p=7\times10^{-7}$), by a median factor of $0.73$. In the 60 networks with $\mathcal C_{\rm deg}<1$, the matched residual is a median $53\%$ of $\log\mathcal C_{\rm deg}$. Matching jointly on $\log\eta$ and $\log N$ gives 51 of 63 (median factor $0.71$), and drawing the matched realizations from both null models gives 50 of 63 ($0.74$). The residual has no detectable rank correlation with $\eta_{\rm real}/\eta_{\rm deg}$ ($\rho_S=0.15$, $p=0.23$).

Table~\ref{tab:stress-window} restricts the comparison to networks whose own degree-preserving null has nearly the same $\eta$. As the window narrows, the median $\mathcal C_{\rm deg}$ moves toward unity. The networks with $\eta_{\rm real}\approx\eta_{\rm deg}$ include the two retweet networks rt-lolgop and rt-occupywallst ($\mathcal C_{\rm deg}=0.99$), web-edu ($1.24$), bn-mouse-kasthuri-v4 ($1.04$), and ia-infect-hyper ($0.97$), networks whose randomizations change both $\eta$ and $\mathcal I$ little, so the windows select weak contrasts as well as matched stress.

Embeddability is itself a property of the shortest-path metric, so this comparison separates two topological contributions, not a topological contribution from a non-topological one. Embeddability, measured by $\eta$, accounts for part of the contrast, roughly half of $\log\mathcal C_{\rm deg}$ under cross-network matching, and does not account for the rest. These comparisons do not separate embeddability from the other features that the null models retain or remove.

\begin{table}[!t]
\caption{Degree-null contrast in networks whose normalized-stress ratio $\eta_{\rm real}/\eta_{\rm deg}$ lies in $[1/(1+\theta),\,1+\theta]$; $\eta_{\rm deg}$ is the median over the $R=50$ realizations. $n$: networks in the window; $n_{<1}$: those with $\mathcal C_{\rm deg}<1$; $p$: two-sided sign test.}
\label{tab:stress-window}
\begin{ruledtabular}
\begin{tabular}{l r r r r}
$\theta$ & $n$ & $n_{<1}$ & median $\mathcal C_{\rm deg}$ & $p$ \\
\hline
0.50 & 47 & 44 & 0.64 & $2\times10^{-10}$ \\
0.30 & 34 & 32 & 0.67 & $7\times10^{-8}$ \\
0.20 & 19 & 17 & 0.74 & $7\times10^{-4}$ \\
0.10 & 10 & 8 & 0.89 & 0.11 \\
0.05 & 4 & 2 & 1.00 & 1 \\
\end{tabular}
\end{ruledtabular}
\end{table}

\subsection{Objective and initialization}\label{sm:protocol-dep}
A weighted objective $F_W=\sum_{i<j}\omega_{ij}(d_{ij}-d^{\rm G}_{ij})^2$ with pair weights $\omega_{ij}$, for example $\omega_{ij}=(d^{\rm G}_{ij})^{-2}$, changes the landscape itself and defines a different protocol; the census uses unit pair weights only. We therefore asked whether the contrast with the degree-preserving null survives a change of protocol. In the 25 non-road networks with $N\le1000$ we recomputed, with $M=50$ terminal configurations (seeds 1000--1049) on the real network and on the first ten census degree-preserving realizations, (i) the census protocol, (ii) the Kamada--Kawai objective~\cite{KamadaKawai1989}, $\omega_{ij}=(d^{\rm G}_{ij})^{-2}$, with the same uniform start, weighted SMACOF (Guttman transform with the Moore--Penrose inverse of the weighted Laplacian) and L-BFGS-B with the exact gradient and the census tolerances, and (iii) the census minimization started from classical (Torgerson) multidimensional scaling (MDS)~\cite{Torgerson1952} plus isotropic Gaussian noise of standard deviation $0.1$ times the root-mean-square coordinate (Table~\ref{tab:protocol}). With $\mathcal C=\hat{\mathcal I}_{50}/\langle\mathcal I\rangle_{\rm deg}$, the real network lies below the null mean in 24, 25, and 21 of the 25 networks for protocols (i), (ii), and (iii), respectively (two-sided sign tests $p=2\times10^{-6}$, $6\times10^{-8}$, and $9\times10^{-4}$), with medians 0.56, 0.45, and 0.51.

\begin{table}[!t]
\caption{Protocol dependence of the degree-null contrast for the 25 non-road networks with $N\le1000$. $\mathcal C=\hat{\mathcal I}_{50}/\langle\mathcal I\rangle_{\rm deg}$ with $M=50$ terminal configurations (seeds 1000--1049) on the real network and on the first ten census degree-preserving realizations. Census: uniform start, SMACOF, L-BFGS-B on the raw stress (Appendix~\ref{sm:numerical-validation}). Kamada--Kawai: same start, pair weights $\omega_{ij}=(d^{\rm G}_{ij})^{-2}$ (weighted SMACOF and L-BFGS-B). Classical: start from Torgerson (classical) MDS of $d^{\rm G}$ plus isotropic Gaussian noise of standard deviation $0.1$ times the root-mean-square coordinate, then the census minimization. $^{\ddagger}$L-BFGS-B reached its iteration limit in nearly all runs.}
\label{tab:protocol}
\begin{ruledtabular}
\begin{tabular}{lrccc}
Network & $N$ & Census & Kamada--Kawai & Classical \\
\colrule
\quad ca-sandi auths & 81 & 0.58 & 0.29 & 0.12 \\
\quad ia-infect-hyper & 113 & 0.97 & 0.92 & 1.10 \\
\quad ENZYMES-g297 & 121 & 0.51 & 0.48 & 0.45 \\
\quad ENZYMES-g295 & 123 & 0.95 & 0.68 & $<0.01$ \\
\quad ENZYMES-g296 & 125 & 0.52 & 0.37 & 2.02 \\
\quad eco-foodweb-baywet & 128 & 0.44 & 0.40 & 0.29 \\
\quad eco-foodweb-baydry & 128 & 0.32 & 0.42 & 0.24 \\
\quad ia-radoslaw-email & 167 & 0.66 & 0.63 & 0.47 \\
\quad bn-mouse-vis-cortex-2 & 193 & 0.96 & 0.96 & 1.29 \\
\quad bn-mouse-brain-1 & 213 & 0.59 & 0.58 & 0.19 \\
\quad Chilean grid (reduced) & 218 & 0.55 & 0.44 & 1.17 \\
\quad ia-primary-school & 242 & 0.60 & 0.22 & 0.02 \\
\quad bn-macaque-rhesus-1 & 242 & 0.45 & 0.28 & 0.09 \\
\quad Chilean grid (no tap) & 280 & 0.26 & 0.19$^{\ddagger}$ & 0.51 \\
\quad Chilean grid (with tap) & 304 & 0.24 & 0.22$^{\ddagger}$ & 0.61 \\
\quad inf-USAir97 & 332 & 0.14 & 0.13 & 0.07 \\
\quad ca-netscience & 352 & 0.29 & 0.24 & 0.31 \\
\quad bio-celegans & 453 & 0.60 & 0.30 & 0.51 \\
\quad econ-mbeacxc & 487 & 0.66 & 0.73 & 0.93 \\
\quad fb-pages-food & 620 & 0.59 & 0.53 & 0.62 \\
\quad web-polblogs & 643 & 0.56 & 0.52 & 0.68 \\
\quad rt-twitter-copen & 761 & 0.96 & 0.72 & 0.84 \\
\quad socfb-Caltech36 & 762 & 0.49 & 0.44 & 0.09 \\
\quad soc-wiki-Vote & 889 & 0.48 & 0.49 & 0.67 \\
\quad bn-mouse-kasthuri-v4 & 987 & 1.08 & 0.91 & 0.84 \\
\colrule
$\mathcal C<1$ & & 24/25 & 25/25 & 21/25 \\
Median $\mathcal C$ & & 0.56 & 0.45 & 0.51 \\
\end{tabular}
\end{ruledtabular}
\end{table}

The Kamada--Kawai values follow the census ones closely ($\rho_S=0.81$; in 24 of the 25 networks, the two ratios are both below or both above unity), although L-BFGS-B reached its iteration limit in nearly all runs on the two Chilean grids with $N\ge280$; without them, 23 of 23 remain below unity. The classical start is a different sampling law rather than a different landscape: runs start near one configuration, the scores drop by an order of magnitude (median $\hat{\mathcal I}_{50}=0.006$ against 0.058; all 50 terminal configurations of ENZYMES-g295 coincide), and the ratio becomes noisy (coefficient of variation of $\mathcal I$ across the ten null realizations 0.37, against 0.08 for the census), so that its agreement with the census values is weak ($\rho_S=0.35$). What carries over to the classical start is the direction of the contrast, with the real network below its degree-preserving null ($\mathcal C<1$), not the size of the ratio. The census-protocol run reproduces the first-block scores of Table~\ref{tab:block-audit} to the printed precision in 22 of the 25 networks; in eco-foodweb-baydry, eco-foodweb-baywet, and ia-radoslaw-email it differs by $10$--$22\%$, within the spread of the ten census blocks of these networks.

\subsection{Subsamples, size, and density}\label{sec:subsamples}
The contrast with the degree-preserving null model does not rest on a part of the sample. It holds in both halves of the sample split at the median $N$ (30 of 32 and 30 of 31), in all 14 category medians (46 of 49 networks without the social category), and in the 53 unweighted networks (50 below unity; median $0.588$); these counts do not establish independence from category. Across $N=81$--9885, $\mathcal C_{\rm deg}$ has no rank correlation with $N$ ($\rho_S=0.00$), whereas it decreases with the mean degree ($\rho_S=-0.35$, $p=0.005$), which both nulls preserve; the trend therefore marks a stronger contrast in denser networks, not a density mismatch.

\subsection{Rank tests for single networks}\label{sm:rank-calibration}
The counts of networks below their null means describe the census as a whole. To make a statement about a single network, we rank its score among those of its null realizations. The observed score is the first block of 50 runs in seed order, fixed before we saw the results. If the observed score and the $R$ null scores are jointly exchangeable, $(b+1)/(R+1)$, with $b$ the number of null scores at or below the observed one, is a valid lower-tail Monte Carlo rank~\cite{Hemerik2018}; equal numbers of runs alone do not make the network realizations exchangeable. In the 63 non-road networks of the 165-network census, the nominal Benjamini--Hochberg classification at $q<0.05$ selects 53 networks for the degree-preserving randomization and 50 for the ER-derived null; all 53 first-block scores of the former have rank $1/51$ and $q=0.0233$. Using each of the ten fixed blocks in turn yields 51--53 and 50--51 networks; this checks sensitivity to the sampling of initializations and does not treat the blocks as new, independent networks. The giant-component law of the sparse ER-derived sampler differs from that of a uniform connected $G(N,E)$, and Benjamini--Hochberg control also requires conditions on the dependence among the network samples. Until these conditions are justified, we report the ranks and Benjamini--Hochberg labels as the output of this randomization procedure, not as a guarantee on the false-discovery rate, and we keep the cross-network directional counts descriptive, since neither their independence nor the reference probability $1/2$ of a sign test has been established.

\bibliography{NEI_PRE}

\begin{thebibliography}{79}%
\makeatletter
\providecommand \@ifxundefined [1]{%
 \@ifx{#1\undefined}
}%
\providecommand \@ifnum [1]{%
 \ifnum #1\expandafter \@firstoftwo
 \else \expandafter \@secondoftwo
 \fi
}%
\providecommand \@ifx [1]{%
 \ifx #1\expandafter \@firstoftwo
 \else \expandafter \@secondoftwo
 \fi
}%
\providecommand \natexlab [1]{#1}%
\providecommand \enquote  [1]{``#1''}%
\providecommand \bibnamefont  [1]{#1}%
\providecommand \bibfnamefont [1]{#1}%
\providecommand \citenamefont [1]{#1}%
\providecommand \href@noop [0]{\@secondoftwo}%
\providecommand \href [0]{\begingroup \@sanitize@url \@href}%
\providecommand \@href[1]{\@@startlink{#1}\@@href}%
\providecommand \@@href[1]{\endgroup#1\@@endlink}%
\providecommand \@sanitize@url [0]{\catcode `\\12\catcode `\$12\catcode
  `\&12\catcode `\#12\catcode `\^12\catcode `\_12\catcode `\%12\relax}%
\providecommand \@@startlink[1]{}%
\providecommand \@@endlink[0]{}%
\providecommand \url  [0]{\begingroup\@sanitize@url \@url }%
\providecommand \@url [1]{\endgroup\@href {#1}{\urlprefix }}%
\providecommand \urlprefix  [0]{URL }%
\providecommand \Eprint [0]{\href }%
\providecommand \doibase [0]{https://doi.org/}%
\providecommand \selectlanguage [0]{\@gobble}%
\providecommand \bibinfo  [0]{\@secondoftwo}%
\providecommand \bibfield  [0]{\@secondoftwo}%
\providecommand \translation [1]{[#1]}%
\providecommand \BibitemOpen [0]{}%
\providecommand \bibitemStop [0]{}%
\providecommand \bibitemNoStop [0]{.\EOS\space}%
\providecommand \EOS [0]{\spacefactor3000\relax}%
\providecommand \BibitemShut  [1]{\csname bibitem#1\endcsname}%
\let\auto@bib@innerbib\@empty
\bibitem [{\citenamefont {Newman}(2018)}]{Newman2018}%
  \BibitemOpen
  \bibfield  {author} {\bibinfo {author} {\bibfnamefont {M.~E.~J.}\
  \bibnamefont {Newman}},\ }\href@noop {} {\emph {\bibinfo {title}
  {Networks}}},\ \bibinfo {edition} {2nd}\ ed.\ (\bibinfo  {publisher} {Oxford
  University Press},\ \bibinfo {address} {Oxford},\ \bibinfo {year}
  {2018})\BibitemShut {NoStop}%
\bibitem [{\citenamefont {Barab{\'a}si}(2016)}]{Barabasi2016}%
  \BibitemOpen
  \bibfield  {author} {\bibinfo {author} {\bibfnamefont {A.-L.}\ \bibnamefont
  {Barab{\'a}si}},\ }\href@noop {} {\emph {\bibinfo {title} {Network
  Science}}}\ (\bibinfo  {publisher} {Cambridge University Press},\ \bibinfo
  {address} {Cambridge},\ \bibinfo {year} {2016})\BibitemShut {NoStop}%
\bibitem [{\citenamefont {Cui}\ \emph {et~al.}(2019)\citenamefont {Cui},
  \citenamefont {Wang}, \citenamefont {Pei},\ and\ \citenamefont
  {Zhu}}]{Cui2019}%
  \BibitemOpen
  \bibfield  {author} {\bibinfo {author} {\bibfnamefont {P.}~\bibnamefont
  {Cui}}, \bibinfo {author} {\bibfnamefont {X.}~\bibnamefont {Wang}}, \bibinfo
  {author} {\bibfnamefont {J.}~\bibnamefont {Pei}},\ and\ \bibinfo {author}
  {\bibfnamefont {W.}~\bibnamefont {Zhu}},\ }\bibfield  {title} {\bibinfo
  {title} {A survey on network embedding},\ }\href
  {https://doi.org/10.1109/TKDE.2018.2849727} {\bibfield  {journal} {\bibinfo
  {journal} {IEEE Trans. Knowl. Data Eng.}\ }\textbf {\bibinfo {volume} {31}},\
  \bibinfo {pages} {833} (\bibinfo {year} {2019})}\BibitemShut {NoStop}%
\bibitem [{\citenamefont {Goyal}\ and\ \citenamefont
  {Ferrara}(2018)}]{Goyal2018}%
  \BibitemOpen
  \bibfield  {author} {\bibinfo {author} {\bibfnamefont {P.}~\bibnamefont
  {Goyal}}\ and\ \bibinfo {author} {\bibfnamefont {E.}~\bibnamefont
  {Ferrara}},\ }\bibfield  {title} {\bibinfo {title} {Graph embedding
  techniques, applications, and performance: A survey},\ }\href
  {https://doi.org/10.1016/j.knosys.2018.03.022} {\bibfield  {journal}
  {\bibinfo  {journal} {Knowl.-Based Syst.}\ }\textbf {\bibinfo {volume}
  {151}},\ \bibinfo {pages} {78} (\bibinfo {year} {2018})}\BibitemShut
  {NoStop}%
\bibitem [{\citenamefont {Perozzi}\ \emph {et~al.}(2014)\citenamefont
  {Perozzi}, \citenamefont {Al-Rfou},\ and\ \citenamefont
  {Skiena}}]{Perozzi2014}%
  \BibitemOpen
  \bibfield  {author} {\bibinfo {author} {\bibfnamefont {B.}~\bibnamefont
  {Perozzi}}, \bibinfo {author} {\bibfnamefont {R.}~\bibnamefont {Al-Rfou}},\
  and\ \bibinfo {author} {\bibfnamefont {S.}~\bibnamefont {Skiena}},\
  }\bibfield  {title} {\bibinfo {title} {{DeepWalk}: Online learning of social
  representations},\ }in\ \href {https://doi.org/10.1145/2623330.2623732}
  {\emph {\bibinfo {booktitle} {Proceedings of the 20th ACM SIGKDD
  International Conference on Knowledge Discovery and Data Mining}}}\ (\bibinfo
  {year} {2014})\ pp.\ \bibinfo {pages} {701--710}\BibitemShut {NoStop}%
\bibitem [{\citenamefont {Grover}\ and\ \citenamefont
  {Leskovec}(2016)}]{Grover2016}%
  \BibitemOpen
  \bibfield  {author} {\bibinfo {author} {\bibfnamefont {A.}~\bibnamefont
  {Grover}}\ and\ \bibinfo {author} {\bibfnamefont {J.}~\bibnamefont
  {Leskovec}},\ }\bibfield  {title} {\bibinfo {title} {node2vec: Scalable
  feature learning for networks},\ }in\ \href
  {https://doi.org/10.1145/2939672.2939754} {\emph {\bibinfo {booktitle}
  {Proceedings of the 22nd ACM SIGKDD International Conference on Knowledge
  Discovery and Data Mining}}}\ (\bibinfo {year} {2016})\ pp.\ \bibinfo {pages}
  {855--864}\BibitemShut {NoStop}%
\bibitem [{\citenamefont {Kleinberg}(2000)}]{Kleinberg2000}%
  \BibitemOpen
  \bibfield  {author} {\bibinfo {author} {\bibfnamefont {J.~M.}\ \bibnamefont
  {Kleinberg}},\ }\bibfield  {title} {\bibinfo {title} {Navigation in a small
  world},\ }\href {https://doi.org/10.1038/35022643} {\bibfield  {journal}
  {\bibinfo  {journal} {Nature}\ }\textbf {\bibinfo {volume} {406}},\ \bibinfo
  {pages} {845} (\bibinfo {year} {2000})}\BibitemShut {NoStop}%
\bibitem [{\citenamefont {Bogu{\~n}{\'a}}\ \emph {et~al.}(2009)\citenamefont
  {Bogu{\~n}{\'a}}, \citenamefont {Krioukov},\ and\ \citenamefont
  {Claffy}}]{Boguna2009}%
  \BibitemOpen
  \bibfield  {author} {\bibinfo {author} {\bibfnamefont {M.}~\bibnamefont
  {Bogu{\~n}{\'a}}}, \bibinfo {author} {\bibfnamefont {D.}~\bibnamefont
  {Krioukov}},\ and\ \bibinfo {author} {\bibfnamefont {K.~C.}\ \bibnamefont
  {Claffy}},\ }\bibfield  {title} {\bibinfo {title} {Navigability of complex
  networks},\ }\href {https://doi.org/10.1038/nphys1130} {\bibfield  {journal}
  {\bibinfo  {journal} {Nat. Phys.}\ }\textbf {\bibinfo {volume} {5}},\
  \bibinfo {pages} {74} (\bibinfo {year} {2009})}\BibitemShut {NoStop}%
\bibitem [{\citenamefont {Lee}\ and\ \citenamefont
  {Holme}(2012{\natexlab{a}})}]{PhysRevLett.108.128701}%
  \BibitemOpen
  \bibfield  {author} {\bibinfo {author} {\bibfnamefont {S.~H.}\ \bibnamefont
  {Lee}}\ and\ \bibinfo {author} {\bibfnamefont {P.}~\bibnamefont {Holme}},\
  }\bibfield  {title} {\bibinfo {title} {Exploring maps with greedy
  navigators},\ }\href {https://doi.org/10.1103/PhysRevLett.108.128701}
  {\bibfield  {journal} {\bibinfo  {journal} {Phys. Rev. Lett.}\ }\textbf
  {\bibinfo {volume} {108}},\ \bibinfo {pages} {128701} (\bibinfo {year}
  {2012}{\natexlab{a}})}\BibitemShut {NoStop}%
\bibitem [{\citenamefont {Lee}\ and\ \citenamefont
  {Holme}(2012{\natexlab{b}})}]{Lee2012PRE}%
  \BibitemOpen
  \bibfield  {author} {\bibinfo {author} {\bibfnamefont {S.~H.}\ \bibnamefont
  {Lee}}\ and\ \bibinfo {author} {\bibfnamefont {P.}~\bibnamefont {Holme}},\
  }\bibfield  {title} {\bibinfo {title} {Geometric properties of graph layouts
  optimized for greedy navigation},\ }\href
  {https://doi.org/10.1103/PhysRevE.86.067103} {\bibfield  {journal} {\bibinfo
  {journal} {Phys. Rev. E}\ }\textbf {\bibinfo {volume} {86}},\ \bibinfo
  {pages} {067103} (\bibinfo {year} {2012}{\natexlab{b}})}\BibitemShut
  {NoStop}%
\bibitem [{\citenamefont {Hamilton}\ \emph {et~al.}(2017)\citenamefont
  {Hamilton}, \citenamefont {Ying},\ and\ \citenamefont
  {Leskovec}}]{Hamilton2017GraphSAGE}%
  \BibitemOpen
  \bibfield  {author} {\bibinfo {author} {\bibfnamefont {W.~L.}\ \bibnamefont
  {Hamilton}}, \bibinfo {author} {\bibfnamefont {R.}~\bibnamefont {Ying}},\
  and\ \bibinfo {author} {\bibfnamefont {J.}~\bibnamefont {Leskovec}},\
  }\bibfield  {title} {\bibinfo {title} {Inductive representation learning on
  large graphs},\ }in\ \href@noop {} {\emph {\bibinfo {booktitle} {Advances in
  Neural Information Processing Systems 30 (NIPS 2017)}}}\ (\bibinfo {year}
  {2017})\ pp.\ \bibinfo {pages} {1024--1034}\BibitemShut {NoStop}%
\bibitem [{\citenamefont {Schumacher}\ \emph {et~al.}(2021)\citenamefont
  {Schumacher}, \citenamefont {Wolf}, \citenamefont {Ritzert}, \citenamefont
  {Lemmerich}, \citenamefont {Grohe},\ and\ \citenamefont
  {Strohmaier}}]{Schumacher2022}%
  \BibitemOpen
  \bibfield  {author} {\bibinfo {author} {\bibfnamefont {T.}~\bibnamefont
  {Schumacher}}, \bibinfo {author} {\bibfnamefont {H.}~\bibnamefont {Wolf}},
  \bibinfo {author} {\bibfnamefont {M.}~\bibnamefont {Ritzert}}, \bibinfo
  {author} {\bibfnamefont {F.}~\bibnamefont {Lemmerich}}, \bibinfo {author}
  {\bibfnamefont {M.}~\bibnamefont {Grohe}},\ and\ \bibinfo {author}
  {\bibfnamefont {M.}~\bibnamefont {Strohmaier}},\ }\bibfield  {title}
  {\bibinfo {title} {The effects of randomness on the stability of node
  embeddings},\ }in\ \href {https://doi.org/10.1007/978-3-030-93736-2_16}
  {\emph {\bibinfo {booktitle} {Machine Learning and Principles and Practice of
  Knowledge Discovery in Databases}}},\ \bibinfo {series} {Communications in
  Computer and Information Science}, Vol.\ \bibinfo {volume} {1524},\ \bibinfo
  {editor} {edited by\ \bibinfo {editor} {\bibfnamefont {M.}~\bibnamefont
  {Kamp}} \emph {et~al.}}\ (\bibinfo  {publisher} {Springer, Cham},\ \bibinfo
  {year} {2021})\ pp.\ \bibinfo {pages} {197--215},\ \Eprint
  {https://arxiv.org/abs/2005.10039} {arXiv:2005.10039} \BibitemShut {NoStop}%
\bibitem [{\citenamefont {Schumacher}\ \emph {et~al.}(2026)\citenamefont
  {Schumacher}, \citenamefont {Reichelt},\ and\ \citenamefont
  {Strohmaier}}]{Schumacher2026}%
  \BibitemOpen
  \bibfield  {author} {\bibinfo {author} {\bibfnamefont {T.}~\bibnamefont
  {Schumacher}}, \bibinfo {author} {\bibfnamefont {S.}~\bibnamefont
  {Reichelt}},\ and\ \bibinfo {author} {\bibfnamefont {M.}~\bibnamefont
  {Strohmaier}},\ }\bibfield  {title} {\bibinfo {title} {The impact of
  dimensionality on the stability of node embeddings},\ }\href
  {https://doi.org/10.1007/s41109-026-00830-2} {\bibfield  {journal} {\bibinfo
  {journal} {Appl. Netw. Sci.}\ }\textbf {\bibinfo {volume} {11}},\ \bibinfo
  {pages} {59} (\bibinfo {year} {2026})}\BibitemShut {NoStop}%
\bibitem [{\citenamefont {Gu}\ \emph {et~al.}(2021)\citenamefont {Gu},
  \citenamefont {Tandon}, \citenamefont {Ahn},\ and\ \citenamefont
  {Radicchi}}]{Gu2021}%
  \BibitemOpen
  \bibfield  {author} {\bibinfo {author} {\bibfnamefont {W.}~\bibnamefont
  {Gu}}, \bibinfo {author} {\bibfnamefont {A.}~\bibnamefont {Tandon}}, \bibinfo
  {author} {\bibfnamefont {Y.-Y.}\ \bibnamefont {Ahn}},\ and\ \bibinfo {author}
  {\bibfnamefont {F.}~\bibnamefont {Radicchi}},\ }\bibfield  {title} {\bibinfo
  {title} {Principled approach to the selection of the embedding dimension of
  networks},\ }\href {https://doi.org/10.1038/s41467-021-23795-5} {\bibfield
  {journal} {\bibinfo  {journal} {Nat. Commun.}\ }\textbf {\bibinfo {volume}
  {12}},\ \bibinfo {pages} {3772} (\bibinfo {year} {2021})}\BibitemShut
  {NoStop}%
\bibitem [{\citenamefont {de~Leeuw}(1977)}]{deleeuw1977applications}%
  \BibitemOpen
  \bibfield  {author} {\bibinfo {author} {\bibfnamefont {J.}~\bibnamefont
  {de~Leeuw}},\ }\bibfield  {title} {\bibinfo {title} {Applications of convex
  analysis to multidimensional scaling},\ }in\ \href@noop {} {\emph {\bibinfo
  {booktitle} {Recent Developments in Statistics}}},\ \bibinfo {editor} {edited
  by\ \bibinfo {editor} {\bibfnamefont {J.~R.}\ \bibnamefont {Barra}}, \bibinfo
  {editor} {\bibfnamefont {F.}~\bibnamefont {Brodeau}}, \bibinfo {editor}
  {\bibfnamefont {G.}~\bibnamefont {Romier}},\ and\ \bibinfo {editor}
  {\bibfnamefont {B.}~\bibnamefont {Van~Cutsem}}}\ (\bibinfo  {publisher}
  {North-Holland},\ \bibinfo {address} {Amsterdam},\ \bibinfo {year} {1977})\
  pp.\ \bibinfo {pages} {133--145}\BibitemShut {NoStop}%
\bibitem [{\citenamefont {Borg}\ and\ \citenamefont
  {Mair}(2017)}]{BorgMair2017}%
  \BibitemOpen
  \bibfield  {author} {\bibinfo {author} {\bibfnamefont {I.}~\bibnamefont
  {Borg}}\ and\ \bibinfo {author} {\bibfnamefont {P.}~\bibnamefont {Mair}},\
  }\bibfield  {title} {\bibinfo {title} {The choice of initial configurations
  in multidimensional scaling: Local minima, fit, and interpretability},\
  }\href {https://doi.org/10.17713/ajs.v46i2.561} {\bibfield  {journal}
  {\bibinfo  {journal} {Austrian J. Stat.}\ }\textbf {\bibinfo {volume} {46}},\
  \bibinfo {pages} {19} (\bibinfo {year} {2017})}\BibitemShut {NoStop}%
\bibitem [{\citenamefont {Groenen}\ and\ \citenamefont
  {Heiser}(1996)}]{Groenen1996}%
  \BibitemOpen
  \bibfield  {author} {\bibinfo {author} {\bibfnamefont {P.~J.~F.}\
  \bibnamefont {Groenen}}\ and\ \bibinfo {author} {\bibfnamefont {W.~J.}\
  \bibnamefont {Heiser}},\ }\bibfield  {title} {\bibinfo {title} {The tunneling
  method for global optimization in multidimensional scaling},\ }\href
  {https://doi.org/10.1007/BF02294553} {\bibfield  {journal} {\bibinfo
  {journal} {Psychometrika}\ }\textbf {\bibinfo {volume} {61}},\ \bibinfo
  {pages} {529} (\bibinfo {year} {1996})}\BibitemShut {NoStop}%
\bibitem [{\citenamefont {Stillinger}\ and\ \citenamefont
  {Weber}(1982)}]{Stillinger1982}%
  \BibitemOpen
  \bibfield  {author} {\bibinfo {author} {\bibfnamefont {F.~H.}\ \bibnamefont
  {Stillinger}}\ and\ \bibinfo {author} {\bibfnamefont {T.~A.}\ \bibnamefont
  {Weber}},\ }\bibfield  {title} {\bibinfo {title} {Hidden structure in
  liquids},\ }\href {https://doi.org/10.1103/PhysRevA.25.978} {\bibfield
  {journal} {\bibinfo  {journal} {Phys. Rev. A}\ }\textbf {\bibinfo {volume}
  {25}},\ \bibinfo {pages} {978} (\bibinfo {year} {1982})}\BibitemShut
  {NoStop}%
\bibitem [{\citenamefont {Xu}\ \emph {et~al.}(2011)\citenamefont {Xu},
  \citenamefont {Frenkel},\ and\ \citenamefont {Liu}}]{Xu2011}%
  \BibitemOpen
  \bibfield  {author} {\bibinfo {author} {\bibfnamefont {N.}~\bibnamefont
  {Xu}}, \bibinfo {author} {\bibfnamefont {D.}~\bibnamefont {Frenkel}},\ and\
  \bibinfo {author} {\bibfnamefont {A.~J.}\ \bibnamefont {Liu}},\ }\bibfield
  {title} {\bibinfo {title} {Direct determination of the size of basins of
  attraction of jammed solids},\ }\href
  {https://doi.org/10.1103/PhysRevLett.106.245502} {\bibfield  {journal}
  {\bibinfo  {journal} {Phys. Rev. Lett.}\ }\textbf {\bibinfo {volume} {106}},\
  \bibinfo {pages} {245502} (\bibinfo {year} {2011})}\BibitemShut {NoStop}%
\bibitem [{\citenamefont {P{\'o}sfai}\ \emph {et~al.}(2024)\citenamefont
  {P{\'o}sfai}, \citenamefont {Szegedy}, \citenamefont {Ba{\v{c}}i{\'c}},
  \citenamefont {Blagojevi{\'c}}, \citenamefont {Ab{\'e}rt}, \citenamefont
  {Kert{\'e}sz}, \citenamefont {Lov{\'a}sz},\ and\ \citenamefont
  {Barab{\'a}si}}]{Posfai2024}%
  \BibitemOpen
  \bibfield  {author} {\bibinfo {author} {\bibfnamefont {M.}~\bibnamefont
  {P{\'o}sfai}}, \bibinfo {author} {\bibfnamefont {B.}~\bibnamefont {Szegedy}},
  \bibinfo {author} {\bibfnamefont {I.}~\bibnamefont {Ba{\v{c}}i{\'c}}},
  \bibinfo {author} {\bibfnamefont {L.}~\bibnamefont {Blagojevi{\'c}}},
  \bibinfo {author} {\bibfnamefont {M.}~\bibnamefont {Ab{\'e}rt}}, \bibinfo
  {author} {\bibfnamefont {J.}~\bibnamefont {Kert{\'e}sz}}, \bibinfo {author}
  {\bibfnamefont {L.}~\bibnamefont {Lov{\'a}sz}},\ and\ \bibinfo {author}
  {\bibfnamefont {A.-L.}\ \bibnamefont {Barab{\'a}si}},\ }\bibfield  {title}
  {\bibinfo {title} {Impact of physicality on network structure},\ }\href
  {https://doi.org/10.1038/s41567-023-02267-1} {\bibfield  {journal} {\bibinfo
  {journal} {Nat. Phys.}\ }\textbf {\bibinfo {volume} {20}},\ \bibinfo {pages}
  {142} (\bibinfo {year} {2024})}\BibitemShut {NoStop}%
\bibitem [{\citenamefont {Both}\ \emph {et~al.}(2026)\citenamefont {Both},
  \citenamefont {Chen}, \citenamefont {Gao}, \citenamefont {Mooij},
  \citenamefont {Charara}, \citenamefont {Wadhwa}, \citenamefont {Portela},\
  and\ \citenamefont {Barab{\'a}si}}]{Both2026}%
  \BibitemOpen
  \bibfield  {author} {\bibinfo {author} {\bibfnamefont {C.}~\bibnamefont
  {Both}}, \bibinfo {author} {\bibfnamefont {A.~Y.-J.}\ \bibnamefont {Chen}},
  \bibinfo {author} {\bibfnamefont {T.-T.}\ \bibnamefont {Gao}}, \bibinfo
  {author} {\bibfnamefont {N.}~\bibnamefont {Mooij}}, \bibinfo {author}
  {\bibfnamefont {M.}~\bibnamefont {Charara}}, \bibinfo {author} {\bibfnamefont
  {J.}~\bibnamefont {Wadhwa}}, \bibinfo {author} {\bibfnamefont {C.~M.}\
  \bibnamefont {Portela}},\ and\ \bibinfo {author} {\bibfnamefont {A.-L.}\
  \bibnamefont {Barab{\'a}si}},\ }\bibfield  {title} {\bibinfo {title}
  {Scale-rich network-based metamaterials},\ }\href
  {https://doi.org/10.1038/s41586-026-11191-2} {\bibfield  {journal} {\bibinfo
  {journal} {Nature (London)}\ }\textbf {\bibinfo {volume} {659}},\ \bibinfo
  {pages} {345} (\bibinfo {year} {2026})}\BibitemShut {NoStop}%
\bibitem [{\citenamefont {Erd{\H{o}}s}\ and\ \citenamefont
  {R{\'e}nyi}(1959)}]{ErdosRenyi1959}%
  \BibitemOpen
  \bibfield  {author} {\bibinfo {author} {\bibfnamefont {P.}~\bibnamefont
  {Erd{\H{o}}s}}\ and\ \bibinfo {author} {\bibfnamefont {A.}~\bibnamefont
  {R{\'e}nyi}},\ }\bibfield  {title} {\bibinfo {title} {On random graphs.
  {I}},\ }\href@noop {} {\bibfield  {journal} {\bibinfo  {journal} {Publ. Math.
  Debrecen}\ }\textbf {\bibinfo {volume} {6}},\ \bibinfo {pages} {290}
  (\bibinfo {year} {1959})}\BibitemShut {NoStop}%
\bibitem [{\citenamefont {Kim}\ \emph {et~al.}(2018)\citenamefont {Kim},
  \citenamefont {Olave-Rojas}, \citenamefont {{\'A}lvarez-Miranda},\ and\
  \citenamefont {Son}}]{kim2018chile}%
  \BibitemOpen
  \bibfield  {author} {\bibinfo {author} {\bibfnamefont {H.}~\bibnamefont
  {Kim}}, \bibinfo {author} {\bibfnamefont {D.}~\bibnamefont {Olave-Rojas}},
  \bibinfo {author} {\bibfnamefont {E.}~\bibnamefont {{\'A}lvarez-Miranda}},\
  and\ \bibinfo {author} {\bibfnamefont {S.-W.}\ \bibnamefont {Son}},\
  }\bibfield  {title} {\bibinfo {title} {In-depth data on the network structure
  and hourly activity of the {C}entral {C}hilean power grid},\ }\href
  {https://doi.org/10.1038/sdata.2018.209} {\bibfield  {journal} {\bibinfo
  {journal} {Sci. Data}\ }\textbf {\bibinfo {volume} {5}},\ \bibinfo {pages}
  {180209} (\bibinfo {year} {2018})}\BibitemShut {NoStop}%
\bibitem [{\citenamefont {de~Leeuw}\ and\ \citenamefont
  {Mair}(2009)}]{deLeeuwMair2009}%
  \BibitemOpen
  \bibfield  {author} {\bibinfo {author} {\bibfnamefont {J.}~\bibnamefont
  {de~Leeuw}}\ and\ \bibinfo {author} {\bibfnamefont {P.}~\bibnamefont
  {Mair}},\ }\bibfield  {title} {\bibinfo {title} {Multidimensional scaling
  using majorization: {SMACOF} in {R}},\ }\href
  {https://doi.org/10.18637/jss.v031.i03} {\bibfield  {journal} {\bibinfo
  {journal} {J. Stat. Softw.}\ }\textbf {\bibinfo {volume} {31}},\ \bibinfo
  {pages} {1} (\bibinfo {year} {2009})}\BibitemShut {NoStop}%
\bibitem [{\citenamefont {Borg}\ and\ \citenamefont
  {Groenen}(2005)}]{borg2005modern}%
  \BibitemOpen
  \bibfield  {author} {\bibinfo {author} {\bibfnamefont {I.}~\bibnamefont
  {Borg}}\ and\ \bibinfo {author} {\bibfnamefont {P.~J.~F.}\ \bibnamefont
  {Groenen}},\ }\href {https://doi.org/10.1007/0-387-28981-X} {\emph {\bibinfo
  {title} {Modern Multidimensional Scaling: Theory and Applications}}},\
  \bibinfo {edition} {2nd}\ ed.,\ Springer Series in Statistics\ (\bibinfo
  {publisher} {Springer},\ \bibinfo {address} {New York},\ \bibinfo {year}
  {2005})\BibitemShut {NoStop}%
\bibitem [{\citenamefont {Byrd}\ \emph {et~al.}(1995)\citenamefont {Byrd},
  \citenamefont {Lu}, \citenamefont {Nocedal},\ and\ \citenamefont
  {Zhu}}]{byrd1995limited}%
  \BibitemOpen
  \bibfield  {author} {\bibinfo {author} {\bibfnamefont {R.~H.}\ \bibnamefont
  {Byrd}}, \bibinfo {author} {\bibfnamefont {P.}~\bibnamefont {Lu}}, \bibinfo
  {author} {\bibfnamefont {J.}~\bibnamefont {Nocedal}},\ and\ \bibinfo {author}
  {\bibfnamefont {C.}~\bibnamefont {Zhu}},\ }\bibfield  {title} {\bibinfo
  {title} {A limited memory algorithm for bound constrained optimization},\
  }\href {https://doi.org/10.1137/0916069} {\bibfield  {journal} {\bibinfo
  {journal} {SIAM J. Sci. Comput.}\ }\textbf {\bibinfo {volume} {16}},\
  \bibinfo {pages} {1190} (\bibinfo {year} {1995})}\BibitemShut {NoStop}%
\bibitem [{\citenamefont {Zhu}\ \emph {et~al.}(1997)\citenamefont {Zhu},
  \citenamefont {Byrd}, \citenamefont {Lu},\ and\ \citenamefont
  {Nocedal}}]{zhu1997algorithm}%
  \BibitemOpen
  \bibfield  {author} {\bibinfo {author} {\bibfnamefont {C.}~\bibnamefont
  {Zhu}}, \bibinfo {author} {\bibfnamefont {R.~H.}\ \bibnamefont {Byrd}},
  \bibinfo {author} {\bibfnamefont {P.}~\bibnamefont {Lu}},\ and\ \bibinfo
  {author} {\bibfnamefont {J.}~\bibnamefont {Nocedal}},\ }\bibfield  {title}
  {\bibinfo {title} {Algorithm 778: {L-BFGS-B}: Fortran subroutines for
  large-scale bound-constrained optimization},\ }\href
  {https://doi.org/10.1145/279232.279236} {\bibfield  {journal} {\bibinfo
  {journal} {ACM Trans. Math. Softw.}\ }\textbf {\bibinfo {volume} {23}},\
  \bibinfo {pages} {550} (\bibinfo {year} {1997})}\BibitemShut {NoStop}%
\bibitem [{\citenamefont {Liu}\ and\ \citenamefont
  {Nocedal}(1989)}]{liu1989limited}%
  \BibitemOpen
  \bibfield  {author} {\bibinfo {author} {\bibfnamefont {D.~C.}\ \bibnamefont
  {Liu}}\ and\ \bibinfo {author} {\bibfnamefont {J.}~\bibnamefont {Nocedal}},\
  }\bibfield  {title} {\bibinfo {title} {On the limited memory {BFGS} method
  for large scale optimization},\ }\href {https://doi.org/10.1007/BF01589116}
  {\bibfield  {journal} {\bibinfo  {journal} {Math. Program.}\ }\textbf
  {\bibinfo {volume} {45}},\ \bibinfo {pages} {503} (\bibinfo {year}
  {1989})}\BibitemShut {NoStop}%
\bibitem [{\citenamefont {Morales}\ and\ \citenamefont
  {Nocedal}(2011)}]{MoralesNocedal2011}%
  \BibitemOpen
  \bibfield  {author} {\bibinfo {author} {\bibfnamefont {J.~L.}\ \bibnamefont
  {Morales}}\ and\ \bibinfo {author} {\bibfnamefont {J.}~\bibnamefont
  {Nocedal}},\ }\bibfield  {title} {\bibinfo {title} {Remark on ``{A}lgorithm
  778: {L-BFGS-B}: Fortran subroutines for large-scale bound constrained
  optimization''},\ }\href {https://doi.org/10.1145/2049662.2049669} {\bibfield
   {journal} {\bibinfo  {journal} {ACM Trans. Math. Softw.}\ }\textbf {\bibinfo
  {volume} {38}},\ \bibinfo {pages} {7} (\bibinfo {year} {2011})}\BibitemShut
  {NoStop}%
\bibitem [{\citenamefont {Gim}\ and\ \citenamefont {Lee}()}]{GimLeeB}%
  \BibitemOpen
  \bibfield  {author} {\bibinfo {author} {\bibfnamefont {G.}~\bibnamefont
  {Gim}}\ and\ \bibinfo {author} {\bibfnamefont {S.~H.}\ \bibnamefont {Lee}},\
  }\href@noop {} {\bibinfo {title} {The stress landscape behind the
  reproducibility of network embeddings}},\ \Eprint
  {https://arxiv.org/abs/2612.14982} {arXiv:2612.14982} \BibitemShut {NoStop}%
\bibitem [{\citenamefont {Batagelj}\ and\ \citenamefont
  {Mrvar}(2000)}]{batagelj2000some}%
  \BibitemOpen
  \bibfield  {author} {\bibinfo {author} {\bibfnamefont {V.}~\bibnamefont
  {Batagelj}}\ and\ \bibinfo {author} {\bibfnamefont {A.}~\bibnamefont
  {Mrvar}},\ }\bibfield  {title} {\bibinfo {title} {Some analyses of
  {Erd\H{o}s} collaboration graph},\ }\href
  {https://doi.org/10.1016/S0378-8733(00)00023-X} {\bibfield  {journal}
  {\bibinfo  {journal} {Soc. Networks}\ }\textbf {\bibinfo {volume} {22}},\
  \bibinfo {pages} {173} (\bibinfo {year} {2000})}\BibitemShut {NoStop}%
\bibitem [{\citenamefont {Rossi}\ and\ \citenamefont {Ahmed}(2015)}]{nr}%
  \BibitemOpen
  \bibfield  {author} {\bibinfo {author} {\bibfnamefont {R.}~\bibnamefont
  {Rossi}}\ and\ \bibinfo {author} {\bibfnamefont {N.}~\bibnamefont {Ahmed}},\
  }\bibfield  {title} {\bibinfo {title} {The network data repository with
  interactive graph analytics and visualization},\ }in\ \href
  {https://doi.org/10.1609/aaai.v29i1.9277} {\emph {\bibinfo {booktitle}
  {Proceedings of the Twenty-Ninth AAAI Conference on Artificial
  Intelligence}}}\ (\bibinfo  {publisher} {AAAI Press},\ \bibinfo {address}
  {Palo Alto, CA},\ \bibinfo {year} {2015})\ pp.\ \bibinfo {pages}
  {4292--4293}\BibitemShut {NoStop}%
\bibitem [{\citenamefont {Newman}(2006)}]{newman2006finding}%
  \BibitemOpen
  \bibfield  {author} {\bibinfo {author} {\bibfnamefont {M.~E.~J.}\
  \bibnamefont {Newman}},\ }\bibfield  {title} {\bibinfo {title} {Finding
  community structure in networks using the eigenvectors of matrices},\ }\href
  {https://doi.org/10.1103/PhysRevE.74.036104} {\bibfield  {journal} {\bibinfo
  {journal} {Phys. Rev. E}\ }\textbf {\bibinfo {volume} {74}},\ \bibinfo
  {pages} {036104} (\bibinfo {year} {2006})}\BibitemShut {NoStop}%
\bibitem [{\citenamefont {Rozemberczki}\ \emph {et~al.}(2019)\citenamefont
  {Rozemberczki}, \citenamefont {Davies}, \citenamefont {Sarkar},\ and\
  \citenamefont {Sutton}}]{rozemberczki2019gemsec}%
  \BibitemOpen
  \bibfield  {author} {\bibinfo {author} {\bibfnamefont {B.}~\bibnamefont
  {Rozemberczki}}, \bibinfo {author} {\bibfnamefont {R.}~\bibnamefont
  {Davies}}, \bibinfo {author} {\bibfnamefont {R.}~\bibnamefont {Sarkar}},\
  and\ \bibinfo {author} {\bibfnamefont {C.}~\bibnamefont {Sutton}},\
  }\bibfield  {title} {\bibinfo {title} {{GEMSEC}: Graph embedding with self
  clustering},\ }in\ \href {https://doi.org/10.1145/3341161.3342890} {\emph
  {\bibinfo {booktitle} {Proceedings of the 2019 IEEE/ACM International
  Conference on Advances in Social Networks Analysis and Mining}}},\ \bibinfo
  {series and number} {ASONAM '19}\ (\bibinfo  {publisher} {Association for
  Computing Machinery},\ \bibinfo {address} {New York, NY, USA},\ \bibinfo
  {year} {2019})\ pp.\ \bibinfo {pages} {65--72}\BibitemShut {NoStop}%
\bibitem [{soc()}]{soc-hamsterster}%
  \BibitemOpen
  \href@noop {} {\bibinfo {title} {Hamsterster social network}},\ \bibinfo
  {note} {{Network Data Repository},
  \url{https://networkrepository.com/soc-hamsterster.php} (accessed 21 November
  2026)}\BibitemShut {NoStop}%
\bibitem [{\citenamefont {Massa}\ \emph {et~al.}(2009)\citenamefont {Massa},
  \citenamefont {Salvetti},\ and\ \citenamefont {Tomasoni}}]{massa2009bowling}%
  \BibitemOpen
  \bibfield  {author} {\bibinfo {author} {\bibfnamefont {P.}~\bibnamefont
  {Massa}}, \bibinfo {author} {\bibfnamefont {M.}~\bibnamefont {Salvetti}},\
  and\ \bibinfo {author} {\bibfnamefont {D.}~\bibnamefont {Tomasoni}},\
  }\bibfield  {title} {\bibinfo {title} {Bowling alone and trust decline in
  social network sites},\ }in\ \href {https://doi.org/10.1109/DASC.2009.130}
  {\emph {\bibinfo {booktitle} {Proceedings of the 2009 Eighth IEEE
  International Conference on Dependable, Autonomic and Secure Computing}}},\
  \bibinfo {series and number} {DASC '09}\ (\bibinfo  {publisher} {IEEE
  Computer Society},\ \bibinfo {address} {USA},\ \bibinfo {year} {2009})\ pp.\
  \bibinfo {pages} {658--663}\BibitemShut {NoStop}%
\bibitem [{\citenamefont {Opsahl}(2011)}]{opsahl2011anchorage}%
  \BibitemOpen
  \bibfield  {author} {\bibinfo {author} {\bibfnamefont {T.}~\bibnamefont
  {Opsahl}},\ }\href@noop {} {\bibinfo {title} {Why {A}nchorage is not (that)
  important: Binary ties and sample selection}} (\bibinfo {year} {2011}),\
  \bibinfo {note} {available:
  \href{https://toreopsahl.com/2011/08/12/why-anchorage-is-not-that-important-binary-ties-and-sample-selection/}{toreopsahl.com/2011/08/12/why-anchorage-is-not-that-important-binary-ties-and-sample-selection/}}\BibitemShut
  {NoStop}%
\bibitem [{\citenamefont {Cho}\ \emph {et~al.}(2014)\citenamefont {Cho},
  \citenamefont {Shin}, \citenamefont {Hwang}, \citenamefont {Kim},
  \citenamefont {Shim}, \citenamefont {Kim}, \citenamefont {Kim},\ and\
  \citenamefont {Lee}}]{cho2014wormnet}%
  \BibitemOpen
  \bibfield  {author} {\bibinfo {author} {\bibfnamefont {A.}~\bibnamefont
  {Cho}}, \bibinfo {author} {\bibfnamefont {J.}~\bibnamefont {Shin}}, \bibinfo
  {author} {\bibfnamefont {S.}~\bibnamefont {Hwang}}, \bibinfo {author}
  {\bibfnamefont {C.}~\bibnamefont {Kim}}, \bibinfo {author} {\bibfnamefont
  {H.}~\bibnamefont {Shim}}, \bibinfo {author} {\bibfnamefont {H.}~\bibnamefont
  {Kim}}, \bibinfo {author} {\bibfnamefont {H.}~\bibnamefont {Kim}},\ and\
  \bibinfo {author} {\bibfnamefont {I.}~\bibnamefont {Lee}},\ }\bibfield
  {title} {\bibinfo {title} {{WormNet} v3: a network-assisted
  hypothesis-generating server for {C}aenorhabditis elegans},\ }\href
  {https://doi.org/10.1093/nar/gku367} {\bibfield  {journal} {\bibinfo
  {journal} {Nucleic Acids Res.}\ }\textbf {\bibinfo {volume} {42}},\ \bibinfo
  {pages} {W76} (\bibinfo {year} {2014})}\BibitemShut {NoStop}%
\bibitem [{\citenamefont {Bock}\ \emph {et~al.}(2011)\citenamefont {Bock},
  \citenamefont {Lee}, \citenamefont {Kerlin}, \citenamefont {Andermann},
  \citenamefont {Hood}, \citenamefont {Wetzel}, \citenamefont {Yurgenson},
  \citenamefont {Soucy}, \citenamefont {Kim},\ and\ \citenamefont
  {Reid}}]{bock2011network}%
  \BibitemOpen
  \bibfield  {author} {\bibinfo {author} {\bibfnamefont {D.~D.}\ \bibnamefont
  {Bock}}, \bibinfo {author} {\bibfnamefont {W.-C.~A.}\ \bibnamefont {Lee}},
  \bibinfo {author} {\bibfnamefont {A.~M.}\ \bibnamefont {Kerlin}}, \bibinfo
  {author} {\bibfnamefont {M.~L.}\ \bibnamefont {Andermann}}, \bibinfo {author}
  {\bibfnamefont {G.}~\bibnamefont {Hood}}, \bibinfo {author} {\bibfnamefont
  {A.~W.}\ \bibnamefont {Wetzel}}, \bibinfo {author} {\bibfnamefont
  {S.}~\bibnamefont {Yurgenson}}, \bibinfo {author} {\bibfnamefont {E.~R.}\
  \bibnamefont {Soucy}}, \bibinfo {author} {\bibfnamefont {H.~S.}\ \bibnamefont
  {Kim}},\ and\ \bibinfo {author} {\bibfnamefont {R.~C.}\ \bibnamefont
  {Reid}},\ }\bibfield  {title} {\bibinfo {title} {Network anatomy and in vivo
  physiology of visual cortical neurons},\ }\href
  {https://doi.org/10.1038/nature09802} {\bibfield  {journal} {\bibinfo
  {journal} {Nature}\ }\textbf {\bibinfo {volume} {471}},\ \bibinfo {pages}
  {177} (\bibinfo {year} {2011})}\BibitemShut {NoStop}%
\bibitem [{\citenamefont {Kasthuri}\ \emph {et~al.}(2015)\citenamefont
  {Kasthuri}, \citenamefont {Hayworth}, \citenamefont {Berger}, \citenamefont
  {Schalek}, \citenamefont {Conchello}, \citenamefont {Knowles-Barley},
  \citenamefont {Lee}, \citenamefont {V{\'a}zquez-Reina}, \citenamefont
  {Kaynig}, \citenamefont {Jones}, \citenamefont {Roberts}, \citenamefont
  {Morgan}, \citenamefont {Tapia}, \citenamefont {Seung}, \citenamefont
  {Roncal}, \citenamefont {Vogelstein}, \citenamefont {Burns}, \citenamefont
  {Sussman}, \citenamefont {Priebe}, \citenamefont {Pfister},\ and\
  \citenamefont {Lichtman}}]{kasthuri2015saturated}%
  \BibitemOpen
  \bibfield  {author} {\bibinfo {author} {\bibfnamefont {N.}~\bibnamefont
  {Kasthuri}}, \bibinfo {author} {\bibfnamefont {K.~J.}\ \bibnamefont
  {Hayworth}}, \bibinfo {author} {\bibfnamefont {D.~R.}\ \bibnamefont
  {Berger}}, \bibinfo {author} {\bibfnamefont {R.~L.}\ \bibnamefont {Schalek}},
  \bibinfo {author} {\bibfnamefont {J.~A.}\ \bibnamefont {Conchello}}, \bibinfo
  {author} {\bibfnamefont {S.}~\bibnamefont {Knowles-Barley}}, \bibinfo
  {author} {\bibfnamefont {D.}~\bibnamefont {Lee}}, \bibinfo {author}
  {\bibfnamefont {A.}~\bibnamefont {V{\'a}zquez-Reina}}, \bibinfo {author}
  {\bibfnamefont {V.}~\bibnamefont {Kaynig}}, \bibinfo {author} {\bibfnamefont
  {T.~R.}\ \bibnamefont {Jones}}, \bibinfo {author} {\bibfnamefont
  {M.}~\bibnamefont {Roberts}}, \bibinfo {author} {\bibfnamefont {J.~L.}\
  \bibnamefont {Morgan}}, \bibinfo {author} {\bibfnamefont {J.~C.}\
  \bibnamefont {Tapia}}, \bibinfo {author} {\bibfnamefont {H.~S.}\ \bibnamefont
  {Seung}}, \bibinfo {author} {\bibfnamefont {W.~G.}\ \bibnamefont {Roncal}},
  \bibinfo {author} {\bibfnamefont {J.~T.}\ \bibnamefont {Vogelstein}},
  \bibinfo {author} {\bibfnamefont {R.}~\bibnamefont {Burns}}, \bibinfo
  {author} {\bibfnamefont {D.~L.}\ \bibnamefont {Sussman}}, \bibinfo {author}
  {\bibfnamefont {C.~E.}\ \bibnamefont {Priebe}}, \bibinfo {author}
  {\bibfnamefont {H.}~\bibnamefont {Pfister}},\ and\ \bibinfo {author}
  {\bibfnamefont {J.~W.}\ \bibnamefont {Lichtman}},\ }\bibfield  {title}
  {\bibinfo {title} {Saturated reconstruction of a volume of neocortex},\
  }\href {https://doi.org/10.1016/j.cell.2015.06.054} {\bibfield  {journal}
  {\bibinfo  {journal} {Cell}\ }\textbf {\bibinfo {volume} {162}},\ \bibinfo
  {pages} {648} (\bibinfo {year} {2015})}\BibitemShut {NoStop}%
\bibitem [{\citenamefont {Takemura}\ \emph {et~al.}(2013)\citenamefont
  {Takemura}, \citenamefont {Bharioke}, \citenamefont {Lu}, \citenamefont
  {Nern}, \citenamefont {Vitaladevuni}, \citenamefont {Rivlin}, \citenamefont
  {Katz}, \citenamefont {Olbris}, \citenamefont {Plaza}, \citenamefont
  {Winston}, \citenamefont {Zhao}, \citenamefont {Horne}, \citenamefont
  {Fetter}, \citenamefont {Takemura}, \citenamefont {Blazek}, \citenamefont
  {Chang}, \citenamefont {Ogundeyi}, \citenamefont {Saunders}, \citenamefont
  {Shapiro}, \citenamefont {Sigmund}, \citenamefont {Rubin}, \citenamefont
  {Scheffer}, \citenamefont {Meinertzhagen},\ and\ \citenamefont
  {Chklovskii}}]{takemura2013visual}%
  \BibitemOpen
  \bibfield  {author} {\bibinfo {author} {\bibfnamefont {S.-y.}\ \bibnamefont
  {Takemura}}, \bibinfo {author} {\bibfnamefont {A.}~\bibnamefont {Bharioke}},
  \bibinfo {author} {\bibfnamefont {Z.}~\bibnamefont {Lu}}, \bibinfo {author}
  {\bibfnamefont {A.}~\bibnamefont {Nern}}, \bibinfo {author} {\bibfnamefont
  {S.}~\bibnamefont {Vitaladevuni}}, \bibinfo {author} {\bibfnamefont {P.~K.}\
  \bibnamefont {Rivlin}}, \bibinfo {author} {\bibfnamefont {W.~T.}\
  \bibnamefont {Katz}}, \bibinfo {author} {\bibfnamefont {D.~J.}\ \bibnamefont
  {Olbris}}, \bibinfo {author} {\bibfnamefont {S.~M.}\ \bibnamefont {Plaza}},
  \bibinfo {author} {\bibfnamefont {P.}~\bibnamefont {Winston}}, \bibinfo
  {author} {\bibfnamefont {T.}~\bibnamefont {Zhao}}, \bibinfo {author}
  {\bibfnamefont {J.~A.}\ \bibnamefont {Horne}}, \bibinfo {author}
  {\bibfnamefont {R.~D.}\ \bibnamefont {Fetter}}, \bibinfo {author}
  {\bibfnamefont {S.}~\bibnamefont {Takemura}}, \bibinfo {author}
  {\bibfnamefont {K.}~\bibnamefont {Blazek}}, \bibinfo {author} {\bibfnamefont
  {L.-A.}\ \bibnamefont {Chang}}, \bibinfo {author} {\bibfnamefont
  {O.}~\bibnamefont {Ogundeyi}}, \bibinfo {author} {\bibfnamefont {M.~A.}\
  \bibnamefont {Saunders}}, \bibinfo {author} {\bibfnamefont {V.}~\bibnamefont
  {Shapiro}}, \bibinfo {author} {\bibfnamefont {C.}~\bibnamefont {Sigmund}},
  \bibinfo {author} {\bibfnamefont {G.~M.}\ \bibnamefont {Rubin}}, \bibinfo
  {author} {\bibfnamefont {L.~K.}\ \bibnamefont {Scheffer}}, \bibinfo {author}
  {\bibfnamefont {I.~A.}\ \bibnamefont {Meinertzhagen}},\ and\ \bibinfo
  {author} {\bibfnamefont {D.~B.}\ \bibnamefont {Chklovskii}},\ }\bibfield
  {title} {\bibinfo {title} {A visual motion detection circuit suggested by
  {D}rosophila connectomics},\ }\href {https://doi.org/10.1038/nature12450}
  {\bibfield  {journal} {\bibinfo  {journal} {Nature}\ }\textbf {\bibinfo
  {volume} {500}},\ \bibinfo {pages} {175} (\bibinfo {year}
  {2013})}\BibitemShut {NoStop}%
\bibitem [{\citenamefont {Borgwardt}\ \emph {et~al.}(2005)\citenamefont
  {Borgwardt}, \citenamefont {Ong}, \citenamefont {Sch{\"o}nauer},
  \citenamefont {Vishwanathan}, \citenamefont {Smola},\ and\ \citenamefont
  {Kriegel}}]{borgwardt2005protein}%
  \BibitemOpen
  \bibfield  {author} {\bibinfo {author} {\bibfnamefont {K.~M.}\ \bibnamefont
  {Borgwardt}}, \bibinfo {author} {\bibfnamefont {C.~S.}\ \bibnamefont {Ong}},
  \bibinfo {author} {\bibfnamefont {S.}~\bibnamefont {Sch{\"o}nauer}}, \bibinfo
  {author} {\bibfnamefont {S.~V.~N.}\ \bibnamefont {Vishwanathan}}, \bibinfo
  {author} {\bibfnamefont {A.~J.}\ \bibnamefont {Smola}},\ and\ \bibinfo
  {author} {\bibfnamefont {H.-P.}\ \bibnamefont {Kriegel}},\ }\bibfield
  {title} {\bibinfo {title} {Protein function prediction via graph kernels},\
  }\href {https://doi.org/10.1093/bioinformatics/bti1007} {\bibfield  {journal}
  {\bibinfo  {journal} {Bioinformatics}\ }\textbf {\bibinfo {volume} {21}},\
  \bibinfo {pages} {i47} (\bibinfo {year} {2005})}\BibitemShut {NoStop}%
\bibitem [{\citenamefont {Davis}\ and\ \citenamefont
  {Hu}(2011)}]{davis2011university}%
  \BibitemOpen
  \bibfield  {author} {\bibinfo {author} {\bibfnamefont {T.~A.}\ \bibnamefont
  {Davis}}\ and\ \bibinfo {author} {\bibfnamefont {Y.}~\bibnamefont {Hu}},\
  }\bibfield  {title} {\bibinfo {title} {The {U}niversity of {F}lorida sparse
  matrix collection},\ }\href {https://doi.org/10.1145/2049662.2049663}
  {\bibfield  {journal} {\bibinfo  {journal} {ACM Trans. Math. Softw.}\
  }\textbf {\bibinfo {volume} {38}},\ \bibinfo {pages} {1} (\bibinfo {year}
  {2011})}\BibitemShut {NoStop}%
\bibitem [{\citenamefont {Traud}\ \emph {et~al.}(2012)\citenamefont {Traud},
  \citenamefont {Mucha},\ and\ \citenamefont {Porter}}]{traud2012social}%
  \BibitemOpen
  \bibfield  {author} {\bibinfo {author} {\bibfnamefont {A.~L.}\ \bibnamefont
  {Traud}}, \bibinfo {author} {\bibfnamefont {P.~J.}\ \bibnamefont {Mucha}},\
  and\ \bibinfo {author} {\bibfnamefont {M.~A.}\ \bibnamefont {Porter}},\
  }\bibfield  {title} {\bibinfo {title} {Social structure of {F}acebook
  networks},\ }\href {https://doi.org/10.1016/j.physa.2011.12.021} {\bibfield
  {journal} {\bibinfo  {journal} {Physica A}\ }\textbf {\bibinfo {volume}
  {391}},\ \bibinfo {pages} {4165} (\bibinfo {year} {2012})}\BibitemShut
  {NoStop}%
\bibitem [{\citenamefont {Isella}\ \emph {et~al.}(2011)\citenamefont {Isella},
  \citenamefont {Stehl{\'e}}, \citenamefont {Barrat}, \citenamefont {Cattuto},
  \citenamefont {Pinton},\ and\ \citenamefont {Van~den
  Broeck}}]{isella2011what}%
  \BibitemOpen
  \bibfield  {author} {\bibinfo {author} {\bibfnamefont {L.}~\bibnamefont
  {Isella}}, \bibinfo {author} {\bibfnamefont {J.}~\bibnamefont {Stehl{\'e}}},
  \bibinfo {author} {\bibfnamefont {A.}~\bibnamefont {Barrat}}, \bibinfo
  {author} {\bibfnamefont {C.}~\bibnamefont {Cattuto}}, \bibinfo {author}
  {\bibfnamefont {J.-F.}\ \bibnamefont {Pinton}},\ and\ \bibinfo {author}
  {\bibfnamefont {W.}~\bibnamefont {Van~den Broeck}},\ }\bibfield  {title}
  {\bibinfo {title} {What's in a crowd? {A}nalysis of face-to-face behavioral
  networks},\ }\href {https://doi.org/10.1016/j.jtbi.2010.11.033} {\bibfield
  {journal} {\bibinfo  {journal} {J. Theor. Biol.}\ }\textbf {\bibinfo {volume}
  {271}},\ \bibinfo {pages} {166} (\bibinfo {year} {2011})}\BibitemShut
  {NoStop}%
\bibitem [{\citenamefont {Michalski}\ \emph {et~al.}(2011)\citenamefont
  {Michalski}, \citenamefont {Palus},\ and\ \citenamefont
  {Kazienko}}]{michalski2011matching}%
  \BibitemOpen
  \bibfield  {author} {\bibinfo {author} {\bibfnamefont {R.}~\bibnamefont
  {Michalski}}, \bibinfo {author} {\bibfnamefont {S.}~\bibnamefont {Palus}},\
  and\ \bibinfo {author} {\bibfnamefont {P.}~\bibnamefont {Kazienko}},\
  }\bibfield  {title} {\bibinfo {title} {Matching organizational structure and
  social network extracted from email communication},\ }in\ \href
  {https://doi.org/10.1007/978-3-642-21863-7_17} {\emph {\bibinfo {booktitle}
  {Business Information Systems (BIS 2011)}}},\ \bibinfo {series} {Lecture
  Notes in Business Information Processing}, Vol.~\bibinfo {volume} {87}\
  (\bibinfo  {publisher} {Springer},\ \bibinfo {address} {Berlin, Heidelberg},\
  \bibinfo {year} {2011})\ pp.\ \bibinfo {pages} {197--206}\BibitemShut
  {NoStop}%
\bibitem [{\citenamefont {Stehl{\'e}}\ \emph {et~al.}(2011)\citenamefont
  {Stehl{\'e}}, \citenamefont {Voirin}, \citenamefont {Barrat}, \citenamefont
  {Cattuto}, \citenamefont {Isella}, \citenamefont {Pinton}, \citenamefont
  {Quaggiotto}, \citenamefont {Van~den Broeck}, \citenamefont {R{\'e}gis},
  \citenamefont {Lina},\ and\ \citenamefont {Vanhems}}]{stehle2011high}%
  \BibitemOpen
  \bibfield  {author} {\bibinfo {author} {\bibfnamefont {J.}~\bibnamefont
  {Stehl{\'e}}}, \bibinfo {author} {\bibfnamefont {N.}~\bibnamefont {Voirin}},
  \bibinfo {author} {\bibfnamefont {A.}~\bibnamefont {Barrat}}, \bibinfo
  {author} {\bibfnamefont {C.}~\bibnamefont {Cattuto}}, \bibinfo {author}
  {\bibfnamefont {L.}~\bibnamefont {Isella}}, \bibinfo {author} {\bibfnamefont
  {J.-F.}\ \bibnamefont {Pinton}}, \bibinfo {author} {\bibfnamefont
  {M.}~\bibnamefont {Quaggiotto}}, \bibinfo {author} {\bibfnamefont
  {W.}~\bibnamefont {Van~den Broeck}}, \bibinfo {author} {\bibfnamefont
  {C.}~\bibnamefont {R{\'e}gis}}, \bibinfo {author} {\bibfnamefont
  {B.}~\bibnamefont {Lina}},\ and\ \bibinfo {author} {\bibfnamefont
  {P.}~\bibnamefont {Vanhems}},\ }\bibfield  {title} {\bibinfo {title}
  {High-resolution measurements of face-to-face contact patterns in a primary
  school},\ }\href {https://doi.org/10.1371/journal.pone.0023176} {\bibfield
  {journal} {\bibinfo  {journal} {PLoS ONE}\ }\textbf {\bibinfo {volume} {6}},\
  \bibinfo {pages} {e23176} (\bibinfo {year} {2011})}\BibitemShut {NoStop}%
\bibitem [{\citenamefont {Eagle}\ and\ \citenamefont
  {Pentland}(2006)}]{eagle2006reality}%
  \BibitemOpen
  \bibfield  {author} {\bibinfo {author} {\bibfnamefont {N.}~\bibnamefont
  {Eagle}}\ and\ \bibinfo {author} {\bibfnamefont {A.}~\bibnamefont
  {Pentland}},\ }\bibfield  {title} {\bibinfo {title} {Reality mining: sensing
  complex social systems},\ }\href {https://doi.org/10.1007/s00779-005-0046-3}
  {\bibfield  {journal} {\bibinfo  {journal} {Pers. Ubiquitous Comput.}\
  }\textbf {\bibinfo {volume} {10}},\ \bibinfo {pages} {255} (\bibinfo {year}
  {2006})}\BibitemShut {NoStop}%
\bibitem [{\citenamefont {Watts}\ and\ \citenamefont
  {Strogatz}(1998)}]{watts1998collective}%
  \BibitemOpen
  \bibfield  {author} {\bibinfo {author} {\bibfnamefont {D.~J.}\ \bibnamefont
  {Watts}}\ and\ \bibinfo {author} {\bibfnamefont {S.~H.}\ \bibnamefont
  {Strogatz}},\ }\bibfield  {title} {\bibinfo {title} {Collective dynamics of
  `small-world' networks},\ }\href {https://doi.org/10.1038/30918} {\bibfield
  {journal} {\bibinfo  {journal} {Nature}\ }\textbf {\bibinfo {volume} {393}},\
  \bibinfo {pages} {440} (\bibinfo {year} {1998})}\BibitemShut {NoStop}%
\bibitem [{\citenamefont {Leskovec}\ \emph {et~al.}(2010)\citenamefont
  {Leskovec}, \citenamefont {Huttenlocher},\ and\ \citenamefont
  {Kleinberg}}]{leskovec2010signed}%
  \BibitemOpen
  \bibfield  {author} {\bibinfo {author} {\bibfnamefont {J.}~\bibnamefont
  {Leskovec}}, \bibinfo {author} {\bibfnamefont {D.}~\bibnamefont
  {Huttenlocher}},\ and\ \bibinfo {author} {\bibfnamefont {J.}~\bibnamefont
  {Kleinberg}},\ }\bibfield  {title} {\bibinfo {title} {Signed networks in
  social media},\ }in\ \href {https://doi.org/10.1145/1753326.1753532} {\emph
  {\bibinfo {booktitle} {Proceedings of the SIGCHI Conference on Human Factors
  in Computing Systems (CHI '10)}}}\ (\bibinfo  {publisher} {ACM},\ \bibinfo
  {address} {New York},\ \bibinfo {year} {2010})\ pp.\ \bibinfo {pages}
  {1361--1370}\BibitemShut {NoStop}%
\bibitem [{\citenamefont {Adamic}\ and\ \citenamefont
  {Glance}(2005)}]{adamic2005political}%
  \BibitemOpen
  \bibfield  {author} {\bibinfo {author} {\bibfnamefont {L.~A.}\ \bibnamefont
  {Adamic}}\ and\ \bibinfo {author} {\bibfnamefont {N.}~\bibnamefont
  {Glance}},\ }\bibfield  {title} {\bibinfo {title} {The political blogosphere
  and the 2004 {U.S.} election: divided they blog},\ }in\ \href
  {https://doi.org/10.1145/1134271.1134277} {\emph {\bibinfo {booktitle}
  {Proceedings of the 3rd International Workshop on Link Discovery (LinkKDD
  '05)}}}\ (\bibinfo  {publisher} {ACM},\ \bibinfo {address} {New York},\
  \bibinfo {year} {2005})\ pp.\ \bibinfo {pages} {36--43}\BibitemShut {NoStop}%
\bibitem [{\citenamefont {Opsahl}\ \emph {et~al.}(2010)\citenamefont {Opsahl},
  \citenamefont {Agneessens},\ and\ \citenamefont {Skvoretz}}]{opsahl2010node}%
  \BibitemOpen
  \bibfield  {author} {\bibinfo {author} {\bibfnamefont {T.}~\bibnamefont
  {Opsahl}}, \bibinfo {author} {\bibfnamefont {F.}~\bibnamefont {Agneessens}},\
  and\ \bibinfo {author} {\bibfnamefont {J.}~\bibnamefont {Skvoretz}},\
  }\bibfield  {title} {\bibinfo {title} {Node centrality in weighted networks:
  Generalizing degree and shortest paths},\ }\href
  {https://doi.org/10.1016/j.socnet.2010.03.006} {\bibfield  {journal}
  {\bibinfo  {journal} {Social Networks}\ }\textbf {\bibinfo {volume} {32}},\
  \bibinfo {pages} {245} (\bibinfo {year} {2010})}\BibitemShut {NoStop}%
\bibitem [{\citenamefont {Maslov}\ and\ \citenamefont
  {Sneppen}(2002)}]{MaslovSneppen2002}%
  \BibitemOpen
  \bibfield  {author} {\bibinfo {author} {\bibfnamefont {S.}~\bibnamefont
  {Maslov}}\ and\ \bibinfo {author} {\bibfnamefont {K.}~\bibnamefont
  {Sneppen}},\ }\bibfield  {title} {\bibinfo {title} {Specificity and stability
  in topology of protein networks},\ }\href@noop {} {\bibfield  {journal}
  {\bibinfo  {journal} {Science}\ }\textbf {\bibinfo {volume} {296}},\ \bibinfo
  {pages} {910} (\bibinfo {year} {2002})}\BibitemShut {NoStop}%
\bibitem [{\citenamefont {Hagberg}\ \emph {et~al.}(2008)\citenamefont
  {Hagberg}, \citenamefont {Schult},\ and\ \citenamefont
  {Swart}}]{Hagberg2008}%
  \BibitemOpen
  \bibfield  {author} {\bibinfo {author} {\bibfnamefont {A.~A.}\ \bibnamefont
  {Hagberg}}, \bibinfo {author} {\bibfnamefont {D.~A.}\ \bibnamefont
  {Schult}},\ and\ \bibinfo {author} {\bibfnamefont {P.~J.}\ \bibnamefont
  {Swart}},\ }\bibfield  {title} {\bibinfo {title} {Exploring network
  structure, dynamics, and function using {NetworkX}},\ }in\ \href@noop {}
  {\emph {\bibinfo {booktitle} {Proceedings of the 7th Python in Science
  Conference (SciPy2008)}}},\ \bibinfo {editor} {edited by\ \bibinfo {editor}
  {\bibfnamefont {G.}~\bibnamefont {Varoquaux}}, \bibinfo {editor}
  {\bibfnamefont {T.}~\bibnamefont {Vaught}},\ and\ \bibinfo {editor}
  {\bibfnamefont {J.}~\bibnamefont {Millman}}}\ (\bibinfo {address} {Pasadena,
  CA},\ \bibinfo {year} {2008})\ pp.\ \bibinfo {pages} {11--15}\BibitemShut
  {NoStop}%
\bibitem [{\citenamefont {Kirkpatrick}\ \emph {et~al.}(1983)\citenamefont
  {Kirkpatrick}, \citenamefont {Gelatt},\ and\ \citenamefont
  {Vecchi}}]{Kirkpatrick1983}%
  \BibitemOpen
  \bibfield  {author} {\bibinfo {author} {\bibfnamefont {S.}~\bibnamefont
  {Kirkpatrick}}, \bibinfo {author} {\bibfnamefont {C.~D.}\ \bibnamefont
  {Gelatt}, \bibfnamefont {Jr.}},\ and\ \bibinfo {author} {\bibfnamefont
  {M.~P.}\ \bibnamefont {Vecchi}},\ }\bibfield  {title} {\bibinfo {title}
  {Optimization by simulated annealing},\ }\href@noop {} {\bibfield  {journal}
  {\bibinfo  {journal} {Science}\ }\textbf {\bibinfo {volume} {220}},\ \bibinfo
  {pages} {671} (\bibinfo {year} {1983})}\BibitemShut {NoStop}%
\bibitem [{\citenamefont {Peixoto}(2014)}]{Peixoto2014}%
  \BibitemOpen
  \bibfield  {author} {\bibinfo {author} {\bibfnamefont {T.~P.}\ \bibnamefont
  {Peixoto}},\ }\bibfield  {title} {\bibinfo {title} {Hierarchical block
  structures and high-resolution model selection in large networks},\ }\href
  {https://doi.org/10.1103/PhysRevX.4.011047} {\bibfield  {journal} {\bibinfo
  {journal} {Phys. Rev. X}\ }\textbf {\bibinfo {volume} {4}},\ \bibinfo {pages}
  {011047} (\bibinfo {year} {2014})}\BibitemShut {NoStop}%
\bibitem [{\citenamefont {Karrer}\ and\ \citenamefont
  {Newman}(2011)}]{Karrer2011}%
  \BibitemOpen
  \bibfield  {author} {\bibinfo {author} {\bibfnamefont {B.}~\bibnamefont
  {Karrer}}\ and\ \bibinfo {author} {\bibfnamefont {M.~E.~J.}\ \bibnamefont
  {Newman}},\ }\bibfield  {title} {\bibinfo {title} {Stochastic blockmodels and
  community structure in networks},\ }\href
  {https://doi.org/10.1103/PhysRevE.83.016107} {\bibfield  {journal} {\bibinfo
  {journal} {Phys. Rev. E}\ }\textbf {\bibinfo {volume} {83}},\ \bibinfo
  {pages} {016107} (\bibinfo {year} {2011})}\BibitemShut {NoStop}%
\bibitem [{\citenamefont {Barab{\'a}si}\ and\ \citenamefont
  {Albert}(1999)}]{BarabasiAlbert1999}%
  \BibitemOpen
  \bibfield  {author} {\bibinfo {author} {\bibfnamefont {A.-L.}\ \bibnamefont
  {Barab{\'a}si}}\ and\ \bibinfo {author} {\bibfnamefont {R.}~\bibnamefont
  {Albert}},\ }\bibfield  {title} {\bibinfo {title} {Emergence of scaling in
  random networks},\ }\href@noop {} {\bibfield  {journal} {\bibinfo  {journal}
  {Science}\ }\textbf {\bibinfo {volume} {286}},\ \bibinfo {pages} {509}
  (\bibinfo {year} {1999})}\BibitemShut {NoStop}%
\bibitem [{\citenamefont {Holme}\ and\ \citenamefont
  {Kim}(2002)}]{HolmeKim2002}%
  \BibitemOpen
  \bibfield  {author} {\bibinfo {author} {\bibfnamefont {P.}~\bibnamefont
  {Holme}}\ and\ \bibinfo {author} {\bibfnamefont {B.~J.}\ \bibnamefont
  {Kim}},\ }\bibfield  {title} {\bibinfo {title} {Growing scale-free networks
  with tunable clustering},\ }\href@noop {} {\bibfield  {journal} {\bibinfo
  {journal} {Phys. Rev. E}\ }\textbf {\bibinfo {volume} {65}},\ \bibinfo
  {pages} {026107} (\bibinfo {year} {2002})}\BibitemShut {NoStop}%
\bibitem [{\citenamefont {Holland}\ \emph {et~al.}(1983)\citenamefont
  {Holland}, \citenamefont {Laskey},\ and\ \citenamefont
  {Leinhardt}}]{Holland1983}%
  \BibitemOpen
  \bibfield  {author} {\bibinfo {author} {\bibfnamefont {P.~W.}\ \bibnamefont
  {Holland}}, \bibinfo {author} {\bibfnamefont {K.~B.}\ \bibnamefont
  {Laskey}},\ and\ \bibinfo {author} {\bibfnamefont {S.}~\bibnamefont
  {Leinhardt}},\ }\bibfield  {title} {\bibinfo {title} {Stochastic blockmodels:
  First steps},\ }\href@noop {} {\bibfield  {journal} {\bibinfo  {journal}
  {Soc. Networks}\ }\textbf {\bibinfo {volume} {5}},\ \bibinfo {pages} {109}
  (\bibinfo {year} {1983})}\BibitemShut {NoStop}%
\bibitem [{\citenamefont {Dall}\ and\ \citenamefont
  {Christensen}(2002)}]{DallChristensen2002}%
  \BibitemOpen
  \bibfield  {author} {\bibinfo {author} {\bibfnamefont {J.}~\bibnamefont
  {Dall}}\ and\ \bibinfo {author} {\bibfnamefont {M.}~\bibnamefont
  {Christensen}},\ }\bibfield  {title} {\bibinfo {title} {Random geometric
  graphs},\ }\href@noop {} {\bibfield  {journal} {\bibinfo  {journal} {Phys.
  Rev. E}\ }\textbf {\bibinfo {volume} {66}},\ \bibinfo {pages} {016121}
  (\bibinfo {year} {2002})}\BibitemShut {NoStop}%
\bibitem [{\citenamefont {Kim}\ \emph {et~al.}(2015)\citenamefont {Kim},
  \citenamefont {Lee},\ and\ \citenamefont {Holme}}]{Kim2015}%
  \BibitemOpen
  \bibfield  {author} {\bibinfo {author} {\bibfnamefont {H.}~\bibnamefont
  {Kim}}, \bibinfo {author} {\bibfnamefont {S.~H.}\ \bibnamefont {Lee}},\ and\
  \bibinfo {author} {\bibfnamefont {P.}~\bibnamefont {Holme}},\ }\bibfield
  {title} {\bibinfo {title} {Community consistency determines the stability
  transition window of power-grid nodes},\ }\href
  {https://doi.org/10.1088/1367-2630/17/11/113005} {\bibfield  {journal}
  {\bibinfo  {journal} {New J. Phys.}\ }\textbf {\bibinfo {volume} {17}},\
  \bibinfo {pages} {113005} (\bibinfo {year} {2015})}\BibitemShut {NoStop}%
\bibitem [{\citenamefont {Kim}\ and\ \citenamefont {Lee}(2019)}]{Kim2019}%
  \BibitemOpen
  \bibfield  {author} {\bibinfo {author} {\bibfnamefont {H.}~\bibnamefont
  {Kim}}\ and\ \bibinfo {author} {\bibfnamefont {S.~H.}\ \bibnamefont {Lee}},\
  }\bibfield  {title} {\bibinfo {title} {Relational flexibility of network
  elements based on inconsistent community detection},\ }\href
  {https://doi.org/10.1103/PhysRevE.100.022311} {\bibfield  {journal} {\bibinfo
   {journal} {Phys. Rev. E}\ }\textbf {\bibinfo {volume} {100}},\ \bibinfo
  {pages} {022311} (\bibinfo {year} {2019})}\BibitemShut {NoStop}%
\bibitem [{\citenamefont {Lee}\ \emph {et~al.}(2021)\citenamefont {Lee},
  \citenamefont {Lee}, \citenamefont {Kim},\ and\ \citenamefont
  {Kim}}]{Lee2021}%
  \BibitemOpen
  \bibfield  {author} {\bibinfo {author} {\bibfnamefont {D.}~\bibnamefont
  {Lee}}, \bibinfo {author} {\bibfnamefont {S.~H.}\ \bibnamefont {Lee}},
  \bibinfo {author} {\bibfnamefont {B.~J.}\ \bibnamefont {Kim}},\ and\ \bibinfo
  {author} {\bibfnamefont {H.}~\bibnamefont {Kim}},\ }\bibfield  {title}
  {\bibinfo {title} {Consistency landscape of network communities},\ }\href
  {https://doi.org/10.1103/PhysRevE.103.052306} {\bibfield  {journal} {\bibinfo
   {journal} {Phys. Rev. E}\ }\textbf {\bibinfo {volume} {103}},\ \bibinfo
  {pages} {052306} (\bibinfo {year} {2021})}\BibitemShut {NoStop}%
\bibitem [{\citenamefont {Kamada}\ and\ \citenamefont
  {Kawai}(1989)}]{KamadaKawai1989}%
  \BibitemOpen
  \bibfield  {author} {\bibinfo {author} {\bibfnamefont {T.}~\bibnamefont
  {Kamada}}\ and\ \bibinfo {author} {\bibfnamefont {S.}~\bibnamefont {Kawai}},\
  }\bibfield  {title} {\bibinfo {title} {An algorithm for drawing general
  undirected graphs},\ }\href@noop {} {\bibfield  {journal} {\bibinfo
  {journal} {Inf. Process. Lett.}\ }\textbf {\bibinfo {volume} {31}},\ \bibinfo
  {pages} {7} (\bibinfo {year} {1989})}\BibitemShut {NoStop}%
\bibitem [{\citenamefont {Gim}\ and\ \citenamefont {Lee}(2026)}]{GimLeeCode}%
  \BibitemOpen
  \bibfield  {author} {\bibinfo {author} {\bibfnamefont {G.}~\bibnamefont
  {Gim}}\ and\ \bibinfo {author} {\bibfnamefont {S.~H.}\ \bibnamefont {Lee}},\
  }\href@noop {} {\bibinfo {title} {nei-embedding-inconsistency: Code and
  derived data for the network embedding inconsistency}},\ \bibinfo
  {howpublished} {\url{https://github.com/Gahyoun/nei-embedding-inconsistency}}
  (\bibinfo {year} {2026}),\ \bibinfo {note} {{GPL}-3.0 license}\BibitemShut
  {NoStop}%
\bibitem [{\citenamefont {Cover}\ and\ \citenamefont
  {Thomas}(2006)}]{CoverThomas2006}%
  \BibitemOpen
  \bibfield  {author} {\bibinfo {author} {\bibfnamefont {T.~M.}\ \bibnamefont
  {Cover}}\ and\ \bibinfo {author} {\bibfnamefont {J.~A.}\ \bibnamefont
  {Thomas}},\ }\href@noop {} {\emph {\bibinfo {title} {Elements of Information
  Theory}}},\ \bibinfo {edition} {2nd}\ ed.\ (\bibinfo  {publisher}
  {Wiley-Interscience},\ \bibinfo {address} {Hoboken, NJ},\ \bibinfo {year}
  {2006})\BibitemShut {NoStop}%
\bibitem [{\citenamefont {Virtanen}\ \emph {et~al.}(2020)\citenamefont
  {Virtanen} \emph {et~al.}}]{Virtanen2020}%
  \BibitemOpen
  \bibfield  {author} {\bibinfo {author} {\bibfnamefont {P.}~\bibnamefont
  {Virtanen}} \emph {et~al.},\ }\bibfield  {title} {\bibinfo {title} {{SciPy}
  1.0: Fundamental algorithms for scientific computing in {P}ython},\
  }\href@noop {} {\bibfield  {journal} {\bibinfo  {journal} {Nat. Methods}\
  }\textbf {\bibinfo {volume} {17}},\ \bibinfo {pages} {261} (\bibinfo {year}
  {2020})}\BibitemShut {NoStop}%
\bibitem [{\citenamefont {Pedregosa}\ \emph {et~al.}(2011)\citenamefont
  {Pedregosa} \emph {et~al.}}]{Pedregosa2011}%
  \BibitemOpen
  \bibfield  {author} {\bibinfo {author} {\bibfnamefont {F.}~\bibnamefont
  {Pedregosa}} \emph {et~al.},\ }\bibfield  {title} {\bibinfo {title}
  {Scikit-learn: Machine learning in {P}ython},\ }\href@noop {} {\bibfield
  {journal} {\bibinfo  {journal} {J. Mach. Learn. Res.}\ }\textbf {\bibinfo
  {volume} {12}},\ \bibinfo {pages} {2825} (\bibinfo {year}
  {2011})}\BibitemShut {NoStop}%
\bibitem [{\citenamefont {de~Leeuw}(1984)}]{deLeeuw1984}%
  \BibitemOpen
  \bibfield  {author} {\bibinfo {author} {\bibfnamefont {J.}~\bibnamefont
  {de~Leeuw}},\ }\bibfield  {title} {\bibinfo {title} {Differentiability of
  {K}ruskal's stress at a local minimum},\ }\href
  {https://doi.org/10.1007/BF02294209} {\bibfield  {journal} {\bibinfo
  {journal} {Psychometrika}\ }\textbf {\bibinfo {volume} {49}},\ \bibinfo
  {pages} {111} (\bibinfo {year} {1984})}\BibitemShut {NoStop}%
\bibitem [{\citenamefont {Chan}\ \emph {et~al.}(1983)\citenamefont {Chan},
  \citenamefont {Golub},\ and\ \citenamefont {LeVeque}}]{Chan1983}%
  \BibitemOpen
  \bibfield  {author} {\bibinfo {author} {\bibfnamefont {T.~F.}\ \bibnamefont
  {Chan}}, \bibinfo {author} {\bibfnamefont {G.~H.}\ \bibnamefont {Golub}},\
  and\ \bibinfo {author} {\bibfnamefont {R.~J.}\ \bibnamefont {LeVeque}},\
  }\bibfield  {title} {\bibinfo {title} {Algorithms for computing the sample
  variance: Analysis and recommendations},\ }\href
  {https://doi.org/10.1080/00031305.1983.10483115} {\bibfield  {journal}
  {\bibinfo  {journal} {Am. Stat.}\ }\textbf {\bibinfo {volume} {37}},\
  \bibinfo {pages} {242} (\bibinfo {year} {1983})}\BibitemShut {NoStop}%
\bibitem [{\citenamefont {Benjamini}\ and\ \citenamefont
  {Hochberg}(1995)}]{BenjaminiHochberg1995}%
  \BibitemOpen
  \bibfield  {author} {\bibinfo {author} {\bibfnamefont {Y.}~\bibnamefont
  {Benjamini}}\ and\ \bibinfo {author} {\bibfnamefont {Y.}~\bibnamefont
  {Hochberg}},\ }\bibfield  {title} {\bibinfo {title} {Controlling the false
  discovery rate: A practical and powerful approach to multiple testing},\
  }\href@noop {} {\bibfield  {journal} {\bibinfo  {journal} {J. R. Stat. Soc.
  B}\ }\textbf {\bibinfo {volume} {57}},\ \bibinfo {pages} {289} (\bibinfo
  {year} {1995})}\BibitemShut {NoStop}%
\bibitem [{\citenamefont {Molloy}\ and\ \citenamefont
  {Reed}(1995)}]{MolloyReed1995}%
  \BibitemOpen
  \bibfield  {author} {\bibinfo {author} {\bibfnamefont {M.}~\bibnamefont
  {Molloy}}\ and\ \bibinfo {author} {\bibfnamefont {B.}~\bibnamefont {Reed}},\
  }\bibfield  {title} {\bibinfo {title} {A critical point for random graphs
  with a given degree sequence},\ }\href@noop {} {\bibfield  {journal}
  {\bibinfo  {journal} {Random Struct. Algorithms}\ }\textbf {\bibinfo {volume}
  {6}},\ \bibinfo {pages} {161} (\bibinfo {year} {1995})}\BibitemShut {NoStop}%
\bibitem [{\citenamefont {Sch{\"o}nemann}(1966)}]{Schonemann1966}%
  \BibitemOpen
  \bibfield  {author} {\bibinfo {author} {\bibfnamefont {P.~H.}\ \bibnamefont
  {Sch{\"o}nemann}},\ }\bibfield  {title} {\bibinfo {title} {A generalized
  solution of the orthogonal {P}rocrustes problem},\ }\href@noop {} {\bibfield
  {journal} {\bibinfo  {journal} {Psychometrika}\ }\textbf {\bibinfo {volume}
  {31}},\ \bibinfo {pages} {1} (\bibinfo {year} {1966})}\BibitemShut {NoStop}%
\bibitem [{\citenamefont {Efron}\ and\ \citenamefont
  {Tibshirani}(1993)}]{EfronTibshirani1993}%
  \BibitemOpen
  \bibfield  {author} {\bibinfo {author} {\bibfnamefont {B.}~\bibnamefont
  {Efron}}\ and\ \bibinfo {author} {\bibfnamefont {R.~J.}\ \bibnamefont
  {Tibshirani}},\ }\href@noop {} {\emph {\bibinfo {title} {An Introduction to
  the Bootstrap}}}\ (\bibinfo  {publisher} {Chapman \& Hall},\ \bibinfo
  {address} {New York},\ \bibinfo {year} {1993})\BibitemShut {NoStop}%
\bibitem [{\citenamefont {Kruskal}(1964)}]{Kruskal1964}%
  \BibitemOpen
  \bibfield  {author} {\bibinfo {author} {\bibfnamefont {J.~B.}\ \bibnamefont
  {Kruskal}},\ }\bibfield  {title} {\bibinfo {title} {Multidimensional scaling
  by optimizing goodness of fit to a nonmetric hypothesis},\ }\href@noop {}
  {\bibfield  {journal} {\bibinfo  {journal} {Psychometrika}\ }\textbf
  {\bibinfo {volume} {29}},\ \bibinfo {pages} {1} (\bibinfo {year}
  {1964})}\BibitemShut {NoStop}%
\bibitem [{\citenamefont {Torgerson}(1952)}]{Torgerson1952}%
  \BibitemOpen
  \bibfield  {author} {\bibinfo {author} {\bibfnamefont {W.~S.}\ \bibnamefont
  {Torgerson}},\ }\bibfield  {title} {\bibinfo {title} {Multidimensional
  scaling: {I}. {T}heory and method},\ }\href@noop {} {\bibfield  {journal}
  {\bibinfo  {journal} {Psychometrika}\ }\textbf {\bibinfo {volume} {17}},\
  \bibinfo {pages} {401} (\bibinfo {year} {1952})}\BibitemShut {NoStop}%
\bibitem [{\citenamefont {Hemerik}\ and\ \citenamefont
  {Goeman}(2018)}]{Hemerik2018}%
  \BibitemOpen
  \bibfield  {author} {\bibinfo {author} {\bibfnamefont {J.}~\bibnamefont
  {Hemerik}}\ and\ \bibinfo {author} {\bibfnamefont {J.}~\bibnamefont
  {Goeman}},\ }\bibfield  {title} {\bibinfo {title} {Exact testing with random
  permutations},\ }\href {https://doi.org/10.1007/s11749-017-0571-1} {\bibfield
   {journal} {\bibinfo  {journal} {TEST}\ }\textbf {\bibinfo {volume} {27}},\
  \bibinfo {pages} {811} (\bibinfo {year} {2018})}\BibitemShut {NoStop}%
\bibitem [{Roa()}]{RoadDataNote}%
  \BibitemOpen
  \href@noop {} {}\bibinfo {note} {Reference~\cite{PhysRevLett.108.128701}
  analyzed 100 city networks, 20 in each region. Its data set contains a 21st
  African network, Kano, which that study did not use, as one of us (S.H.L.),
  also an author of Ref.~\cite{PhysRevLett.108.128701}, has checked; the reason
  for the omission is not on record. We include Kano here, which gives 101 city
  networks.}\BibitemShut {Stop}%
\end{thebibliography}%

\begin{table*}[!t]
\caption{Empirical networks analyzed in this study. $N$ and $E$ denote the number of nodes and edges in the giant connected component; Table~\ref{tab:ell} defines the edge-length codes. We estimate the empirical scores $\mathcal I_{\rm real}$ and $\mathcal S_{\rm real}$ from $M=500$ terminal configurations.  }
\label{tab:real-orig}
\centering
\scriptsize
\setlength{\tabcolsep}{3.5pt}
\renewcommand{\arraystretch}{0.79}
\begin{tabular}{@{}p{4.4cm}rrc rrr rrr rr@{}}
\hline\hline
Network & $N$ & $E$ & $\ell_{uv}$ & $\mathcal{I}_{\mathrm{real}}$ & $\langle\mathcal{I}\rangle_{\mathrm{deg}}$ & $\langle\mathcal{I}\rangle_{\mathrm{gnm}}$
& $\mathcal{S}_{\mathrm{real}}$ & $\langle\mathcal{S}\rangle_{\mathrm{deg}}$ & $\langle\mathcal{S}\rangle_{\mathrm{gnm}}$ & $\mathcal{C}_{\mathrm{deg}}$ & $\mathcal{C}_{\mathrm{gnm}}$ \\
\hline
\multicolumn{12}{@{}l}{\mksquare{cCollaboration}\ \textit{Collaboration networks~\cite{batagelj2000some,nr,newman2006finding}}} \\
\quad ca-sandi auths$^{b}$ & 81 & 119 & 1 & 0.0509 & 0.0592 & 0.0575 & 0.0192 & 0.0189 & 0.0148 & 0.793 & 0.817 \\
\quad ca-netscience & 352 & 707 & 1 & 0.0329 & 0.0891 & 0.102 & 0.570 & 0.0230 & 0.0183 & 0.206$^{*}$ & 0.179$^{*}$ \\
\quad ca-GrQc & 4057 & 13414$^{a}$ & 1 & 0.0929 & 0.123 & 0.144 & 0.0329 & 0.0153 & 0.0132 & 0.743$^{*}$ & 0.637$^{*}$ \\
\quad ca-Erdos992 & 5026 & 7455$^{a}$ & 1 & 0.0800 & 0.123 & 0.111 & 0.499 & 0.119 & 0.0188 & 0.544$^{*}$ & 0.602$^{*}$ \\
\hline
\multicolumn{12}{@{}l}{\mkpoly{cInfrastructure}{3}{0}\ \textit{Infrastructure networks~\cite{nr}}} \\
\quad inf-USAir97 & 332 & 2126 & $w$ & 0.0114 & 0.0491 & 0.0919 & 0.0656 & 0.0102 & 0.0194 & 0.184$^{*}$ & 0.0986$^{*}$ \\
\quad inf-euroroad & 1039 & 1305 & 1 & 0.0248 & 0.0772 & 0.0821 & 0.0525 & 0.0259 & 0.0377 & 0.305$^{*}$ & 0.287$^{*}$ \\
\hline
\multicolumn{12}{@{}l}{\mkdiamond{cSocial}\ \textit{Social networks}} \\
\quad fb-pages-food~\cite{rozemberczki2019gemsec}$^{b}$ & 620 & 2091 & 1 & 0.0617 & 0.100 & 0.134 & 0.0432 & 0.0260 & 0.0158 & 0.604$^{*}$ & 0.453$^{*}$ \\
\quad soc-hamsterster~\cite{soc-hamsterster} & 2000 & 16096$^{a}$ & 1 & 0.0744 & 0.126 & 0.161 & 0.0891 & 0.0151 & 0.00970 & 0.571$^{*}$ & 0.449$^{*}$ \\
\quad fb-pages-tvshow & 3892 & 17238$^{a}$ & 1 & 0.0802 & 0.124 & 0.152 & 0.367 & 0.0159 & 0.0113 & 0.599$^{*}$ & 0.489$^{*}$ \\
\quad soc-advogato~\cite{massa2009bowling} & 5054 & 39374 & 1 & 0.0860 & 0.113 & 0.161 & 0.0223 & 0.0313 & 0.00895 & 0.754$^{*}$ & 0.529$^{*}$ \\
\quad fb-pages-politician~\cite{rozemberczki2019gemsec} & 5908 & 41705$^{a}$ & 1 & 0.0800 & 0.127 & 0.163 & 0.153 & 0.0141 & 0.00882 & 0.601$^{*}$ & 0.470$^{*}$ \\
\quad fb-pages-government~\cite{rozemberczki2019gemsec} & 7057 & 89429 & 1 & 0.0643 & 0.128 & 0.167 & 0.0182 & 0.0182 & 0.00715 & 0.497$^{*}$ & 0.380$^{*}$ \\
\quad soc-wiki-elec & 7066 & 100726$^{a}$ & 1 & 0.0785 & 0.101 & 0.171 & 0.0335 & 0.0310 & 0.00659 & 0.768$^{*}$ & 0.455$^{*}$ \\
\hline
\multicolumn{12}{@{}l}{\mkplus{cPower}\ \textit{Technological power grids~\cite{kim2018chile}}} \\
\quad Chilean grid (reduced) & 218 & 527 & 1 & 0.0530 & 0.0955 & 0.107 & 0.0539 & 0.0294 & 0.0174 & 0.547$^{*}$ & 0.487$^{*}$ \\
\quad Chilean grid (no tap) & 280 & 358 & $d_{\rm line}$ & 0.0122 & 0.0460 & 0.0450 & 0.0455 & 0.0914 & 0.0999 & 0.250$^{*}$ & 0.255$^{*}$ \\
\quad Chilean grid (with tap) & 304 & 384 & $d_{\rm line}$ & 0.0117 & 0.0463 & 0.0440 & 0.0321 & 0.108 & 0.119 & 0.238$^{*}$ & 0.251$^{*}$ \\
\hline
\multicolumn{12}{@{}l}{\mkpoly{cTransportation}{3}{180}\ \textit{Transportation, airport}} \\
\quad US airports (2010)~\cite{opsahl2011anchorage} & 1572 & 17214 & $1/w$ & 0.0200 & 0.0274 & 0.0963 & 0.00278 & 0.00491 & 0.0151 & 0.721$^{*}$ & 0.206$^{*}$ \\
\quad Openflights airports (2010)~\cite{opsahl2011anchorage} & 2905 & 15645 & $1/w$ & 0.0469 & 0.0896 & 0.137 & 0.158 & 0.0215 & 0.0140 & 0.462$^{*}$ & 0.303$^{*}$ \\
\quad Global air network (2023) & 3231 & 18905 & $1/w$ & 0.0550 & 0.0812 & 0.132 & 0.0732 & 0.0194 & 0.0147 & 0.645$^{*}$ & 0.396$^{*}$ \\
\hline\hline
\end{tabular}
\end{table*}

\begin{table*}[p]
\caption{Empirical networks added to broaden the category coverage, all from the Network Data Repository~\cite{nr}. Columns, null models, and footnotes are as in Table~\ref{tab:real-orig}. We measure the rows marked $\ell_{uv}=1$ among the retweet, interaction, and ecological families as unweighted topologies because their third column is not an edge length: a Unix timestamp in the retweet and email files, and a carbon flux spanning ten decades in the food webs.}
\label{tab:real-added}
\centering
\scriptsize
\setlength{\tabcolsep}{3.5pt}
\renewcommand{\arraystretch}{0.79}
\begin{tabular}{@{}p{4.4cm}rrc rrr rrr rr@{}}
\hline\hline
Network & $N$ & $E$ & $\ell_{uv}$ & $\mathcal{I}_{\mathrm{real}}$ & $\langle\mathcal{I}\rangle_{\mathrm{deg}}$ & $\langle\mathcal{I}\rangle_{\mathrm{gnm}}$
& $\mathcal{S}_{\mathrm{real}}$ & $\langle\mathcal{S}\rangle_{\mathrm{deg}}$ & $\langle\mathcal{S}\rangle_{\mathrm{gnm}}$ & $\mathcal{C}_{\mathrm{deg}}$ & $\mathcal{C}_{\mathrm{gnm}}$ \\
\hline
\multicolumn{12}{@{}l}{\mkpoly{cBiological}{5}{0}\ \textit{Biological networks~\cite{nr}}} \\
\quad bio-celegans & 453 & 2025 & 1 & 0.0705 & 0.0989 & 0.142 & 0.0755 & 0.0252 & 0.0145 & 0.676$^{*}$ & 0.472$^{*}$ \\
\quad bio-SC-LC & 1999 & 20447 & $1/w$ & 0.0847 & 0.123 & 0.162 & 0.0262 & 0.0116 & 0.00953 & 0.681$^{*}$ & 0.516$^{*}$ \\
\quad bio-WormNet-v3~\cite{cho2014wormnet} & 2274 & 78327 & 1 & 0.0614 & 0.141 & 0.172 & 0.194 & 0.00870 & 0.00638 & 0.403$^{*}$ & 0.331$^{*}$ \\
\quad bio-DM-CX & 4032 & 76712 & $1/w$ & 0.00918 & 0.114 & 0.159 & 0.00692 & 0.0108 & 0.00962 & 0.0783$^{*}$ & 0.0559$^{*}$ \\
\hline
\multicolumn{12}{@{}l}{\mkstar{cBrain}\ \textit{Brain networks~\cite{nr}}} \\
\quad bn-mouse-vis-cortex-2~\cite{bock2011network} & 193 & 213 & 1 & 0.0893 & 0.0776 & 0.0453 & 0.0590 & 0.0359 & 0.0724 & 1.07 & 1.84 \\
\quad bn-mouse-brain-1 & 213 & 16089 & 1 & 0.0862 & 0.142 & 0.173 & 0.0195 & 0.00837 & 0.00805 & 0.595$^{*}$ & 0.489$^{*}$ \\
\quad bn-macaque-rhesus-1 & 242 & 3054 & 1 & 0.0561 & 0.130 & 0.165 & 0.0157 & 0.0108 & 0.0105 & 0.423$^{*}$ & 0.334$^{*}$ \\
\quad bn-mouse-kasthuri-v4~\cite{kasthuri2015saturated} & 987 & 1535 & 1 & 0.0870 & 0.0797 & 0.0984 & 0.117 & 0.0590 & 0.0234 & 1.04 & 0.841 \\
\quad bn-mouse-retina-1 & 1076 & 90811 & 1 & 0.0754 & 0.147 & 0.188 & 0.0768 & 0.00880 & 0.00479 & 0.481$^{*}$ & 0.376$^{*}$ \\
\quad bn-fly-drosophila-1~\cite{takemura2013visual} & 1770 & 8905 & 1 & 0.0641 & 0.0984 & 0.153 & 0.0583 & 0.0238 & 0.0122 & 0.629$^{*}$ & 0.405$^{*}$ \\
\hline
\multicolumn{12}{@{}l}{\mkpoly{cChemistry}{3}{90}\ \textit{Chemical compounds~\cite{nr}}} \\
\quad ENZYMES-g297~\cite{borgwardt2005protein} & 121 & 149 & 1 & 0.0203 & 0.0453 & 0.0511 & 0.00312 & 0.0195 & 0.0343 & 0.442 & 0.392 \\
\quad ENZYMES-g295~\cite{borgwardt2005protein} & 123 & 139 & 1 & 0.0314 & 0.0336 & 0.0425 & 0.0238 & 0.0197 & 0.0459 & 0.879 & 0.695 \\
\quad ENZYMES-g296~\cite{borgwardt2005protein} & 125 & 141 & 1 & 0.0246 & 0.0358 & 0.0410 & 0.00978 & 0.0272 & 0.0435 & 0.674 & 0.589 \\
\hline
\multicolumn{12}{@{}l}{\mkpoly{cEcology}{3}{-90}\ \textit{Ecological networks~\cite{nr}}} \\
\quad eco-foodweb-baydry$^{b}$ & 128 & 2106 & 1 & 0.0560 & 0.148 & 0.172 & 0.0214 & 0.0115 & 0.0121 & 0.357$^{*}$ & 0.308$^{*}$ \\
\quad eco-foodweb-baywet$^{b}$ & 128 & 2075 & 1 & 0.0667 & 0.148 & 0.172 & 0.0273 & 0.0117 & 0.0122 & 0.424$^{*}$ & 0.365$^{*}$ \\
\hline
\multicolumn{12}{@{}l}{\mkthindiamond{cEconomic}\ \textit{Economic networks~\cite{nr}}} \\
\quad econ-mbeacxc~\cite{davis2011university} & 487 & 41686 & $1/w$ & 0.0603 & 0.0898 & 0.111 & 0.0199 & 0.0155 & 0.0182 & 0.655$^{*}$ & 0.529$^{*}$ \\
\quad econ-psmigr1~\cite{davis2011university} & 3140 & 410781 & $1/w$ & 0.0570 & 0.0749 & 0.114 & 0.0160 & 0.0140 & 0.0164 & 0.750$^{*}$ & 0.493$^{*}$ \\
\hline
\multicolumn{12}{@{}l}{\mkdiamond{cSocial}\ \textit{Facebook networks~\cite{nr}}} \\
\quad socfb-Caltech36~\cite{traud2012social} & 762 & 16651 & 1 & 0.0698 & 0.133 & 0.172 & 0.0180 & 0.0102 & 0.00749 & 0.511$^{*}$ & 0.397$^{*}$ \\
\quad socfb-Williams40~\cite{traud2012social} & 2788 & 112985 & 1 & 0.0482 & 0.141 & 0.173 & 0.0164 & 0.0118 & 0.00602 & 0.337$^{*}$ & 0.275$^{*}$ \\
\quad socfb-Mich67~\cite{traud2012social} & 3745 & 81901 & 1 & 0.0303 & 0.130 & 0.170 & 0.0217 & 0.0135 & 0.00692 & 0.223$^{*}$ & 0.170$^{*}$ \\
\quad socfb-MIT~\cite{traud2012social} & 6402 & 251230 & 1 & 0.0692 & 0.121 & 0.170 & 0.0227 & 0.0144 & 0.00631 & 0.563$^{*}$ & 0.402$^{*}$ \\
\quad socfb-Dartmouth6~\cite{traud2012social} & 7677 & 304065 & 1 & 0.0365 & 0.123 & 0.170 & 0.0149 & 0.0131 & 0.00624 & 0.293$^{*}$ & 0.212$^{*}$ \\
\quad socfb-Duke14~\cite{traud2012social} & 9885 & 506437 & 1 & 0.0356 & 0.119 & 0.170 & 0.0153 & 0.0122 & 0.00607 & 0.295$^{*}$ & 0.206$^{*}$ \\
\hline
\multicolumn{12}{@{}l}{\mkcross{cInteraction}\ \textit{Interaction networks~\cite{nr}}} \\
\quad ia-infect-hyper~\cite{isella2011what} & 113 & 2196 & 1 & 0.133 & 0.136 & 0.168 & 0.0133 & 0.0106 & 0.0118 & 0.967$^{*}$ & 0.782$^{*}$ \\
\quad ia-radoslaw-email~\cite{michalski2011matching}$^{b}$ & 167 & 3250 & 1 & 0.0767 & 0.112 & 0.176 & 0.0133 & 0.0121 & 0.0111 & 0.669$^{*}$ & 0.427$^{*}$ \\
\quad ia-primary-school~\cite{stehle2011high} & 242 & 8317 & 1 & 0.0909 & 0.151 & 0.179 & 0.0544 & 0.00904 & 0.00897 & 0.577$^{*}$ & 0.485$^{*}$ \\
\quad ia-email-univ & 1133 & 5451 & 1 & 0.0799 & 0.122 & 0.149 & 0.0327 & 0.0145 & 0.0131 & 0.641$^{*}$ & 0.525$^{*}$ \\
\quad ia-reality~\cite{eagle2006reality} & 6809 & 7680 & 1 & 0.115 & 0.139 & 0.0927 & 0.354 & 0.169 & 0.0308 & 0.725$^{*}$ & 1.09 \\
\hline
\multicolumn{12}{@{}l}{\mkplus{cPower}\ \textit{Power grids~\cite{nr}}} \\
\quad power-eris1176~\cite{davis2011university} & 1174 & 8687 & 1 & 0.0382 & 0.126 & 0.160 & 0.0529 & 0.0237 & 0.0106 & 0.293$^{*}$ & 0.231$^{*}$ \\
\quad power-US-Grid~\cite{watts1998collective} & 4941 & 6594 & 1 & 0.00474 & 0.0982 & 0.106 & 0.0486 & 0.0241 & 0.0216 & 0.0444$^{*}$ & 0.0413$^{*}$ \\
\quad power-bcspwr10~\cite{davis2011university} & 5300 & 8271 & 1 & 0.0106 & 0.115 & 0.115 & 0.833 & 0.0180 & 0.0178 & 0.0550$^{*}$ & 0.0552$^{*}$ \\
\hline
\multicolumn{12}{@{}l}{\mkcircle{cRetweet}\ \textit{Retweet networks~\cite{nr}}} \\
\quad rt-twitter-copen & 761 & 1029 & 1 & 0.0864 & 0.0861 & 0.0871 & 0.342 & 0.0892 & 0.0353 & 0.880 & 0.869 \\
\quad rt-occupywallst & 3609 & 3829$^{a}$ & 1 & 0.178 & 0.179 & 0.0729 & 0.00582 & 0.00745 & 0.0552 & 0.989$^{*}$ & 2.42 \\
\quad rt-tcot & 4546 & 5500$^{a}$ & 1 & 0.0724 & 0.0719 & 0.0956 & 0.114 & 0.0726 & 0.0289 & 0.970 & 0.729$^{*}$ \\
\quad rt-libya & 5066 & 5539$^{a}$ & 1 & 0.0816 & 0.0755 & 0.0831 & 0.667 & 0.0965 & 0.0422 & 0.899 & 0.817 \\
\quad rt-mittromney & 7974 & 8533$^{a}$ & 1 & 0.0958 & 0.102 & 0.0848 & 0.219 & 0.0590 & 0.0382 & 0.885$^{*}$ & 1.06 \\
\quad rt-lolgop & 9763 & 10073$^{a}$ & 1 & 0.192 & 0.193 & 0.0743 & 0.00409 & 0.00588 & 0.0455 & 0.991$^{*}$ & 2.57 \\
\hline
\multicolumn{12}{@{}l}{\mkdiamond{cSocial}\ \textit{Social networks, online~\cite{nr}}} \\
\quad soc-wiki-Vote~\cite{leskovec2010signed} & 889 & 2914 & 1 & 0.0526 & 0.106 & 0.134 & 0.0191 & 0.0270 & 0.0155 & 0.490$^{*}$ & 0.387$^{*}$ \\
\hline
\multicolumn{12}{@{}l}{\mkpoly{cTechnological}{8}{0}\ \textit{Technological networks~\cite{nr}}} \\
\quad tech-routers-rf & 2113 & 6632 & 1 & 0.0702 & 0.117 & 0.139 & 0.0530 & 0.0371 & 0.0143 & 0.588$^{*}$ & 0.493$^{*}$ \\
\quad tech-WHOIS & 7476 & 56943 & 1 & 0.0718 & 0.128 & 0.164 & 0.0674 & 0.0272 & 0.00849 & 0.543$^{*}$ & 0.426$^{*}$ \\
\hline
\multicolumn{12}{@{}l}{\mkpoly{cWeb}{6}{0}\ \textit{Web networks~\cite{nr}}} \\
\quad web-polblogs~\cite{adamic2005political} & 643 & 2280 & 1 & 0.0590 & 0.0992 & 0.136 & 0.0258 & 0.0331 & 0.0156 & 0.584$^{*}$ & 0.426$^{*}$ \\
\quad web-edu & 3031 & 6474 & 1 & 0.138 & 0.110 & 0.126 & 0.0154 & 0.0228 & 0.0158 & 1.24 & 1.08 \\
\quad web-EPA & 4253 & 8896 & 1 & 0.0912 & 0.111 & 0.128 & 0.0652 & 0.0682 & 0.0152 & 0.803$^{*}$ & 0.699$^{*}$ \\
\quad web-spam & 4767 & 37375 & 1 & 0.0578 & 0.123 & 0.161 & 0.0808 & 0.0230 & 0.00894 & 0.452$^{*}$ & 0.346$^{*}$ \\
\hline\hline
\end{tabular}
\end{table*}

\begin{table*}[p]
\caption{Road networks.  The city networks are the street networks within 2~km of the centers of 101 cities~\cite{PhysRevLett.108.128701}: 20 in Asia, 21 in Africa~\cite{RoadDataNote}, 20 in Europe, 20 in Latin America, and 20 in the United States; their edge lengths are great-circle distances between the node coordinates ($\ell_{uv}=d_{\rm gc}$), and no input has missing coordinates, self-loops, repeated edges, or more than one connected component. We measure road-minnesota, the state road network of Minnesota from the Network Data Repository~\cite{nr}, as an unweighted topology. Columns, null models, and footnotes are as in Table~\ref{tab:real-orig}; we omit the ratios (---) for the seven city networks at the numerical floor. Within each block, we order the rows by $N$, and the block's marker color matches the continent color used for road networks in the figures. The nulls randomize topology and the assignment of great-circle lengths without regard to node positions, so these ratios are descriptive. Where $\bar{\mathcal I}_{\rm real}/\mathcal I_{\rm real}$ is far below unity, as for Bangkok ($0.15$) and Los Angeles ($0.18$), rare configurations that most blocks of 50 miss dominate $\mathcal I_{\rm real}$, and $\mathcal C_{\rm deg}$ is much smaller than $\mathcal I_{\rm real}/\langle\mathcal I\rangle_{\rm deg}$.}
\label{tab:road}
\centering
\scriptsize
\setlength{\tabcolsep}{3.5pt}
\renewcommand{\arraystretch}{0.79}
\begin{tabular}{@{}p{4.4cm}rrc rrr rrr rr@{}}
\hline\hline
Network & $N$ & $E$ & $\ell_{uv}$ & $\mathcal{I}_{\mathrm{real}}$ & $\langle\mathcal{I}\rangle_{\mathrm{deg}}$ & $\langle\mathcal{I}\rangle_{\mathrm{gnm}}$
& $\mathcal{S}_{\mathrm{real}}$ & $\langle\mathcal{S}\rangle_{\mathrm{deg}}$ & $\langle\mathcal{S}\rangle_{\mathrm{gnm}}$ & $\mathcal{C}_{\mathrm{deg}}$ & $\mathcal{C}_{\mathrm{gnm}}$ \\
\hline
\multicolumn{12}{@{}l}{\mkcircle{cAsia}\ \textit{Asia road data~\cite{PhysRevLett.108.128701}}} \\
\quad Shenzhen & 93 & 106 & $d_{\rm gc}$ & 0.0379 & 0.0345 & 0.0382 & 0.0902 & 0.107 & 0.101 & 1.01 & 0.910 \\
\quad Wuhan & 117 & 156 & $d_{\rm gc}$ & 0.0113 & 0.0500 & 0.0478 & 0.120 & 0.0423 & 0.0665 & 0.113 & 0.119 \\
\quad Guangzhou & 159 & 189 & $d_{\rm gc}$ & 0.0165 & 0.0388 & 0.0417 & 0.0429 & 0.0899 & 0.106 & 0.394 & 0.366 \\
\quad Jakarta & 232 & 291 & $d_{\rm gc}$ & $2.09\!\times\!10^{-4}$ & 0.0531 & 0.0471 & $2.19\!\times\!10^{-5}$ & 0.0290 & 0.0241 & 0.00390 & 0.00440 \\
\quad Dhaka & 300 & 310 & $d_{\rm gc}$ & 0.0683 & 0.0360 & 0.0374 & 0.960 & 0.0899 & 0.0819 & 1.24 & 1.19 \\
\quad Karachi & 316 & 419 & $d_{\rm gc}$ & 0.0115 & 0.0626 & 0.0563 & 0.390 & 0.0326 & 0.0259 & 0.0297 & 0.0331 \\
\quad Delhi & 405 & 482 & $d_{\rm gc}$ & 0.00954 & 0.0491 & 0.0433 & 0.0511 & 0.0409 & 0.0364 & 0.137 & 0.155 \\
\quad Tehran & 435 & 638 & $d_{\rm gc}$ & $2.44\!\times\!10^{-4}$ & 0.0752 & 0.0595 & $2.16\!\times\!10^{-4}$ & 0.0275 & 0.0222 & 0.00283 & 0.00357 \\
\quad Mumbai & 507 & 727 & $d_{\rm gc}$ & 0.0227 & 0.0780 & 0.0650 & 0.0687 & 0.0305 & 0.0236 & 0.269 & 0.323 \\
\quad Nagoya & 566 & 947 & $d_{\rm gc}$ & $3.63\!\times\!10^{-4}$ & 0.0978 & 0.0835 & $5.66\!\times\!10^{-5}$ & 0.0250 & 0.0196 & 0.00368 & 0.00431 \\
\quad Osaka & 676 & 1029 & $d_{\rm gc}$ & $1.56\!\times\!10^{-14}$$^{\dagger}$ & 0.0943 & 0.0791 & $2.42\!\times\!10^{-24}$ & 0.0258 & 0.0213 & --- & --- \\
\quad Beijing & 678 & 898 & $d_{\rm gc}$ & $4.22\!\times\!10^{-6}$ & 0.0795 & 0.0660 & $1.06\!\times\!10^{-6}$ & 0.0257 & 0.0211 & $4.90\!\times\!10^{-5}$ & $5.91\!\times\!10^{-5}$ \\
\quad Seoul & 716 & 1036 & $d_{\rm gc}$ & 0.00289 & 0.0898 & 0.0760 & 0.00434 & 0.0252 & 0.0211 & 0.0305 & 0.0361 \\
\quad Manila & 733 & 1027 & $d_{\rm gc}$ & $1.29\!\times\!10^{-8}$ & 0.0749 & 0.0644 & $3.33\!\times\!10^{-13}$ & 0.0269 & 0.0224 & $1.71\!\times\!10^{-7}$ & $1.99\!\times\!10^{-7}$ \\
\quad Bangkok & 854 & 1084 & $d_{\rm gc}$ & 0.00734 & 0.0695 & 0.0565 & 0.613 & 0.0306 & 0.0236 & 0.0163 & 0.0201 \\
\quad Taipei & 1014 & 1587 & $d_{\rm gc}$ & $1.06\!\times\!10^{-9}$ & 0.0964 & 0.0796 & $1.72\!\times\!10^{-13}$ & 0.0230 & 0.0189 & $1.09\!\times\!10^{-8}$ & $1.31\!\times\!10^{-8}$ \\
\quad Hong Kong & 1112 & 1479 & $d_{\rm gc}$ & 0.00845 & 0.0782 & 0.0674 & 0.00229 & 0.0241 & 0.0201 & 0.108 & 0.125 \\
\quad Tokyo & 1253 & 1958 & $d_{\rm gc}$ & 0.00140 & 0.0990 & 0.0829 & 0.00789 & 0.0222 & 0.0189 & 0.0125 & 0.0149 \\
\quad Kolkata & 1426 & 1856 & $d_{\rm gc}$ & $1.81\!\times\!10^{-4}$ & 0.0854 & 0.0752 & $7.04\!\times\!10^{-5}$ & 0.0247 & 0.0206 & 0.00211 & 0.00239 \\
\quad Shanghai & 2378 & 3012 & $d_{\rm gc}$ & $8.62\!\times\!10^{-5}$ & 0.0837 & 0.0724 & $2.51\!\times\!10^{-5}$ & 0.0207 & 0.0198 & 0.00102 & 0.00118 \\
\hline
\multicolumn{12}{@{}l}{\mkcircle{cAfrica}\ \textit{Africa road data~\cite{PhysRevLett.108.128701}}} \\
\quad Kano & 43 & 46 & $d_{\rm gc}$ & 0.0308 & 0.0308 & 0.0361 & 0.0919 & 0.259 & 0.275 & 0.981 & 0.837 \\
\quad Abidjan & 224 & 284 & $d_{\rm gc}$ & 0.00432 & 0.0554 & 0.0484 & 0.00900 & 0.0410 & 0.0302 & 0.0449 & 0.0515 \\
\quad Alexandria & 235 & 294 & $d_{\rm gc}$ & 0.0193 & 0.0538 & 0.0505 & 0.0286 & 0.0354 & 0.0309 & 0.305 & 0.325 \\
\quad Pretoria & 238 & 334 & $d_{\rm gc}$ & $2.08\!\times\!10^{-14}$$^{\dagger}$ & 0.0660 & 0.0615 & $3.40\!\times\!10^{-25}$ & 0.0356 & 0.0272 & --- & --- \\
\quad Lagos & 305 & 396 & $d_{\rm gc}$ & 0.0623 & 0.0569 & 0.0571 & 0.170 & 0.0240 & 0.0220 & 1.06 & 1.06 \\
\quad Accra & 317 & 389 & $d_{\rm gc}$ & 0.0436 & 0.0519 & 0.0496 & 0.294 & 0.0497 & 0.0391 & 0.685 & 0.716 \\
\quad Kinshasa & 372 & 598 & $d_{\rm gc}$ & $2.27\!\times\!10^{-8}$ & 0.0851 & 0.0679 & $8.73\!\times\!10^{-13}$ & 0.0265 & 0.0213 & $2.60\!\times\!10^{-7}$ & $3.25\!\times\!10^{-7}$ \\
\quad Ibadan & 399 & 458 & $d_{\rm gc}$ & 0.0156 & 0.0561 & 0.0526 & 0.254 & 0.0301 & 0.0332 & 0.0808 & 0.0861 \\
\quad Dar Es Salaam & 417 & 622 & $d_{\rm gc}$ & 0.00584 & 0.0762 & 0.0625 & 0.0269 & 0.0324 & 0.0212 & 0.0604 & 0.0736 \\
\quad Addis Ababa & 433 & 594 & $d_{\rm gc}$ & 0.0261 & 0.0675 & 0.0607 & 0.0573 & 0.0227 & 0.0214 & 0.338 & 0.375 \\
\quad Johannesburg & 436 & 660 & $d_{\rm gc}$ & $7.06\!\times\!10^{-15}$$^{\dagger}$ & 0.0842 & 0.0784 & $3.86\!\times\!10^{-25}$ & 0.0223 & 0.0195 & --- & --- \\
\quad Luanda & 467 & 571 & $d_{\rm gc}$ & 0.0112 & 0.0568 & 0.0535 & 0.0872 & 0.0324 & 0.0284 & 0.211 & 0.225 \\
\quad Durban & 477 & 684 & $d_{\rm gc}$ & 0.0133 & 0.0688 & 0.0586 & 0.0272 & 0.0275 & 0.0206 & 0.180 & 0.212 \\
\quad Khartoum & 524 & 832 & $d_{\rm gc}$ & $4.15\!\times\!10^{-15}$$^{\dagger}$ & 0.100 & 0.0845 & $8.93\!\times\!10^{-27}$ & 0.0232 & 0.0193 & --- & --- \\
\quad Algiers & 592 & 717 & $d_{\rm gc}$ & 0.0106 & 0.0613 & 0.0591 & 0.0431 & 0.0291 & 0.0276 & 0.134 & 0.139 \\
\quad Casablanca & 639 & 879 & $d_{\rm gc}$ & $1.12\!\times\!10^{-14}$$^{\dagger}$ & 0.0793 & 0.0672 & $6.87\!\times\!10^{-25}$ & 0.0266 & 0.0220 & --- & --- \\
\quad Dakar & 664 & 969 & $d_{\rm gc}$ & 0.00608 & 0.0842 & 0.0722 & 0.111 & 0.0267 & 0.0216 & 0.0223 & 0.0260 \\
\quad Cairo & 720 & 1022 & $d_{\rm gc}$ & $3.51\!\times\!10^{-8}$ & 0.0841 & 0.0687 & $2.97\!\times\!10^{-10}$ & 0.0257 & 0.0200 & $4.12\!\times\!10^{-7}$ & $5.05\!\times\!10^{-7}$ \\
\quad Nairobi & 745 & 946 & $d_{\rm gc}$ & $1.51\!\times\!10^{-4}$ & 0.0677 & 0.0532 & $1.60\!\times\!10^{-5}$ & 0.0386 & 0.0284 & 0.00221 & 0.00281 \\
\quad Cape Town & 1042 & 1466 & $d_{\rm gc}$ & $3.57\!\times\!10^{-4}$ & 0.0842 & 0.0707 & $7.74\!\times\!10^{-4}$ & 0.0245 & 0.0208 & 0.00359 & 0.00427 \\
\quad Tunis & 1731 & 2182 & $d_{\rm gc}$ & 0.0232 & 0.0804 & 0.0690 & 0.539 & 0.0269 & 0.0219 & 0.145 & 0.169 \\
\hline
\multicolumn{12}{@{}l}{\mkcircle{cEurope}\ \textit{Europe road data~\cite{PhysRevLett.108.128701}}} \\
\quad Lyon & 434 & 663 & $d_{\rm gc}$ & 0.00990 & 0.0729 & 0.0661 & 0.113 & 0.0309 & 0.0276 & 0.0828 & 0.0913 \\
\quad Marseille & 594 & 818 & $d_{\rm gc}$ & 0.00620 & 0.0831 & 0.0674 & 0.0245 & 0.0320 & 0.0227 & 0.0652 & 0.0803 \\
\quad Naples & 647 & 873 & $d_{\rm gc}$ & 0.00496 & 0.0740 & 0.0646 & 0.0386 & 0.0255 & 0.0215 & 0.0483 & 0.0554 \\
\quad Bucharest & 714 & 952 & $d_{\rm gc}$ & $2.22\!\times\!10^{-4}$ & 0.0777 & 0.0656 & $5.24\!\times\!10^{-4}$ & 0.0276 & 0.0234 & 0.00261 & 0.00310 \\
\quad Budapest & 899 & 1308 & $d_{\rm gc}$ & 0.00676 & 0.0786 & 0.0623 & 0.155 & 0.0308 & 0.0221 & 0.0412 & 0.0520 \\
\quad Barcelona & 1101 & 1652 & $d_{\rm gc}$ & 0.00511 & 0.0753 & 0.0611 & 0.0294 & 0.0273 & 0.0199 & 0.0583 & 0.0718 \\
\quad Sofia & 1241 & 1919 & $d_{\rm gc}$ & $3.67\!\times\!10^{-6}$ & 0.0799 & 0.0603 & $2.80\!\times\!10^{-6}$ & 0.0320 & 0.0240 & $4.18\!\times\!10^{-5}$ & $5.54\!\times\!10^{-5}$ \\
\hline\hline
\end{tabular}
\end{table*}

\addtocounter{table}{-1}
\begin{table*}[p]
\caption{(Continued.) Road networks.}
\centering
\scriptsize
\setlength{\tabcolsep}{3.5pt}
\renewcommand{\arraystretch}{0.79}
\begin{tabular}{@{}p{4.4cm}rrc rrr rrr rr@{}}
\hline\hline
Network & $N$ & $E$ & $\ell_{uv}$ & $\mathcal{I}_{\mathrm{real}}$ & $\langle\mathcal{I}\rangle_{\mathrm{deg}}$ & $\langle\mathcal{I}\rangle_{\mathrm{gnm}}$
& $\mathcal{S}_{\mathrm{real}}$ & $\langle\mathcal{S}\rangle_{\mathrm{deg}}$ & $\langle\mathcal{S}\rangle_{\mathrm{gnm}}$ & $\mathcal{C}_{\mathrm{deg}}$ & $\mathcal{C}_{\mathrm{gnm}}$ \\
\hline
\multicolumn{12}{@{}l}{\mkcircle{cEurope}\ \textit{Europe road data (continued)}} \\
\quad Milan & 1354 & 1722 & $d_{\rm gc}$ & 0.00282 & 0.0751 & 0.0627 & 0.0146 & 0.0289 & 0.0234 & 0.0324 & 0.0388 \\
\quad Vienna & 1539 & 2041 & $d_{\rm gc}$ & 0.0220 & 0.0778 & 0.0620 & 0.0980 & 0.0264 & 0.0211 & 0.245 & 0.308 \\
\quad Rome & 1672 & 2138 & $d_{\rm gc}$ & $2.19\!\times\!10^{-4}$ & 0.0699 & 0.0568 & $1.59\!\times\!10^{-4}$ & 0.0287 & 0.0221 & 0.00304 & 0.00374 \\
\quad Valencia & 1748 & 2372 & $d_{\rm gc}$ & 0.00491 & 0.0844 & 0.0690 & 0.00619 & 0.0224 & 0.0189 & 0.0567 & 0.0694 \\
\quad Hamburg & 1862 & 2375 & $d_{\rm gc}$ & 0.0137 & 0.0744 & 0.0648 & 0.918 & 0.0237 & 0.0205 & 0.0653 & 0.0751 \\
\quad Madrid & 1939 & 2534 & $d_{\rm gc}$ & 0.00607 & 0.0839 & 0.0695 & 0.340 & 0.0246 & 0.0205 & 0.0361 & 0.0436 \\
\quad Warsaw & 2031 & 2557 & $d_{\rm gc}$ & 0.0120 & 0.0766 & 0.0613 & 0.762 & 0.0255 & 0.0212 & 0.0745 & 0.0932 \\
\quad Prague & 2116 & 2491 & $d_{\rm gc}$ & 0.0131 & 0.0723 & 0.0585 & 0.0221 & 0.0313 & 0.0242 & 0.176 & 0.217 \\
\quad London & 2217 & 2855 & $d_{\rm gc}$ & $4.52\!\times\!10^{-4}$ & 0.0782 & 0.0690 & $9.77\!\times\!10^{-5}$ & 0.0246 & 0.0212 & 0.00574 & 0.00650 \\
\quad Berlin & 2418 & 3077 & $d_{\rm gc}$ & 0.00106 & 0.0802 & 0.0620 & 0.00437 & 0.0234 & 0.0199 & 0.0123 & 0.0159 \\
\quad Brussels & 3123 & 4101 & $d_{\rm gc}$ & $7.53\!\times\!10^{-7}$ & 0.0814 & 0.0675 & $6.74\!\times\!10^{-8}$ & 0.0239 & 0.0201 & $9.14\!\times\!10^{-6}$ & $1.10\!\times\!10^{-5}$ \\
\quad Paris & 3368 & 3925 & $d_{\rm gc}$ & $8.52\!\times\!10^{-4}$ & 0.0618 & 0.0521 & $8.57\!\times\!10^{-4}$ & 0.0365 & 0.0258 & 0.0134 & 0.0159 \\
\quad Munich & 3870 & 5214 & $d_{\rm gc}$ & 0.00874 & 0.0828 & 0.0702 & 0.0199 & 0.0213 & 0.0182 & 0.104 & 0.123 \\
\hline
\multicolumn{12}{@{}l}{\mkcircle{cLatinAmerica}\ \textit{Latin America road data~\cite{PhysRevLett.108.128701}}} \\
\quad Recife & 74 & 82 & $d_{\rm gc}$ & 0.0211 & 0.0339 & 0.0335 & 0.0102 & 0.146 & 0.0939 & 0.611 & 0.618 \\
\quad Maracaibo & 243 & 364 & $d_{\rm gc}$ & 0.00409 & 0.0686 & 0.0600 & 0.0121 & 0.0221 & 0.0219 & 0.0342 & 0.0392 \\
\quad Rio de Janeiro & 279 & 366 & $d_{\rm gc}$ & 0.0305 & 0.0612 & 0.0540 & 0.0735 & 0.0406 & 0.0308 & 0.457 & 0.518 \\
\quad Fortaleza & 325 & 470 & $d_{\rm gc}$ & 0.0151 & 0.0752 & 0.0657 & 0.0456 & 0.0242 & 0.0203 & 0.184 & 0.211 \\
\quad Caracas & 329 & 474 & $d_{\rm gc}$ & 0.00356 & 0.0753 & 0.0676 & 0.0350 & 0.0262 & 0.0217 & 0.0214 & 0.0239 \\
\quad Sao Paulo & 383 & 542 & $d_{\rm gc}$ & 0.0147 & 0.0712 & 0.0626 & 0.265 & 0.0391 & 0.0325 & 0.111 & 0.126 \\
\quad Monterrey & 452 & 711 & $d_{\rm gc}$ & 0.00243 & 0.0894 & 0.0770 & 0.00218 & 0.0237 & 0.0207 & 0.0253 & 0.0294 \\
\quad Brasilia & 464 & 546 & $d_{\rm gc}$ & 0.0280 & 0.0522 & 0.0466 & 0.491 & 0.0388 & 0.0352 & 0.354 & 0.397 \\
\quad Buenos Aires & 484 & 774 & $d_{\rm gc}$ & $5.45\!\times\!10^{-4}$ & 0.0829 & 0.0740 & $2.13\!\times\!10^{-4}$ & 0.0320 & 0.0267 & 0.00626 & 0.00701 \\
\quad Santiago & 490 & 650 & $d_{\rm gc}$ & 0.00286 & 0.0660 & 0.0542 & 0.00114 & 0.0521 & 0.0379 & 0.0432 & 0.0526 \\
\quad Lima & 492 & 728 & $d_{\rm gc}$ & 0.00836 & 0.0801 & 0.0671 & 0.837 & 0.0291 & 0.0230 & 0.0491 & 0.0586 \\
\quad Santo Domingo & 539 & 755 & $d_{\rm gc}$ & 0.00285 & 0.0711 & 0.0636 & 0.0962 & 0.0369 & 0.0320 & 0.0203 & 0.0227 \\
\quad Porto Alegre & 555 & 736 & $d_{\rm gc}$ & $6.26\!\times\!10^{-4}$ & 0.0672 & 0.0596 & $5.06\!\times\!10^{-4}$ & 0.0383 & 0.0301 & 0.00892 & 0.0101 \\
\quad Mexico City & 597 & 933 & $d_{\rm gc}$ & $7.25\!\times\!10^{-15}$$^{\dagger}$ & 0.0879 & 0.0739 & $6.69\!\times\!10^{-26}$ & 0.0233 & 0.0191 & --- & --- \\
\quad Belo Horizonte & 607 & 893 & $d_{\rm gc}$ & 0.0211 & 0.0794 & 0.0664 & 0.347 & 0.0286 & 0.0225 & 0.164 & 0.196 \\
\quad Medellin & 646 & 923 & $d_{\rm gc}$ & 0.0102 & 0.0792 & 0.0670 & 0.258 & 0.0262 & 0.0224 & 0.0431 & 0.0509 \\
\quad Guayaquil & 655 & 1180 & $d_{\rm gc}$ & $6.08\!\times\!10^{-15}$$^{\dagger}$ & 0.111 & 0.0929 & $2.36\!\times\!10^{-25}$ & 0.0234 & 0.0199 & --- & --- \\
\quad Guadalajara & 667 & 1082 & $d_{\rm gc}$ & $2.12\!\times\!10^{-6}$ & 0.0944 & 0.0788 & $7.80\!\times\!10^{-8}$ & 0.0301 & 0.0274 & $2.21\!\times\!10^{-5}$ & $2.65\!\times\!10^{-5}$ \\
\quad Bogota & 688 & 1021 & $d_{\rm gc}$ & $3.94\!\times\!10^{-5}$ & 0.0773 & 0.0722 & $1.67\!\times\!10^{-6}$ & 0.0245 & 0.0222 & $5.03\!\times\!10^{-4}$ & $5.38\!\times\!10^{-4}$ \\
\quad Salvador & 831 & 997 & $d_{\rm gc}$ & $2.83\!\times\!10^{-7}$ & 0.0667 & 0.0570 & $1.34\!\times\!10^{-8}$ & 0.0279 & 0.0261 & $4.21\!\times\!10^{-6}$ & $4.92\!\times\!10^{-6}$ \\
\hline
\multicolumn{12}{@{}l}{\mkcircle{cUS}\ \textit{United States road data~\cite{PhysRevLett.108.128701}}} \\
\quad Dallas & 317 & 495 & $d_{\rm gc}$ & 0.00970 & 0.0838 & 0.0706 & 0.129 & 0.0257 & 0.0203 & 0.0739 & 0.0877 \\
\quad Los Angeles & 317 & 510 & $d_{\rm gc}$ & 0.0183 & 0.0825 & 0.0752 & 1.47 & 0.0283 & 0.0255 & 0.0396 & 0.0434 \\
\quad Memphis & 353 & 450 & $d_{\rm gc}$ & 0.00457 & 0.0638 & 0.0588 & 0.0289 & 0.0287 & 0.0251 & 0.0482 & 0.0522 \\
\quad Fort Worth & 394 & 612 & $d_{\rm gc}$ & $2.19\!\times\!10^{-4}$ & 0.0884 & 0.0760 & $4.47\!\times\!10^{-5}$ & 0.0242 & 0.0205 & 0.00241 & 0.00280 \\
\quad El Paso & 455 & 715 & $d_{\rm gc}$ & 0.0274 & 0.0877 & 0.0737 & 0.0619 & 0.0269 & 0.0241 & 0.292 & 0.347 \\
\quad Charlotte & 476 & 655 & $d_{\rm gc}$ & 0.00247 & 0.0700 & 0.0615 & 0.0454 & 0.0346 & 0.0302 & 0.0176 & 0.0200 \\
\quad San Jose & 513 & 733 & $d_{\rm gc}$ & 0.00473 & 0.0675 & 0.0598 & 0.309 & 0.0330 & 0.0277 & 0.0406 & 0.0458 \\
\quad Jacksonville & 604 & 826 & $d_{\rm gc}$ & 0.0170 & 0.0751 & 0.0606 & 0.107 & 0.0385 & 0.0306 & 0.189 & 0.234 \\
\quad New York & 676 & 1012 & $d_{\rm gc}$ & 0.00585 & 0.0770 & 0.0649 & 0.236 & 0.0324 & 0.0250 & 0.0211 & 0.0250 \\
\quad Columbus & 709 & 1064 & $d_{\rm gc}$ & 0.00289 & 0.0888 & 0.0781 & 0.00274 & 0.0254 & 0.0210 & 0.0315 & 0.0359 \\
\quad Houston & 757 & 1101 & $d_{\rm gc}$ & $3.73\!\times\!10^{-6}$ & 0.0823 & 0.0739 & $9.04\!\times\!10^{-8}$ & 0.0294 & 0.0267 & $4.47\!\times\!10^{-5}$ & $4.98\!\times\!10^{-5}$ \\
\quad San Francisco & 839 & 1219 & $d_{\rm gc}$ & 0.00629 & 0.0794 & 0.0709 & 0.154 & 0.0273 & 0.0222 & 0.0506 & 0.0566 \\
\quad Indianapolis & 879 & 1255 & $d_{\rm gc}$ & 0.0118 & 0.0810 & 0.0670 & 0.403 & 0.0336 & 0.0268 & 0.0562 & 0.0678 \\
\quad Philadelphia & 1099 & 1691 & $d_{\rm gc}$ & $3.72\!\times\!10^{-7}$ & 0.0945 & 0.0784 & $3.66\!\times\!10^{-9}$ & 0.0247 & 0.0198 & $3.90\!\times\!10^{-6}$ & $4.70\!\times\!10^{-6}$ \\
\quad Chicago & 1196 & 1681 & $d_{\rm gc}$ & 0.00362 & 0.0776 & 0.0624 & 0.00168 & 0.0244 & 0.0194 & 0.0460 & 0.0572 \\
\quad San Diego & 1340 & 1578 & $d_{\rm gc}$ & 0.0238 & 0.0672 & 0.0560 & 0.0189 & 0.0355 & 0.0253 & 0.348 & 0.418 \\
\quad San Antonio & 1701 & 2036 & $d_{\rm gc}$ & 0.0470 & 0.0665 & 0.0588 & 0.0419 & 0.0349 & 0.0286 & 0.702 & 0.793 \\
\quad Austin & 1741 & 2214 & $d_{\rm gc}$ & 0.0130 & 0.0713 & 0.0602 & 0.00620 & 0.0313 & 0.0254 & 0.181 & 0.214 \\
\quad Detroit & 1756 & 2241 & $d_{\rm gc}$ & $6.46\!\times\!10^{-4}$ & 0.0708 & 0.0574 & $8.07\!\times\!10^{-4}$ & 0.0308 & 0.0235 & 0.00863 & 0.0106 \\
\quad Phoenix & 2488 & 3256 & $d_{\rm gc}$ & 0.0201 & 0.0633 & 0.0578 & 0.531 & 0.0236 & 0.0195 & 0.223 & 0.244 \\
\hline
\multicolumn{12}{@{}l}{\mkcircle{cRoadOther}\ \textit{State road network~\cite{nr}}} \\
\quad road-minnesota & 2640 & 3302 & 1 & $7.79\!\times\!10^{-8}$ & 0.0989 & 0.0958 & $1.32\!\times\!10^{-8}$ & 0.0232 & 0.0305 & $7.80\!\times\!10^{-7}$ & $8.05\!\times\!10^{-7}$ \\
\hline\hline
\end{tabular}
\end{table*}

\begin{table*}[p]
\caption{Block scores of all 165 networks, in the order of Tables~\ref{tab:real-orig}, \ref{tab:real-added}, and \ref{tab:road}. $\bar{\mathcal I}_{\rm real}$ is the mean of ten disjoint blocks of 50 terminal configurations from the $M=500$ ensemble, and $s_{\rm block}$ is the standard deviation of the ten block scores divided by $\sqrt{10}$; it measures the variability of the block mean under this protocol, not the uncertainty over network sampling or model choice. $\hat{\mathcal I}_{50}$ is the first block in seed order, used in the rank tests of Appendix~\ref{sm:rank-calibration}, and $\hat{\mathcal S}_{50}$ is the pair heterogeneity of the same block; a mean over the ten block heterogeneities is not available. $\mathcal C_{\rm deg}$ and $\mathcal C_{\rm gnm}$ are those of Tables~\ref{tab:real-orig}--\ref{tab:road}, and the last column compares the block mean with the $M=500$ score $\mathcal I_{\rm real}$. Superscripts $a$ and $b$ repeat the input annotations of Tables~\ref{tab:real-orig} and \ref{tab:real-added}, and $\dagger$ marks the seven road networks at the numerical floor, for which we omit the ratios.}
\label{tab:block-audit}
\centering
\scriptsize
\setlength{\tabcolsep}{3.5pt}
\renewcommand{\arraystretch}{0.72}
\begin{tabular}{@{}p{4.4cm}rrrrrrr@{}}
\hline\hline
Network & $\bar{\mathcal I}_{\rm real}$ & $s_{\rm block}$ & $\hat{\mathcal I}_{50}$ & $\hat{\mathcal S}_{50}$ & $\mathcal C_{\rm deg}$ & $\mathcal C_{\rm gnm}$ & $\bar{\mathcal I}_{\rm real}/\mathcal I_{\rm real}$ \\
\hline
\multicolumn{8}{@{}l}{\mksquare{cCollaboration}\ \textit{Collaboration networks}} \\
\quad ca-sandi auths$^{b}$ & 0.0470 & 0.00216 & 0.0338 & 0.0108 & 0.793 & 0.817 & 0.923 \\
\quad ca-netscience & 0.0183 & 0.00201 & 0.0266 & 0.156 & 0.206 & 0.179 & 0.557 \\
\quad ca-GrQc$^{a}$ & 0.0915 & $5.23\!\times\!10^{-4}$ & 0.0904 & 0.0221 & 0.743 & 0.637 & 0.985 \\
\quad ca-Erdos992$^{a}$ & 0.0668 & 0.00302 & 0.0510 & 0.0791 & 0.544 & 0.602 & 0.835 \\
\hline
\multicolumn{8}{@{}l}{\mkpoly{cInfrastructure}{3}{0}\ \textit{Infrastructure networks}} \\
\quad inf-USAir97 & 0.00905 & $7.23\!\times\!10^{-4}$ & 0.00668 & 0.00418 & 0.184 & 0.0986 & 0.792 \\
\quad inf-euroroad & 0.0236 & $3.94\!\times\!10^{-4}$ & 0.0206 & 0.0499 & 0.305 & 0.287 & 0.950 \\
\hline
\multicolumn{8}{@{}l}{\mkdiamond{cSocial}\ \textit{Social networks}} \\
\quad fb-pages-food$^{b}$ & 0.0605 & $3.53\!\times\!10^{-4}$ & 0.0591 & 0.0375 & 0.604 & 0.453 & 0.980 \\
\quad soc-hamsterster$^{a}$ & 0.0722 & $4.20\!\times\!10^{-4}$ & 0.0716 & 0.0403 & 0.571 & 0.449 & 0.969 \\
\quad fb-pages-tvshow$^{a}$ & 0.0743 & $7.44\!\times\!10^{-4}$ & 0.0730 & 0.0670 & 0.599 & 0.489 & 0.927 \\
\quad soc-advogato & 0.0853 & $2.70\!\times\!10^{-4}$ & 0.0860 & 0.0219 & 0.754 & 0.529 & 0.991 \\
\quad fb-pages-politician$^{a}$ & 0.0764 & $6.48\!\times\!10^{-4}$ & 0.0761 & 0.0391 & 0.601 & 0.470 & 0.955 \\
\quad fb-pages-government & 0.0636 & $3.58\!\times\!10^{-4}$ & 0.0661 & 0.0176 & 0.497 & 0.380 & 0.990 \\
\quad soc-wiki-elec$^{a}$ & 0.0778 & $3.45\!\times\!10^{-4}$ & 0.0761 & 0.0316 & 0.768 & 0.455 & 0.991 \\
\hline
\multicolumn{8}{@{}l}{\mkplus{cPower}\ \textit{Technological power grids}} \\
\quad Chilean grid (reduced) & 0.0522 & $1.88\!\times\!10^{-4}$ & 0.0521 & 0.0521 & 0.547 & 0.487 & 0.984 \\
\quad Chilean grid (no tap) & 0.0115 & $2.54\!\times\!10^{-4}$ & 0.0122 & 0.0920 & 0.250 & 0.255 & 0.940 \\
\quad Chilean grid (with tap) & 0.0110 & $1.72\!\times\!10^{-4}$ & 0.0112 & 0.0250 & 0.238 & 0.251 & 0.941 \\
\hline
\multicolumn{8}{@{}l}{\mkpoly{cTransportation}{3}{180}\ \textit{Transportation, airport}} \\
\quad US airports (2010) & 0.0198 & $3.13\!\times\!10^{-5}$ & 0.0200 & 0.00293 & 0.721 & 0.206 & 0.990 \\
\quad Openflights airports (2010) & 0.0414 & 0.00201 & 0.0481 & 0.110 & 0.462 & 0.303 & 0.883 \\
\quad Global air network (2023) & 0.0523 & 0.00119 & 0.0551 & 0.0589 & 0.645 & 0.396 & 0.952 \\
\hline
\multicolumn{8}{@{}l}{\mkpoly{cBiological}{5}{0}\ \textit{Biological networks}} \\
\quad bio-celegans & 0.0669 & 0.00174 & 0.0589 & 0.0490 & 0.676 & 0.472 & 0.949 \\
\quad bio-SC-LC & 0.0838 & $2.49\!\times\!10^{-4}$ & 0.0845 & 0.0266 & 0.681 & 0.516 & 0.990 \\
\quad bio-WormNet-v3 & 0.0569 & 0.00102 & 0.0578 & 0.0728 & 0.403 & 0.331 & 0.927 \\
\quad bio-DM-CX & 0.00891 & $4.91\!\times\!10^{-5}$ & 0.00879 & 0.00587 & 0.0783 & 0.0559 & 0.970 \\
\hline
\multicolumn{8}{@{}l}{\mkstar{cBrain}\ \textit{Brain networks}} \\
\quad bn-mouse-vis-cortex-2 & 0.0833 & 0.00227 & 0.0791 & 0.0509 & 1.07 & 1.84 & 0.933 \\
\quad bn-mouse-brain-1 & 0.0847 & 0.00101 & 0.0846 & 0.0195 & 0.595 & 0.489 & 0.982 \\
\quad bn-macaque-rhesus-1 & 0.0550 & $8.11\!\times\!10^{-4}$ & 0.0584 & 0.0169 & 0.423 & 0.334 & 0.981 \\
\quad bn-mouse-kasthuri-v4 & 0.0828 & $5.32\!\times\!10^{-4}$ & 0.0832 & 0.0707 & 1.04 & 0.841 & 0.952 \\
\quad bn-mouse-retina-1 & 0.0709 & 0.00249 & 0.0684 & 0.0660 & 0.481 & 0.376 & 0.940 \\
\quad bn-fly-drosophila-1 & 0.0618 & 0.00143 & 0.0661 & 0.0394 & 0.629 & 0.405 & 0.964 \\
\hline
\multicolumn{8}{@{}l}{\mkpoly{cChemistry}{3}{90}\ \textit{Chemical compounds}} \\
\quad ENZYMES-g297 & 0.0200 & $2.49\!\times\!10^{-4}$ & 0.0207 & 0.00369 & 0.442 & 0.392 & 0.985 \\
\quad ENZYMES-g295 & 0.0295 & $6.27\!\times\!10^{-4}$ & 0.0288 & 0.0223 & 0.879 & 0.695 & 0.939 \\
\quad ENZYMES-g296 & 0.0241 & $8.26\!\times\!10^{-4}$ & 0.0218 & 0.00924 & 0.674 & 0.589 & 0.983 \\
\hline
\multicolumn{8}{@{}l}{\mkpoly{cEcology}{3}{-90}\ \textit{Ecological networks}} \\
\quad eco-foodweb-baydry$^{b}$ & 0.0529 & 0.00237 & 0.0438 & 0.0118 & 0.357 & 0.308 & 0.946 \\
\quad eco-foodweb-baywet$^{b}$ & 0.0629 & 0.00341 & 0.0825 & 0.0398 & 0.424 & 0.365 & 0.942 \\
\hline
\multicolumn{8}{@{}l}{\mkthindiamond{cEconomic}\ \textit{Economic networks}} \\
\quad econ-mbeacxc & 0.0588 & $9.29\!\times\!10^{-4}$ & 0.0581 & 0.0187 & 0.655 & 0.529 & 0.975 \\
\quad econ-psmigr1 & 0.0561 & $1.82\!\times\!10^{-4}$ & 0.0554 & 0.0153 & 0.750 & 0.493 & 0.986 \\
\hline
\multicolumn{8}{@{}l}{\mkdiamond{cSocial}\ \textit{Facebook networks}} \\
\quad socfb-Caltech36 & 0.0682 & 0.00123 & 0.0658 & 0.0185 & 0.511 & 0.397 & 0.977 \\
\quad socfb-Williams40 & 0.0476 & $5.05\!\times\!10^{-4}$ & 0.0486 & 0.0161 & 0.337 & 0.275 & 0.988 \\
\quad socfb-Mich67 & 0.0289 & 0.00154 & 0.0245 & 0.0131 & 0.223 & 0.170 & 0.953 \\
\quad socfb-MIT & 0.0683 & $3.73\!\times\!10^{-4}$ & 0.0669 & 0.0225 & 0.563 & 0.402 & 0.987 \\
\quad socfb-Dartmouth6 & 0.0361 & $2.47\!\times\!10^{-4}$ & 0.0357 & 0.0147 & 0.293 & 0.212 & 0.988 \\
\quad socfb-Duke14 & 0.0350 & $4.47\!\times\!10^{-4}$ & 0.0349 & 0.0144 & 0.295 & 0.206 & 0.984 \\
\hline
\multicolumn{8}{@{}l}{\mkcross{cInteraction}\ \textit{Interaction networks}} \\
\quad ia-infect-hyper & 0.131 & $4.87\!\times\!10^{-4}$ & 0.132 & 0.0141 & 0.967 & 0.782 & 0.991 \\
\quad ia-radoslaw-email$^{b}$ & 0.0751 & 0.00105 & 0.0812 & 0.0138 & 0.669 & 0.427 & 0.978 \\
\quad ia-primary-school & 0.0870 & 0.00101 & 0.0902 & 0.0554 & 0.577 & 0.485 & 0.957 \\
\quad ia-email-univ & 0.0784 & $6.69\!\times\!10^{-4}$ & 0.0795 & 0.0297 & 0.641 & 0.525 & 0.981 \\
\quad ia-reality & 0.101 & 0.00195 & 0.0996 & 0.282 & 0.725 & 1.09 & 0.879 \\
\hline\hline
\end{tabular}
\end{table*}

\addtocounter{table}{-1}
\begin{table*}[p]
\caption{(Continued.) Block scores.}
\centering
\scriptsize
\setlength{\tabcolsep}{3.5pt}
\renewcommand{\arraystretch}{0.72}
\begin{tabular}{@{}p{4.4cm}rrrrrrr@{}}
\hline\hline
Network & $\bar{\mathcal I}_{\rm real}$ & $s_{\rm block}$ & $\hat{\mathcal I}_{50}$ & $\hat{\mathcal S}_{50}$ & $\mathcal C_{\rm deg}$ & $\mathcal C_{\rm gnm}$ & $\bar{\mathcal I}_{\rm real}/\mathcal I_{\rm real}$ \\
\hline
\multicolumn{8}{@{}l}{\mkplus{cPower}\ \textit{Power grids}} \\
\quad power-eris1176 & 0.0369 & $2.06\!\times\!10^{-4}$ & 0.0366 & 0.0420 & 0.293 & 0.231 & 0.966 \\
\quad power-US-Grid & 0.00436 & $2.89\!\times\!10^{-5}$ & 0.00447 & 0.00507 & 0.0444 & 0.0413 & 0.921 \\
\quad power-bcspwr10 & 0.00633 & $6.18\!\times\!10^{-4}$ & 0.00484 & 0.00322 & 0.0550 & 0.0552 & 0.597 \\
\hline
\multicolumn{8}{@{}l}{\mkcircle{cRetweet}\ \textit{Retweet networks}} \\
\quad rt-twitter-copen & 0.0757 & $8.74\!\times\!10^{-4}$ & 0.0810 & 0.190 & 0.880 & 0.869 & 0.877 \\
\quad rt-occupywallst$^{a}$ & 0.177 & $2.69\!\times\!10^{-5}$ & 0.177 & 0.00735 & 0.989 & 2.42 & 0.993 \\
\quad rt-tcot$^{a}$ & 0.0697 & $3.82\!\times\!10^{-4}$ & 0.0707 & 0.0667 & 0.970 & 0.729 & 0.963 \\
\quad rt-libya$^{a}$ & 0.0679 & 0.00109 & 0.0654 & 0.177 & 0.899 & 0.817 & 0.832 \\
\quad rt-mittromney$^{a}$ & 0.0898 & $8.12\!\times\!10^{-4}$ & 0.0902 & 0.119 & 0.885 & 1.06 & 0.937 \\
\quad rt-lolgop$^{a}$ & 0.191 & $8.86\!\times\!10^{-6}$ & 0.191 & 0.00542 & 0.991 & 2.57 & 0.994 \\
\hline
\multicolumn{8}{@{}l}{\mkdiamond{cSocial}\ \textit{Social networks, online}} \\
\quad soc-wiki-Vote & 0.0519 & $3.02\!\times\!10^{-4}$ & 0.0519 & 0.0213 & 0.490 & 0.387 & 0.987 \\
\hline
\multicolumn{8}{@{}l}{\mkpoly{cTechnological}{8}{0}\ \textit{Technological networks}} \\
\quad tech-routers-rf & 0.0685 & $4.58\!\times\!10^{-4}$ & 0.0679 & 0.0386 & 0.588 & 0.493 & 0.975 \\
\quad tech-WHOIS & 0.0697 & $9.76\!\times\!10^{-4}$ & 0.0715 & 0.0501 & 0.543 & 0.426 & 0.972 \\
\hline
\multicolumn{8}{@{}l}{\mkpoly{cWeb}{6}{0}\ \textit{Web networks}} \\
\quad web-polblogs & 0.0579 & $4.31\!\times\!10^{-4}$ & 0.0562 & 0.0195 & 0.584 & 0.426 & 0.980 \\
\quad web-edu & 0.136 & $4.84\!\times\!10^{-5}$ & 0.137 & 0.0148 & 1.24 & 1.08 & 0.990 \\
\quad web-EPA & 0.0894 & $4.03\!\times\!10^{-4}$ & 0.0886 & 0.0543 & 0.803 & 0.699 & 0.980 \\
\quad web-spam & 0.0558 & $7.36\!\times\!10^{-4}$ & 0.0554 & 0.0190 & 0.452 & 0.346 & 0.965 \\
\hline
\multicolumn{8}{@{}l}{\mkcircle{cAsia}\ \textit{Asia road data}} \\
\quad Shenzhen & 0.0347 & $7.16\!\times\!10^{-4}$ & 0.0370 & 0.0641 & 1.01 & 0.910 & 0.918 \\
\quad Wuhan & 0.00567 & 0.00154 & 0.00402 & 0.00117 & 0.113 & 0.119 & 0.500 \\
\quad Guangzhou & 0.0153 & $5.20\!\times\!10^{-4}$ & 0.0136 & 0.00809 & 0.394 & 0.366 & 0.927 \\
\quad Jakarta & $2.07\!\times\!10^{-4}$ & $1.14\!\times\!10^{-6}$ & $2.04\!\times\!10^{-4}$ & $1.96\!\times\!10^{-5}$ & 0.00390 & 0.00440 & 0.989 \\
\quad Dhaka & 0.0446 & 0.00429 & 0.0619 & 0.434 & 1.24 & 1.19 & 0.653 \\
\quad Karachi & 0.00186 & 0.00180 & $5.76\!\times\!10^{-5}$ & $5.10\!\times\!10^{-6}$ & 0.0297 & 0.0331 & 0.162 \\
\quad Delhi & 0.00670 & 0.00103 & 0.00969 & 0.0435 & 0.137 & 0.155 & 0.703 \\
\quad Tehran & $2.12\!\times\!10^{-4}$ & $6.04\!\times\!10^{-5}$ & $3.22\!\times\!10^{-4}$ & $3.37\!\times\!10^{-4}$ & 0.00283 & 0.00357 & 0.869 \\
\quad Mumbai & 0.0210 & $4.27\!\times\!10^{-4}$ & 0.0236 & 0.0728 & 0.269 & 0.323 & 0.923 \\
\quad Nagoya & $3.60\!\times\!10^{-4}$ & $5.19\!\times\!10^{-6}$ & $3.38\!\times\!10^{-4}$ & $5.16\!\times\!10^{-5}$ & 0.00368 & 0.00431 & 0.992 \\
\quad Osaka$^{\dagger}$ & $1.54\!\times\!10^{-14}$ & $3.14\!\times\!10^{-16}$ & $1.57\!\times\!10^{-14}$ & $2.06\!\times\!10^{-24}$ & --- & --- & --- \\
\quad Beijing & $3.90\!\times\!10^{-6}$ & $5.54\!\times\!10^{-7}$ & $6.18\!\times\!10^{-6}$ & $2.44\!\times\!10^{-6}$ & $4.90\!\times\!10^{-5}$ & $5.91\!\times\!10^{-5}$ & 0.924 \\
\quad Seoul & 0.00274 & $9.05\!\times\!10^{-5}$ & 0.00212 & 0.00330 & 0.0305 & 0.0361 & 0.949 \\
\quad Manila & $1.28\!\times\!10^{-8}$ & $5.35\!\times\!10^{-11}$ & $1.26\!\times\!10^{-8}$ & $3.19\!\times\!10^{-13}$ & $1.71\!\times\!10^{-7}$ & $1.99\!\times\!10^{-7}$ & 0.994 \\
\quad Bangkok & 0.00113 & $5.78\!\times\!10^{-4}$ & 0.00401 & 0.0753 & 0.0163 & 0.0201 & 0.154 \\
\quad Taipei & $1.05\!\times\!10^{-9}$ & $2.37\!\times\!10^{-11}$ & $1.18\!\times\!10^{-9}$ & $2.10\!\times\!10^{-13}$ & $1.09\!\times\!10^{-8}$ & $1.31\!\times\!10^{-8}$ & 0.984 \\
\quad Hong Kong & 0.00842 & $1.24\!\times\!10^{-5}$ & 0.00839 & 0.00240 & 0.108 & 0.125 & 0.996 \\
\quad Tokyo & 0.00124 & $4.62\!\times\!10^{-5}$ & 0.00121 & 0.00474 & 0.0125 & 0.0149 & 0.887 \\
\quad Kolkata & $1.80\!\times\!10^{-4}$ & $2.49\!\times\!10^{-6}$ & $1.91\!\times\!10^{-4}$ & $6.22\!\times\!10^{-5}$ & 0.00211 & 0.00239 & 0.994 \\
\quad Shanghai & $8.56\!\times\!10^{-5}$ & $8.01\!\times\!10^{-7}$ & $8.68\!\times\!10^{-5}$ & $2.46\!\times\!10^{-5}$ & 0.00102 & 0.00118 & 0.994 \\
\hline
\multicolumn{8}{@{}l}{\mkcircle{cAfrica}\ \textit{Africa road data}} \\
\quad Kano & 0.0302 & $8.90\!\times\!10^{-4}$ & 0.0326 & 0.162 & 0.981 & 0.837 & 0.981 \\
\quad Abidjan & 0.00249 & 0.00110 & $1.48\!\times\!10^{-14}$ & $1.93\!\times\!10^{-25}$ & 0.0449 & 0.0515 & 0.577 \\
\quad Alexandria & 0.0164 & 0.00142 & 0.0136 & 0.00489 & 0.305 & 0.325 & 0.849 \\
\quad Pretoria$^{\dagger}$ & $1.99\!\times\!10^{-14}$ & $3.20\!\times\!10^{-16}$ & $2.03\!\times\!10^{-14}$ & $3.95\!\times\!10^{-25}$ & --- & --- & --- \\
\quad Lagos & 0.0603 & $4.86\!\times\!10^{-4}$ & 0.0582 & 0.173 & 1.06 & 1.06 & 0.967 \\
\quad Accra & 0.0355 & 0.00157 & 0.0385 & 0.122 & 0.685 & 0.716 & 0.815 \\
\quad Kinshasa & $2.21\!\times\!10^{-8}$ & $2.71\!\times\!10^{-10}$ & $2.26\!\times\!10^{-8}$ & $8.62\!\times\!10^{-13}$ & $2.60\!\times\!10^{-7}$ & $3.25\!\times\!10^{-7}$ & 0.972 \\
\quad Ibadan & 0.00453 & 0.00302 & $4.59\!\times\!10^{-6}$ & $3.49\!\times\!10^{-8}$ & 0.0808 & 0.0861 & 0.290 \\
\quad Dar Es Salaam & 0.00460 & $2.66\!\times\!10^{-4}$ & 0.00415 & 0.00126 & 0.0604 & 0.0736 & 0.787 \\
\quad Addis Ababa & 0.0228 & 0.00129 & 0.0210 & 0.0389 & 0.338 & 0.375 & 0.874 \\
\quad Johannesburg$^{\dagger}$ & $6.39\!\times\!10^{-15}$ & $1.13\!\times\!10^{-16}$ & $6.83\!\times\!10^{-15}$ & $5.26\!\times\!10^{-25}$ & --- & --- & --- \\
\quad Luanda & 0.0120 & $3.95\!\times\!10^{-4}$ & 0.0126 & 0.189 & 0.211 & 0.225 & 1.07 \\
\quad Durban & 0.0124 & $5.34\!\times\!10^{-4}$ & 0.0127 & 0.0224 & 0.180 & 0.212 & 0.935 \\
\quad Khartoum$^{\dagger}$ & $3.54\!\times\!10^{-15}$ & $2.19\!\times\!10^{-17}$ & $3.55\!\times\!10^{-15}$ & $9.70\!\times\!10^{-27}$ & --- & --- & --- \\
\quad Algiers & 0.00822 & $9.93\!\times\!10^{-4}$ & 0.00645 & 0.00572 & 0.134 & 0.139 & 0.773 \\
\quad Casablanca$^{\dagger}$ & $1.04\!\times\!10^{-14}$ & $1.49\!\times\!10^{-16}$ & $1.04\!\times\!10^{-14}$ & $7.99\!\times\!10^{-25}$ & --- & --- & --- \\
\quad Dakar & 0.00188 & 0.00166 & $2.14\!\times\!10^{-4}$ & $4.07\!\times\!10^{-5}$ & 0.0223 & 0.0260 & 0.309 \\
\quad Cairo & $3.46\!\times\!10^{-8}$ & $4.42\!\times\!10^{-10}$ & $3.61\!\times\!10^{-8}$ & $3.14\!\times\!10^{-10}$ & $4.12\!\times\!10^{-7}$ & $5.05\!\times\!10^{-7}$ & 0.988 \\
\quad Nairobi & $1.49\!\times\!10^{-4}$ & $6.44\!\times\!10^{-7}$ & $1.49\!\times\!10^{-4}$ & $1.77\!\times\!10^{-5}$ & 0.00221 & 0.00281 & 0.990 \\
\quad Cape Town & $3.02\!\times\!10^{-4}$ & $4.23\!\times\!10^{-5}$ & $4.33\!\times\!10^{-4}$ & $8.49\!\times\!10^{-4}$ & 0.00359 & 0.00427 & 0.847 \\
\quad Tunis & 0.0117 & 0.00291 & 0.0264 & 0.172 & 0.145 & 0.169 & 0.504 \\
\hline\hline
\end{tabular}
\end{table*}

\addtocounter{table}{-1}
\begin{table*}[p]
\caption{(Continued.) Block scores.}
\centering
\scriptsize
\setlength{\tabcolsep}{3.5pt}
\renewcommand{\arraystretch}{0.72}
\begin{tabular}{@{}p{4.4cm}rrrrrrr@{}}
\hline\hline
Network & $\bar{\mathcal I}_{\rm real}$ & $s_{\rm block}$ & $\hat{\mathcal I}_{50}$ & $\hat{\mathcal S}_{50}$ & $\mathcal C_{\rm deg}$ & $\mathcal C_{\rm gnm}$ & $\bar{\mathcal I}_{\rm real}/\mathcal I_{\rm real}$ \\
\hline
\multicolumn{8}{@{}l}{\mkcircle{cEurope}\ \textit{Europe road data}} \\
\quad Lyon & 0.00604 & $9.38\!\times\!10^{-4}$ & 0.00724 & 0.0131 & 0.0828 & 0.0913 & 0.610 \\
\quad Marseille & 0.00541 & $2.06\!\times\!10^{-4}$ & 0.00592 & 0.0163 & 0.0652 & 0.0803 & 0.873 \\
\quad Naples & 0.00358 & $4.56\!\times\!10^{-4}$ & 0.00375 & 0.0196 & 0.0483 & 0.0554 & 0.721 \\
\quad Bucharest & $2.03\!\times\!10^{-4}$ & $2.48\!\times\!10^{-5}$ & $2.22\!\times\!10^{-4}$ & $5.24\!\times\!10^{-4}$ & 0.00261 & 0.00310 & 0.913 \\
\quad Budapest & 0.00324 & $9.42\!\times\!10^{-4}$ & 0.00262 & 0.00911 & 0.0412 & 0.0520 & 0.479 \\
\quad Barcelona & 0.00439 & $2.08\!\times\!10^{-4}$ & 0.00413 & 0.00390 & 0.0583 & 0.0718 & 0.859 \\
\quad Sofia & $3.34\!\times\!10^{-6}$ & $2.22\!\times\!10^{-7}$ & $3.23\!\times\!10^{-6}$ & $3.04\!\times\!10^{-6}$ & $4.18\!\times\!10^{-5}$ & $5.54\!\times\!10^{-5}$ & 0.910 \\
\quad Milan & 0.00243 & $6.45\!\times\!10^{-5}$ & 0.00229 & 0.00959 & 0.0324 & 0.0388 & 0.863 \\
\quad Vienna & 0.0191 & $6.95\!\times\!10^{-4}$ & 0.0175 & 0.0387 & 0.245 & 0.308 & 0.867 \\
\quad Rome & $2.12\!\times\!10^{-4}$ & $1.05\!\times\!10^{-5}$ & $2.05\!\times\!10^{-4}$ & $1.95\!\times\!10^{-4}$ & 0.00304 & 0.00374 & 0.967 \\
\quad Valencia & 0.00479 & $4.80\!\times\!10^{-5}$ & 0.00458 & 0.00217 & 0.0567 & 0.0694 & 0.975 \\
\quad Hamburg & 0.00486 & 0.00129 & 0.00241 & 0.00454 & 0.0653 & 0.0751 & 0.355 \\
\quad Madrid & 0.00303 & $3.38\!\times\!10^{-4}$ & 0.00422 & 0.0333 & 0.0361 & 0.0436 & 0.500 \\
\quad Warsaw & 0.00571 & $9.42\!\times\!10^{-4}$ & 0.00475 & 0.0189 & 0.0745 & 0.0932 & 0.477 \\
\quad Prague & 0.0127 & $1.34\!\times\!10^{-4}$ & 0.0126 & 0.0171 & 0.176 & 0.217 & 0.967 \\
\quad London & $4.49\!\times\!10^{-4}$ & $3.43\!\times\!10^{-6}$ & $4.44\!\times\!10^{-4}$ & $9.76\!\times\!10^{-5}$ & 0.00574 & 0.00650 & 0.992 \\
\quad Berlin & $9.86\!\times\!10^{-4}$ & $1.29\!\times\!10^{-5}$ & $9.72\!\times\!10^{-4}$ & $3.27\!\times\!10^{-4}$ & 0.0123 & 0.0159 & 0.928 \\
\quad Brussels & $7.44\!\times\!10^{-7}$ & $9.90\!\times\!10^{-9}$ & $7.43\!\times\!10^{-7}$ & $6.95\!\times\!10^{-8}$ & $9.14\!\times\!10^{-6}$ & $1.10\!\times\!10^{-5}$ & 0.987 \\
\quad Paris & $8.29\!\times\!10^{-4}$ & $5.10\!\times\!10^{-6}$ & $8.28\!\times\!10^{-4}$ & $6.68\!\times\!10^{-4}$ & 0.0134 & 0.0159 & 0.973 \\
\quad Munich & 0.00861 & $9.11\!\times\!10^{-5}$ & 0.00879 & 0.0181 & 0.104 & 0.123 & 0.985 \\
\hline
\multicolumn{8}{@{}l}{\mkcircle{cLatinAmerica}\ \textit{Latin America road data}} \\
\quad Recife & 0.0207 & $1.42\!\times\!10^{-4}$ & 0.0207 & 0.00930 & 0.611 & 0.618 & 0.984 \\
\quad Maracaibo & 0.00235 & 0.00117 & $9.73\!\times\!10^{-5}$ & $8.16\!\times\!10^{-7}$ & 0.0342 & 0.0392 & 0.574 \\
\quad Rio de Janeiro & 0.0280 & 0.00122 & 0.0290 & 0.0701 & 0.457 & 0.518 & 0.918 \\
\quad Fortaleza & 0.0139 & $5.68\!\times\!10^{-4}$ & 0.0111 & 0.0439 & 0.184 & 0.211 & 0.917 \\
\quad Caracas & 0.00161 & 0.00104 & 0.0110 & 0.0765 & 0.0214 & 0.0239 & 0.453 \\
\quad Sao Paulo & 0.00789 & 0.00181 & 0.00775 & 0.0425 & 0.111 & 0.126 & 0.538 \\
\quad Monterrey & 0.00226 & $1.06\!\times\!10^{-4}$ & 0.00221 & 0.00229 & 0.0253 & 0.0294 & 0.929 \\
\quad Brasilia & 0.0185 & 0.00172 & 0.0184 & 0.0695 & 0.354 & 0.397 & 0.660 \\
\quad Buenos Aires & $5.18\!\times\!10^{-4}$ & $2.23\!\times\!10^{-5}$ & $5.46\!\times\!10^{-4}$ & $2.46\!\times\!10^{-4}$ & 0.00626 & 0.00701 & 0.952 \\
\quad Santiago & 0.00285 & $1.67\!\times\!10^{-5}$ & 0.00286 & 0.00118 & 0.0432 & 0.0526 & 0.998 \\
\quad Lima & 0.00394 & $9.42\!\times\!10^{-4}$ & 0.00320 & 0.00191 & 0.0491 & 0.0586 & 0.471 \\
\quad Santo Domingo & 0.00144 & $3.49\!\times\!10^{-4}$ & 0.00106 & 0.00160 & 0.0203 & 0.0227 & 0.507 \\
\quad Porto Alegre & $6.00\!\times\!10^{-4}$ & $1.17\!\times\!10^{-5}$ & $6.15\!\times\!10^{-4}$ & $4.99\!\times\!10^{-4}$ & 0.00892 & 0.0101 & 0.958 \\
\quad Mexico City$^{\dagger}$ & $6.58\!\times\!10^{-15}$ & $4.60\!\times\!10^{-17}$ & $6.80\!\times\!10^{-15}$ & $7.23\!\times\!10^{-26}$ & --- & --- & --- \\
\quad Belo Horizonte & 0.0130 & 0.00178 & 0.0164 & 0.116 & 0.164 & 0.196 & 0.617 \\
\quad Medellin & 0.00342 & 0.00174 & $8.08\!\times\!10^{-4}$ & $5.81\!\times\!10^{-4}$ & 0.0431 & 0.0509 & 0.336 \\
\quad Guayaquil$^{\dagger}$ & $5.43\!\times\!10^{-15}$ & $6.99\!\times\!10^{-17}$ & $5.58\!\times\!10^{-15}$ & $2.81\!\times\!10^{-25}$ & --- & --- & --- \\
\quad Guadalajara & $2.09\!\times\!10^{-6}$ & $3.50\!\times\!10^{-8}$ & $2.25\!\times\!10^{-6}$ & $9.88\!\times\!10^{-8}$ & $2.21\!\times\!10^{-5}$ & $2.65\!\times\!10^{-5}$ & 0.986 \\
\quad Bogota & $3.89\!\times\!10^{-5}$ & $8.60\!\times\!10^{-7}$ & $3.68\!\times\!10^{-5}$ & $1.41\!\times\!10^{-6}$ & $5.03\!\times\!10^{-4}$ & $5.38\!\times\!10^{-4}$ & 0.985 \\
\quad Salvador & $2.81\!\times\!10^{-7}$ & $5.25\!\times\!10^{-9}$ & $2.60\!\times\!10^{-7}$ & $1.12\!\times\!10^{-8}$ & $4.21\!\times\!10^{-6}$ & $4.92\!\times\!10^{-6}$ & 0.992 \\
\hline
\multicolumn{8}{@{}l}{\mkcircle{cUS}\ \textit{United States road data}} \\
\quad Dallas & 0.00620 & 0.00179 & 0.0118 & 0.0553 & 0.0739 & 0.0877 & 0.639 \\
\quad Los Angeles & 0.00327 & 0.00155 & $6.65\!\times\!10^{-14}$ & $1.55\!\times\!10^{-23}$ & 0.0396 & 0.0434 & 0.179 \\
\quad Memphis & 0.00307 & $9.79\!\times\!10^{-4}$ & 0.00166 & 0.00108 & 0.0482 & 0.0522 & 0.672 \\
\quad Fort Worth & $2.13\!\times\!10^{-4}$ & $1.01\!\times\!10^{-5}$ & $2.25\!\times\!10^{-4}$ & $4.77\!\times\!10^{-5}$ & 0.00241 & 0.00280 & 0.971 \\
\quad El Paso & 0.0256 & $4.14\!\times\!10^{-4}$ & 0.0285 & 0.0548 & 0.292 & 0.347 & 0.934 \\
\quad Charlotte & 0.00123 & $5.30\!\times\!10^{-4}$ & 0.00490 & 0.0216 & 0.0176 & 0.0200 & 0.498 \\
\quad San Jose & 0.00274 & $1.87\!\times\!10^{-4}$ & 0.00294 & 0.00709 & 0.0406 & 0.0458 & 0.579 \\
\quad Jacksonville & 0.0142 & $7.36\!\times\!10^{-4}$ & 0.0131 & 0.0191 & 0.189 & 0.234 & 0.837 \\
\quad New York & 0.00162 & 0.00162 & $2.77\!\times\!10^{-7}$ & $2.46\!\times\!10^{-9}$ & 0.0211 & 0.0250 & 0.277 \\
\quad Columbus & 0.00280 & $4.19\!\times\!10^{-5}$ & 0.00280 & 0.00280 & 0.0315 & 0.0359 & 0.967 \\
\quad Houston & $3.68\!\times\!10^{-6}$ & $6.00\!\times\!10^{-8}$ & $3.59\!\times\!10^{-6}$ & $7.73\!\times\!10^{-8}$ & $4.47\!\times\!10^{-5}$ & $4.98\!\times\!10^{-5}$ & 0.986 \\
\quad San Francisco & 0.00401 & $3.84\!\times\!10^{-4}$ & 0.00520 & 0.0260 & 0.0506 & 0.0566 & 0.638 \\
\quad Indianapolis & 0.00455 & 0.00148 & $1.64\!\times\!10^{-4}$ & $6.79\!\times\!10^{-4}$ & 0.0562 & 0.0678 & 0.386 \\
\quad Philadelphia & $3.69\!\times\!10^{-7}$ & $9.45\!\times\!10^{-9}$ & $3.51\!\times\!10^{-7}$ & $3.08\!\times\!10^{-9}$ & $3.90\!\times\!10^{-6}$ & $4.70\!\times\!10^{-6}$ & 0.990 \\
\quad Chicago & 0.00357 & $5.13\!\times\!10^{-5}$ & 0.00371 & 0.00173 & 0.0460 & 0.0572 & 0.985 \\
\quad San Diego & 0.0234 & $5.13\!\times\!10^{-5}$ & 0.0234 & 0.0140 & 0.348 & 0.418 & 0.981 \\
\quad San Antonio & 0.0466 & $1.75\!\times\!10^{-4}$ & 0.0470 & 0.0417 & 0.702 & 0.793 & 0.993 \\
\quad Austin & 0.0129 & $1.04\!\times\!10^{-4}$ & 0.0131 & 0.00636 & 0.181 & 0.214 & 0.995 \\
\quad Detroit & $6.11\!\times\!10^{-4}$ & $1.36\!\times\!10^{-5}$ & $6.58\!\times\!10^{-4}$ & $7.83\!\times\!10^{-4}$ & 0.00863 & 0.0106 & 0.946 \\
\quad Phoenix & 0.0141 & 0.00159 & 0.0195 & 0.124 & 0.223 & 0.244 & 0.701 \\
\hline
\multicolumn{8}{@{}l}{\mkcircle{cRoadOther}\ \textit{State road network}} \\
\quad road-minnesota & $7.71\!\times\!10^{-8}$ & $2.59\!\times\!10^{-9}$ & $8.31\!\times\!10^{-8}$ & $1.56\!\times\!10^{-8}$ & $7.80\!\times\!10^{-7}$ & $8.05\!\times\!10^{-7}$ & 0.990 \\
\hline\hline
\end{tabular}
\end{table*}

\begin{table*}[!t]
\caption{Block-model nulls for the 63 non-road networks, grouped by category and ordered by $N$ within each category. $B$ and $B_{\rm dc}$ are the numbers of blocks of the lowest level of the nested stochastic block model without and with degree correction. $\bar{\mathcal I}_{\rm real}$, $\langle\mathcal I\rangle_{\rm gnm}$, and $\langle\mathcal I\rangle_{\rm deg}$ are those of Table~\ref{tab:block-audit} ($R=50$); $\langle\mathcal I\rangle_{\rm sbm}$ and $\langle\mathcal I\rangle_{\rm dcsbm}$ are means over $R=10$ realizations of $M=50$ runs each ($R=5$ for rt-lolgop and rt-mittromney; the last column gives the number used for each network). $\mathcal C_{\rm sbm}=\bar{\mathcal I}_{\rm real}/\langle\mathcal I\rangle_{\rm sbm}$ and $\mathcal C_{\rm dcsbm}=\bar{\mathcal I}_{\rm real}/\langle\mathcal I\rangle_{\rm dcsbm}$. $\langle\mathcal I\rangle_{\rm clu}$ is the mean over $R=10$ realizations of the clustering-matched null (Sec.~\ref{sm:null-models}), and $\mathcal C_{\rm clu}=\bar{\mathcal I}_{\rm real}/\langle\mathcal I\rangle_{\rm clu}$; $\S$ marks networks for which not all realizations reached the clustering target. A dash marks a partition with a single block, for which the block-model null coincides with the ER-derived or the degree-preserving null. Input conventions are those of Tables~\ref{tab:real-orig} and \ref{tab:real-added}; for the Chilean grid (reduced), the real-network runs and the block-model nulls use unit edge lengths, so that its $\mathcal C>1$ does not come from a mismatch of edge lengths. For inf-USAir97 and ia-primary-school, the block-model nulls use the edge lengths of Table~\ref{tab:ell} ($\ell_{uv}=w$ and $\ell_{uv}=1$, respectively), as do the other columns.}
\label{tab:sbm-null}
\centering
\scriptsize
\setlength{\tabcolsep}{3pt}\renewcommand{\arraystretch}{0.86}
\begin{ruledtabular}
\begin{tabular}{lrrrrrrrrrrrrc}
Network & $N$ & $B$ & $B_{\rm dc}$ & $\bar{\mathcal I}_{\rm real}$ & $\langle\mathcal I\rangle_{\rm gnm}$ & $\langle\mathcal I\rangle_{\rm sbm}$ & $\langle\mathcal I\rangle_{\rm deg}$ & $\langle\mathcal I\rangle_{\rm dcsbm}$ & $\mathcal C_{\rm sbm}$ & $\mathcal C_{\rm dcsbm}$ & $\langle\mathcal I\rangle_{\rm clu}$ & $\mathcal C_{\rm clu}$ & $R$\\
\hline
\multicolumn{14}{@{}l}{\mkdiamond{cSocial}\ \textit{Social networks}} \\
\quad fb-pages-food & 620 & 29 & 19 & 0.0605 & 0.134 & 0.0488 & 0.100 & 0.0530 & 1.24 & 1.14 & 0.0830 & 0.73 & 10/10 \\
\quad socfb-Caltech36 & 762 & 54 & 43 & 0.0682 & 0.172 & 0.0765 & 0.133 & 0.0758 & 0.89 & 0.90 & 0.0904 & 0.75 & 10/10 \\
\quad soc-wiki-Vote & 889 & 27 & 11 & 0.0519 & 0.134 & 0.0625 & 0.106 & 0.0608 & 0.83 & 0.85 & 0.106 & 0.49 & 10/10 \\
\quad soc-hamsterster & 2000 & 222 & 176 & 0.0722 & 0.161 & 0.0756 & 0.126 & 0.0748 & 0.96 & 0.97 & 0.0914 & 0.79 & 9/10 \\
\quad socfb-Williams40 & 2788 & 249 & 172 & 0.0476 & 0.173 & 0.0520 & 0.141 & 0.0513 & 0.92 & 0.93 & 0.0987 & 0.48 & 10/10 \\
\quad socfb-Mich67 & 3745 & 318 & 261 & 0.0289 & 0.170 & 0.0431 & 0.130 & 0.0380 & 0.67 & 0.76 & 0.0967 & 0.30 & 10/10 \\
\quad fb-pages-tvshow & 3892 & 195 & 152 & 0.0743 & 0.152 & 0.0700 & 0.124 & 0.0741 & 1.06 & 1.00 & 0.0961 & 0.77 & 10/10 \\
\quad soc-advogato & 5054 & 118 & 99 & 0.0853 & 0.161 & 0.0919 & 0.113 & 0.0881 & 0.93 & 0.97 & 0.103 & 0.83 & 10/10 \\
\quad fb-pages-politician & 5908 & 302 & 204 & 0.0764 & 0.163 & 0.0817 & 0.127 & 0.0788 & 0.94 & 0.97 & 0.0972 & 0.79 & 10/10 \\
\quad socfb-MIT & 6402 & 496 & 402 & 0.0683 & 0.170 & 0.0689 & 0.121 & 0.0699 & 0.99 & 0.98 & 0.0927 & 0.74 & 10/10 \\
\quad fb-pages-government & 7057 & 446 & 308 & 0.0636 & 0.167 & 0.0676 & 0.128 & 0.0675 & 0.94 & 0.94 & 0.0949 & 0.67 & 10/10 \\
\quad soc-wiki-elec & 7066 & 169 & 121 & 0.0778 & 0.171 & 0.0797 & 0.101 & 0.0793 & 0.98 & 0.98 & 0.0948 & 0.82 & 10/10 \\
\quad socfb-Dartmouth6 & 7677 & 526 & 361 & 0.0361 & 0.170 & 0.0370 & 0.123 & 0.0384 & 0.97 & 0.94 & 0.0945 & 0.38 & 10/10 \\
\quad socfb-Duke14 & 9885 & 788 & 660 & 0.0350 & 0.170 & 0.0367 & 0.119 & 0.0368 & 0.95 & 0.95 & 0.0941 & 0.37 & 10/10 \\
\hline
\multicolumn{14}{@{}l}{\mkstar{cBrain}\ \textit{Brain networks}} \\
\quad bn-mouse-vis-cortex-2 & 193 & 3 & 2 & 0.0833 & 0.0453 & 0.0817 & 0.0776 & 0.0797 & 1.02 & 1.05 & 0.0921 & 0.90 & 10/10 \\
\quad bn-mouse-brain-1 & 213 & 5 & 1 & 0.0847 & 0.173 & 0.118 & 0.142 & --- & 0.72 & --- & 0.138 & 0.61 & 10/--- \\
\quad bn-macaque-rhesus-1 & 242 & 22 & 18 & 0.0550 & 0.165 & 0.0661 & 0.130 & 0.0463 & 0.83 & 1.19 & 0.0885 & 0.62 & 10/10 \\
\quad bn-mouse-kasthuri-v4 & 987 & 6 & 2 & 0.0828 & 0.0984 & 0.104 & 0.0797 & 0.107 & 0.79 & 0.77 & 0.0908 & 0.91 & 10/10 \\
\quad bn-mouse-retina-1 & 1076 & 92 & 78 & 0.0709 & 0.188 & 0.0912 & 0.147 & 0.0757 & 0.78 & 0.94 & 0.0861 & 0.82 & 10/10 \\
\quad bn-fly-drosophila-1 & 1770 & 48 & 30 & 0.0618 & 0.153 & 0.0626 & 0.0984 & 0.0655 & 0.99 & 0.94 & 0.0984 & 0.63 & 7/10 \\
\hline
\multicolumn{14}{@{}l}{\mkplus{cPower}\ \textit{Power grids}} \\
\quad Chilean grid (reduced) & 218 & 13 & 11 & 0.0522 & 0.107 & 0.0426 & 0.0955 & 0.0457 & 1.23 & 1.14 & 0.0500 & 1.04 & 10/10 \\
\quad Chilean grid (no tap) & 280 & 4 & 2 & 0.0115 & 0.0450 & 0.0382 & 0.0460 & 0.0368 & 0.30 & 0.31 & 0.0473 & 0.24 & 10/10 \\
\quad Chilean grid (with tap) & 304 & 3 & 2 & 0.0110 & 0.0440 & 0.0343 & 0.0463 & 0.0397 & 0.32 & 0.28 & 0.0470 & 0.23 & 10/10 \\
\quad power-eris1176 & 1174 & 47 & 37 & 0.0369 & 0.160 & 0.0382 & 0.126 & 0.0591 & 0.97 & 0.63 & 0.0724$^{\S}$ & 0.51 & 10/10 \\
\quad power-US-Grid & 4941 & 24 & 18 & 0.00436 & 0.106 & 0.0438 & 0.0982 & 0.0514 & 0.10 & 0.08 & 0.0864 & 0.05 & 10/10 \\
\quad power-bcspwr10 & 5300 & 57 & 44 & 0.00633 & 0.115 & 0.00527 & 0.115 & 0.0163 & 1.20 & 0.39 & 0.110 & 0.06 & 10/10 \\
\hline
\multicolumn{14}{@{}l}{\mkcircle{cRetweet}\ \textit{Retweet networks}} \\
\quad rt-twitter-copen & 761 & 3 & 2 & 0.0757 & 0.0871 & 0.0831 & 0.0861 & 0.0871 & 0.91 & 0.87 & 0.0893 & 0.85 & 10/10 \\
\quad rt-occupywallst & 3609 & 4 & 3 & 0.177 & 0.0729 & 0.176 & 0.179 & 0.175 & 1.01 & 1.01 & 0.176 & 1.00 & 10/10 \\
\quad rt-tcot & 4546 & 7 & 2 & 0.0697 & 0.0956 & 0.0755 & 0.0719 & 0.0799 & 0.92 & 0.87 & 0.0830 & 0.84 & 10/10 \\
\quad rt-libya & 5066 & 10 & 3 & 0.0679 & 0.0831 & 0.0777 & 0.0755 & 0.0776 & 0.87 & 0.88 & 0.0797 & 0.85 & 10/10 \\
\quad rt-mittromney & 7974 & 6 & 3 & 0.0898 & 0.0848 & 0.101 & 0.102 & 0.0963 & 0.89 & 0.93 & 0.0918 & 0.98 & 5/5 \\
\quad rt-lolgop & 9763 & 4 & 5 & 0.191 & 0.0743 & 0.191 & 0.193 & 0.191 & 1.00 & 1.00 & 0.191 & 1.00 & 5/5 \\
\hline
\multicolumn{14}{@{}l}{\mkcross{cInteraction}\ \textit{Interaction networks}} \\
\quad ia-infect-hyper & 113 & 4 & 1 & 0.131 & 0.168 & 0.138 & 0.136 & --- & 0.96 & --- & 0.132 & 0.99 & 10/--- \\
\quad ia-radoslaw-email & 167 & 9 & 5 & 0.0751 & 0.176 & 0.102 & 0.112 & 0.101 & 0.74 & 0.74 & 0.108 & 0.70 & 10/10 \\
\quad ia-primary-school & 242 & 22 & 19 & 0.0870 & 0.179 & 0.104 & 0.151 & 0.0972 & 0.84 & 0.89 & 0.0489 & 1.78 & 10/10 \\
\quad ia-email-univ & 1133 & 44 & 28 & 0.0784 & 0.149 & 0.0801 & 0.122 & 0.0804 & 0.98 & 0.97 & 0.101 & 0.77 & 10/10 \\
\quad ia-reality & 6809 & 8 & 2 & 0.101 & 0.0927 & 0.133 & 0.139 & 0.141 & 0.76 & 0.72 & 0.155 & 0.65 & 10/10 \\
\end{tabular}
\end{ruledtabular}
\end{table*}

\begin{table*}[!t]
\addtocounter{table}{-1}
\caption{(Continued.)}
\centering
\scriptsize
\setlength{\tabcolsep}{3pt}\renewcommand{\arraystretch}{0.86}
\begin{ruledtabular}
\begin{tabular}{lrrrrrrrrrrrrc}
Network & $N$ & $B$ & $B_{\rm dc}$ & $\bar{\mathcal I}_{\rm real}$ & $\langle\mathcal I\rangle_{\rm gnm}$ & $\langle\mathcal I\rangle_{\rm sbm}$ & $\langle\mathcal I\rangle_{\rm deg}$ & $\langle\mathcal I\rangle_{\rm dcsbm}$ & $\mathcal C_{\rm sbm}$ & $\mathcal C_{\rm dcsbm}$ & $\langle\mathcal I\rangle_{\rm clu}$ & $\mathcal C_{\rm clu}$ & $R$\\
\hline
\multicolumn{14}{@{}l}{\mkpoly{cBiological}{5}{0}\ \textit{Biological networks}} \\
\quad bio-celegans & 453 & 25 & 16 & 0.0669 & 0.142 & 0.0716 & 0.0989 & 0.0726 & 0.93 & 0.92 & 0.0873 & 0.77 & 10/10 \\
\quad bio-SC-LC & 1999 & 152 & 119 & 0.0838 & 0.162 & 0.0908 & 0.123 & 0.0866 & 0.92 & 0.97 & 0.0918 & 0.91 & 10/10 \\
\quad bio-WormNet-v3 & 2274 & 229 & 224 & 0.0569 & 0.172 & 0.0559 & 0.141 & 0.0575 & 1.02 & 0.99 & 0.0893$^{\S}$ & 0.64 & 10/10 \\
\quad bio-DM-CX & 4032 & 245 & 203 & 0.00891 & 0.159 & 0.00942 & 0.114 & 0.00856 & 0.95 & 1.04 & 0.0784 & 0.11 & 10/10 \\
\hline
\multicolumn{14}{@{}l}{\mksquare{cCollaboration}\ \textit{Collaboration networks}} \\
\quad ca-sandi auths & 81 & 1 & 1 & 0.0470 & 0.0575 & --- & 0.0592 & --- & --- & --- & 0.0557 & 0.84 & ---/--- \\
\quad ca-netscience & 352 & 15 & 13 & 0.0183 & 0.102 & 0.0233 & 0.0891 & 0.0233 & 0.79 & 0.79 & 0.0800 & 0.23 & 10/10 \\
\quad ca-GrQc & 4057 & 54 & 66 & 0.0915 & 0.144 & 0.0970 & 0.123 & 0.0932 & 0.94 & 0.98 & 0.124 & 0.74 & 10/10 \\
\quad ca-Erdos992 & 5026 & 14 & 12 & 0.0668 & 0.111 & 0.132 & 0.123 & 0.126 & 0.50 & 0.53 & 0.128 & 0.52 & 10/10 \\
\hline
\multicolumn{14}{@{}l}{\mkpoly{cWeb}{6}{0}\ \textit{Web networks}} \\
\quad web-polblogs & 643 & 18 & 10 & 0.0579 & 0.136 & 0.0599 & 0.0992 & 0.0640 & 0.97 & 0.90 & 0.0918 & 0.63 & 10/10 \\
\quad web-edu & 3031 & 112 & 59 & 0.136 & 0.126 & 0.107 & 0.110 & 0.124 & 1.27 & 1.10 & 0.0812 & 1.67 & 10/10 \\
\quad web-EPA & 4253 & 75 & 46 & 0.0894 & 0.128 & 0.0860 & 0.111 & 0.109 & 1.04 & 0.82 & 0.115 & 0.78 & 10/10 \\
\quad web-spam & 4767 & 218 & 114 & 0.0558 & 0.161 & 0.0672 & 0.123 & 0.0582 & 0.83 & 0.96 & 0.0910 & 0.61 & 10/10 \\
\hline
\multicolumn{14}{@{}l}{\mkpoly{cChemistry}{3}{90}\ \textit{Chemical compounds}} \\
\quad ENZYMES-g297 & 121 & 1 & 2 & 0.0200 & 0.0511 & --- & 0.0453 & 0.0410 & --- & 0.49 & 0.0436 & 0.46 & ---/10 \\
\quad ENZYMES-g295 & 123 & 1 & 1 & 0.0295 & 0.0425 & --- & 0.0336 & --- & --- & --- & 0.0320 & 0.92 & ---/--- \\
\quad ENZYMES-g296 & 125 & 1 & 1 & 0.0241 & 0.0410 & --- & 0.0358 & --- & --- & --- & 0.0431 & 0.56 & ---/--- \\
\hline
\multicolumn{14}{@{}l}{\mkpoly{cEcology}{3}{-90}\ \textit{Ecological networks}} \\
\quad eco-foodweb-baydry & 128 & 19 & 17 & 0.0529 & 0.172 & 0.0877 & 0.148 & 0.0912 & 0.60 & 0.58 & 0.151 & 0.35 & 10/10 \\
\quad eco-foodweb-baywet & 128 & 22 & 15 & 0.0629 & 0.172 & 0.0834 & 0.148 & 0.104 & 0.75 & 0.60 & 0.150 & 0.42 & 10/10 \\
\hline
\multicolumn{14}{@{}l}{\mkpoly{cTransportation}{3}{180}\ \textit{Transportation, airport}} \\
\quad US airports (2010) & 1572 & 57 & 39 & 0.0198 & 0.0963 & 0.0224 & 0.0274 & 0.0215 & 0.88 & 0.92 & 0.0275 & 0.72 & 7/10 \\
\quad Openflights airports (2010) & 2905 & 126 & 78 & 0.0414 & 0.137 & 0.0457 & 0.0896 & 0.0376 & 0.91 & 1.10 & 0.0744 & 0.56 & 10/10 \\
\quad Global air network (2023) & 3231 & 129 & 88 & 0.0523 & 0.132 & 0.0387 & 0.0812 & 0.0384 & 1.35 & 1.36 & 0.0678 & 0.77 & 10/10 \\
\hline
\multicolumn{14}{@{}l}{\mkthindiamond{cEconomic}\ \textit{Economic networks}} \\
\quad econ-mbeacxc & 487 & 36 & 29 & 0.0588 & 0.111 & 0.0928 & 0.0898 & 0.0893 & 0.63 & 0.66 & 0.0881 & 0.67 & 10/10 \\
\quad econ-psmigr1 & 3140 & 147 & 107 & 0.0561 & 0.114 & 0.0745 & 0.0749 & 0.0695 & 0.75 & 0.81 & 0.0728 & 0.77 & 10/10 \\
\hline
\multicolumn{14}{@{}l}{\mkpoly{cInfrastructure}{3}{0}\ \textit{Infrastructure networks}} \\
\quad inf-USAir97 & 332 & 20 & 16 & 0.00905 & 0.0919 & 0.0470 & 0.0491 & 0.0456 & 0.19 & 0.20 & 0.0449 & 0.20 & 10/10 \\
\quad inf-euroroad & 1039 & 4 & 2 & 0.0236 & 0.0821 & 0.0292 & 0.0772 & 0.0647 & 0.81 & 0.36 & 0.0762 & 0.31 & 10/10 \\
\hline
\multicolumn{14}{@{}l}{\mkpoly{cTechnological}{8}{0}\ \textit{Technological networks}} \\
\quad tech-routers-rf & 2113 & 64 & 40 & 0.0685 & 0.139 & 0.0729 & 0.117 & 0.0716 & 0.94 & 0.96 & 0.0933 & 0.73 & 10/10 \\
\quad tech-WHOIS & 7476 & 198 & 157 & 0.0697 & 0.164 & 0.0711 & 0.128 & 0.0704 & 0.98 & 0.99 & 0.0861 & 0.81 & 10/10 \\
\end{tabular}
\end{ruledtabular}
\end{table*}

\begin{table*}[!t]
\caption{Intra- and inter-module scatter for the 63 non-road networks, grouped and ordered as in Table~\ref{tab:sbm-null}. We label node pairs by the partition of Table~\ref{tab:sbm-null}: the $B$ blocks of the nested SBM for the ER-derived (gnm), SBM, and real columns on the left, and the $B_{\rm dc}$ blocks of the nested DC-SBM for the degree-preserving (deg), DC-SBM, and real columns on the right. $\mathcal I_{\rm inter}$ and $\mathcal I_{\rm intra}$ are the means of $r_{ij}$ over inter- and intra-module pairs, from the first $M=50$ terminal configurations for the real network and averaged over $R$ realizations of $M=50$ terminal configurations for each null. A dash marks a single-block partition. Null entries are means over $R=5$ realizations, and we give them only when all five are finished.}
\label{tab:intra-inter}
\centering
\scriptsize
\setlength{\tabcolsep}{2.5pt}\renewcommand{\arraystretch}{0.86}
\begin{ruledtabular}
\begin{tabular}{lrrrrrrrrrrrrrrr}
 & & & & \multicolumn{3}{c}{$\mathcal I_{\rm inter}$ ($B$)} & \multicolumn{3}{c}{$\mathcal I_{\rm intra}$ ($B$)} & \multicolumn{3}{c}{$\mathcal I_{\rm inter}$ ($B_{\rm dc}$)} & \multicolumn{3}{c}{$\mathcal I_{\rm intra}$ ($B_{\rm dc}$)}\\
Network & $N$ & $B$ & $B_{\rm dc}$ & gnm & SBM & real & gnm & SBM & real & deg & DC-SBM & real & deg & DC-SBM & real \\
\hline
\multicolumn{16}{@{}l}{\mkdiamond{cSocial}\ \textit{Social networks}} \\
\quad fb-pages-food & 620 & 29 & 19 & 0.138 & 0.031 & 0.048 & 0.139 & 0.206 & 0.205 & 0.100 & 0.044 & 0.046 & 0.108 & 0.197 & 0.199 \\
\quad socfb-Caltech36 & 762 & 54 & 43 & 0.172 & 0.068 & 0.063 & 0.172 & 0.291 & 0.177 & 0.133 & 0.073 & 0.063 & 0.159 & 0.190 & 0.128 \\
\quad soc-wiki-Vote & 889 & 27 & 11 & 0.129 & 0.047 & 0.041 & 0.129 & 0.225 & 0.172 & 0.105 & 0.041 & 0.038 & 0.114 & 0.158 & 0.127 \\
\quad soc-hamsterster & 2000 & 222 & 176 & 0.161 & 0.073 & 0.069 & 0.161 & 0.340 & 0.388 & 0.126 & 0.074 & 0.069 & 0.162 & 0.367 & 0.356 \\
\quad socfb-Williams40 & 2788 & 249 & 172 & 0.173 & 0.050 & 0.048 & 0.173 & 0.300 & 0.195 & 0.141 & 0.050 & 0.048 & 0.169 & 0.180 & 0.155 \\
\quad socfb-Mich67 & 3745 & 318 & 261 & 0.170 & 0.044 & 0.024 & 0.169 & 0.201 & 0.070 & 0.131 & 0.035 & 0.024 & 0.167 & 0.099 & 0.051 \\
\quad fb-pages-tvshow & 3892 & 195 & 152 & 0.150 & 0.066 & 0.069 & 0.150 & 0.300 & 0.519 & 0.125 & 0.071 & 0.069 & 0.150 & 0.498 & 0.510 \\
\quad soc-advogato & 5054 & 118 & 99 & 0.161 & 0.082 & 0.078 & 0.160 & 0.144 & 0.128 & 0.107 & 0.084 & 0.083 & 0.170 & 0.135 & 0.127 \\
\quad fb-pages-politician & 5908 & 302 & 204 & 0.163 & 0.080 & 0.074 & 0.163 & 0.411 & 0.388 & 0.127 & 0.076 & 0.074 & 0.162 & 0.391 & 0.316 \\
\quad socfb-MIT & 6402 & 496 & 402 & 0.170 & 0.068 & 0.066 & 0.169 & 0.327 & 0.222 & 0.120 & 0.068 & 0.066 & 0.164 & 0.214 & 0.184 \\
\quad fb-pages-government & 7057 & 446 & 308 & 0.167 & 0.067 & 0.065 & 0.167 & 0.305 & 0.274 & 0.128 & 0.066 & 0.065 & 0.159 & 0.245 & 0.242 \\
\quad soc-wiki-elec & 7066 & 169 & 121 & 0.171 & 0.059 & 0.058 & 0.171 & 0.278 & 0.251 & 0.098 & 0.068 & 0.066 & 0.165 & 0.308 & 0.295 \\
\quad socfb-Dartmouth6 & 7677 & 526 & 361 & 0.170 & 0.037 & 0.035 & 0.170 & 0.222 & 0.149 & 0.123 & 0.038 & 0.035 & 0.157 & 0.140 & 0.118 \\
\quad socfb-Duke14 & 9885 & 788 & 660 & 0.170 & 0.037 & 0.035 & 0.170 & 0.234 & 0.154 & 0.119 & 0.036 & 0.035 & 0.162 & 0.123 & 0.111 \\
\hline
\multicolumn{16}{@{}l}{\mkstar{cBrain}\ \textit{Brain networks}} \\
\quad bn-mouse-vis-cortex-2 & 193 & 3 & 2 & 0.041 & 0.033 & 0.040 & 0.040 & 0.083 & 0.084 & 0.038 & 0.039 & 0.039 & 0.088 & 0.086 & 0.084 \\
\quad bn-mouse-brain-1 & 213 & 5 & 1 & 0.173 & 0.069 & 0.061 & 0.173 & 0.273 & 0.158 & --- & --- & --- & --- & --- & --- \\
\quad bn-macaque-rhesus-1 & 242 & 22 & 18 & 0.165 & 0.051 & 0.051 & 0.164 & 0.246 & 0.166 & 0.130 & 0.037 & 0.051 & 0.148 & 0.144 & 0.158 \\
\quad bn-mouse-kasthuri-v4 & 987 & 6 & 2 & 0.099 & 0.087 & 0.078 & 0.099 & 0.108 & 0.085 & 0.059 & 0.088 & 0.078 & 0.091 & 0.116 & 0.085 \\
\quad bn-mouse-retina-1 & 1076 & 92 & 78 & 0.188 & 0.076 & 0.061 & 0.188 & 1.261 & 0.578 & 0.147 & 0.065 & 0.061 & 0.199 & 0.742 & 0.505 \\
\quad bn-fly-drosophila-1 & 1770 & 48 & 30 & 0.152 & 0.056 & 0.058 & 0.152 & 0.205 & 0.179 & 0.097 & 0.061 & 0.060 & 0.114 & 0.134 & 0.128 \\
\hline
\multicolumn{16}{@{}l}{\mkplus{cPower}\ \textit{Power grids}} \\
\quad Chilean grid (reduced) & 218 & 13 & 11 & 0.101 & 0.022 & 0.025 & 0.102 & 0.171 & 0.207 & 0.087 & 0.024 & 0.026 & 0.104 & 0.202 & 0.225 \\
\quad Chilean grid (no tap) & 280 & 4 & 2 & 0.035 & 0.013 & 0.0025 & 0.036 & 0.080 & 0.029 & 0.051 & 0.0052 & 0.0008 & 0.050 & 0.062 & 0.022 \\
\quad Chilean grid (with tap) & 304 & 3 & 2 & 0.045 & 0.0077 & 0.0019 & 0.046 & 0.064 & 0.020 & 0.040 & 0.014 & 0.0011 & 0.046 & 0.059 & 0.018 \\
\quad power-eris1176 & 1174 & 47 & 37 & 0.161 & 0.028 & 0.024 & 0.161 & 0.276 & 0.315 & 0.123 & 0.035 & 0.023 & 0.181 & 0.451 & 0.231 \\
\quad power-US-Grid & 4941 & 24 & 18 & 0.107 & 0.035 & 0.0039 & 0.107 & 0.096 & 0.013 & 0.104 & 0.039 & 0.0041 & 0.107 & 0.121 & 0.0076 \\
\quad power-bcspwr10 & 5300 & 57 & 44 & 0.116 & 0.0037 & 0.0041 & 0.115 & 0.045 & 0.038 & 0.114 & 0.013 & 0.0041 & 0.116 & 0.154 & 0.031 \\
\hline
\multicolumn{16}{@{}l}{\mkcircle{cRetweet}\ \textit{Retweet networks}} \\
\quad rt-twitter-copen & 761 & 3 & 2 & 0.086 & 0.041 & 0.038 & 0.085 & 0.090 & 0.088 & 0.084 & 0.041 & 0.056 & 0.081 & 0.097 & 0.084 \\
\quad rt-occupywallst & 3609 & 4 & 3 & 0.063 & 0.143 & 0.144 & 0.066 & 0.178 & 0.179 & 0.175 & 0.119 & 0.118 & 0.181 & 0.206 & 0.208 \\
\quad rt-tcot & 4546 & 7 & 2 & 0.093 & 0.063 & 0.053 & 0.094 & 0.078 & 0.074 & 0.059 & 0.072 & 0.064 & 0.077 & 0.082 & 0.073 \\
\quad rt-libya & 5066 & 10 & 3 & 0.086 & 0.063 & 0.053 & 0.085 & 0.081 & 0.068 & 0.053 & 0.064 & 0.055 & 0.071 & 0.080 & 0.068 \\
\quad rt-mittromney & 7974 & 6 & 3 & 0.077 & 0.094 & 0.071 & 0.077 & 0.101 & 0.090 & 0.090 & 0.087 & 0.071 & 0.103 & 0.098 & 0.091 \\
\quad rt-lolgop & 9763 & 4 & 5 & 0.077 & 0.135 & 0.136 & 0.078 & 0.192 & 0.192 & 0.185 & 0.142 & 0.145 & 0.195 & 0.202 & 0.202 \\
\hline
\multicolumn{16}{@{}l}{\mkcross{cInteraction}\ \textit{Interaction networks}} \\
\quad ia-infect-hyper & 113 & 4 & 1 & 0.170 & 0.112 & 0.112 & 0.167 & 0.189 & 0.171 & --- & --- & --- & --- & --- & --- \\
\quad ia-radoslaw-email & 167 & 9 & 5 & 0.176 & 0.081 & 0.060 & 0.177 & 0.235 & 0.152 & 0.100 & 0.072 & 0.053 & 0.140 & 0.166 & 0.124 \\
\quad ia-primary-school & 242 & 22 & 19 & 0.179 & 0.072 & 0.065 & 0.179 & 0.722 & 0.559 & 0.149 & 0.069 & 0.065 & 0.180 & 0.577 & 0.529 \\
\quad ia-email-univ & 1133 & 44 & 28 & 0.151 & 0.073 & 0.074 & 0.151 & 0.256 & 0.219 & 0.124 & 0.073 & 0.074 & 0.140 & 0.201 & 0.192 \\
\quad ia-reality & 6809 & 8 & 2 & 0.093 & 0.080 & 0.063 & 0.093 & 0.137 & 0.102 & 0.032 & 0.047 & 0.043 & 0.145 & 0.137 & 0.102 \\
\end{tabular}
\end{ruledtabular}
\end{table*}

\begin{table*}[!t]
\addtocounter{table}{-1}
\caption{(Continued.)}
\centering
\scriptsize
\setlength{\tabcolsep}{2.5pt}\renewcommand{\arraystretch}{0.86}
\begin{ruledtabular}
\begin{tabular}{lrrrrrrrrrrrrrrr}
 & & & & \multicolumn{3}{c}{$\mathcal I_{\rm inter}$ ($B$)} & \multicolumn{3}{c}{$\mathcal I_{\rm intra}$ ($B$)} & \multicolumn{3}{c}{$\mathcal I_{\rm inter}$ ($B_{\rm dc}$)} & \multicolumn{3}{c}{$\mathcal I_{\rm intra}$ ($B_{\rm dc}$)}\\
Network & $N$ & $B$ & $B_{\rm dc}$ & gnm & SBM & real & gnm & SBM & real & deg & DC-SBM & real & deg & DC-SBM & real \\
\hline
\multicolumn{16}{@{}l}{\mkpoly{cBiological}{5}{0}\ \textit{Biological networks}} \\
\quad bio-celegans & 453 & 25 & 16 & 0.143 & 0.061 & 0.052 & 0.144 & 0.202 & 0.165 & 0.096 & 0.062 & 0.049 & 0.107 & 0.150 & 0.126 \\
\quad bio-SC-LC & 1999 & 152 & 119 & 0.163 & 0.078 & 0.076 & 0.163 & 0.273 & 0.223 & 0.121 & 0.080 & 0.079 & 0.181 & 0.291 & 0.251 \\
\quad bio-WormNet-v3 & 2274 & 229 & 224 & 0.172 & 0.049 & 0.049 & 0.172 & 0.679 & 0.862 & 0.140 & 0.048 & 0.049 & 0.217 & 0.914 & 0.845 \\
\quad bio-DM-CX & 4032 & 245 & 203 & 0.158 & 0.0088 & 0.0086 & 0.158 & 0.027 & 0.024 & 0.113 & 0.0089 & 0.0087 & 0.139 & 0.017 & 0.017 \\
\hline
\multicolumn{16}{@{}l}{\mksquare{cCollaboration}\ \textit{Collaboration networks}} \\
\quad ca-sandi auths & 81 & 1 & 1 & --- & --- & --- & --- & --- & --- & --- & --- & --- & --- & --- & --- \\
\quad ca-netscience & 352 & 15 & 13 & 0.100 & 0.014 & 0.014 & 0.101 & 0.066 & 0.139 & 0.092 & 0.015 & 0.015 & 0.095 & 0.087 & 0.138 \\
\quad ca-GrQc & 4057 & 54 & 66 & 0.143 & 0.078 & 0.077 & 0.143 & 0.131 & 0.118 & 0.117 & 0.083 & 0.085 & 0.147 & 0.114 & 0.106 \\
\quad ca-Erdos992 & 5026 & 14 & 12 & 0.113 & 0.077 & 0.021 & 0.112 & 0.152 & 0.059 & 0.071 & 0.067 & 0.022 & 0.136 & 0.154 & 0.060 \\
\hline
\multicolumn{16}{@{}l}{\mkpoly{cWeb}{6}{0}\ \textit{Web networks}} \\
\quad web-polblogs & 643 & 18 & 10 & 0.140 & 0.038 & 0.035 & 0.141 & 0.156 & 0.140 & 0.090 & 0.034 & 0.030 & 0.120 & 0.150 & 0.130 \\
\quad web-edu & 3031 & 112 & 59 & 0.126 & 0.106 & 0.134 & 0.126 & 0.223 & 0.214 & 0.111 & 0.120 & 0.134 & 0.126 & 0.271 & 0.210 \\
\quad web-EPA & 4253 & 75 & 46 & 0.129 & 0.072 & 0.076 & 0.129 & 0.128 & 0.124 & 0.102 & 0.097 & 0.077 & 0.141 & 0.174 & 0.135 \\
\quad web-spam & 4767 & 218 & 114 & 0.161 & 0.064 & 0.054 & 0.162 & 0.233 & 0.167 & 0.122 & 0.052 & 0.052 & 0.176 & 0.148 & 0.127 \\
\hline
\multicolumn{16}{@{}l}{\mkpoly{cChemistry}{3}{90}\ \textit{Chemical compounds}} \\
\quad ENZYMES-g297 & 121 & 1 & 2 & --- & --- & --- & --- & --- & --- & 0.041 & 0.019 & 0.0082 & 0.045 & 0.050 & 0.024 \\
\quad ENZYMES-g295 & 123 & 1 & 1 & --- & --- & --- & --- & --- & --- & --- & --- & --- & --- & --- & --- \\
\quad ENZYMES-g296 & 125 & 1 & 1 & --- & --- & --- & --- & --- & --- & --- & --- & --- & --- & --- & --- \\
\hline
\multicolumn{16}{@{}l}{\mkpoly{cEcology}{3}{-90}\ \textit{Ecological networks}} \\
\quad eco-foodweb-baydry & 128 & 19 & 17 & 0.173 & 0.079 & 0.044 & 0.173 & 0.237 & 0.114 & 0.146 & 0.082 & 0.044 & 0.174 & 0.228 & 0.109 \\
\quad eco-foodweb-baywet & 128 & 22 & 15 & 0.172 & 0.076 & 0.058 & 0.173 & 0.239 & 0.192 & 0.145 & 0.099 & 0.057 & 0.173 & 0.230 & 0.155 \\
\hline
\multicolumn{16}{@{}l}{\mkpoly{cTransportation}{3}{180}\ \textit{Transportation, airport}} \\
\quad US airports (2010) & 1572 & 57 & 39 & 0.100 & 0.021 & 0.018 & 0.101 & 0.033 & 0.033 & 0.029 & 0.021 & 0.019 & 0.029 & 0.031 & 0.027 \\
\quad Openflights airports (2010) & 2905 & 126 & 78 & 0.141 & 0.041 & 0.037 & 0.141 & 0.262 & 0.608 & 0.089 & 0.032 & 0.038 & 0.105 & 0.142 & 0.459 \\
\quad Global air network (2023) & 3231 & 129 & 88 & 0.132 & 0.040 & 0.048 & 0.132 & 0.196 & 0.420 & 0.078 & 0.038 & 0.047 & 0.092 & 0.157 & 0.341 \\
\hline
\multicolumn{16}{@{}l}{\mkthindiamond{cEconomic}\ \textit{Economic networks}} \\
\quad econ-mbeacxc & 487 & 36 & 29 & 0.111 & 0.095 & 0.057 & 0.109 & 0.107 & 0.085 & 0.088 & 0.089 & 0.057 & 0.096 & 0.100 & 0.081 \\
\quad econ-psmigr1 & 3140 & 147 & 107 & 0.117 & 0.076 & 0.053 & 0.116 & 0.095 & 0.281 & 0.078 & 0.070 & 0.053 & 0.089 & 0.084 & 0.252 \\
\hline
\multicolumn{16}{@{}l}{\mkpoly{cInfrastructure}{3}{0}\ \textit{Infrastructure networks}} \\
\quad inf-USAir97 & 332 & 20 & 16 & 0.093 & 0.038 & 0.0041 & 0.094 & 0.093 & 0.030 & 0.046 & 0.041 & 0.0039 & 0.057 & 0.076 & 0.027 \\
\quad inf-euroroad & 1039 & 4 & 2 & 0.074 & 0.013 & 0.014 & 0.074 & 0.072 & 0.037 & 0.079 & 0.020 & 0.0075 & 0.083 & 0.102 & 0.031 \\
\hline
\multicolumn{16}{@{}l}{\mkpoly{cTechnological}{8}{0}\ \textit{Technological networks}} \\
\quad tech-routers-rf & 2113 & 64 & 40 & 0.141 & 0.066 & 0.060 & 0.140 & 0.195 & 0.203 & 0.116 & 0.064 & 0.063 & 0.129 & 0.187 & 0.166 \\
\quad tech-WHOIS & 7476 & 198 & 157 & 0.163 & 0.066 & 0.067 & 0.163 & 0.205 & 0.214 & 0.126 & 0.066 & 0.067 & 0.169 & 0.179 & 0.192 \\
\end{tabular}
\end{ruledtabular}
\end{table*}

\end{document}